\documentclass[12pt]{spieman}
\usepackage[T1]{fontenc}
\usepackage{textcomp}
\usepackage{amsmath,amsfonts,amssymb}
\usepackage{graphicx}
\usepackage{booktabs}
\usepackage{tabularx,array}
\usepackage{xcolor}
\usepackage{setspace}
\usepackage{tocloft}
\usepackage{pdfpages}

\graphicspath{{figures/}}

\title{Lanes-in-Angle: Two-Dimensional Angle-Division Multiplexing for Chip-to-Chip Links}
\author[a,*]{Pei-Cheng Ku}
\affil[a]{University of Michigan, Department of Electrical Engineering and Computer Science, Ann Arbor, Michigan 48109, United States}

\cftpagenumbersoff{figure}
\cftpagenumbersoff{table}
\begin{document}
\maketitle

\begin{abstract}
Electrical die-to-die links carry about 21 Tb/s per millimeter of die edge but reach only 2 mm. Optical links reach farther at the expense of energy, fiber count or circuit complexity. We propose Lanes-in-Angle (LiA), a link that carries about 6,900 lanes in one polished glass guide with a rectangular cross section. LiA uses two-dimensional angle-division multiplexing. A lens maps each emitter's position to a beam angle, whose magnitude the guide preserves, and a second lens maps each angle to a position on an oversampled photodiode array. We evaluate LiA with ray Monte Carlo, full-wave and HSPICE models. The reference design uses 850 nm VCSELs and lights about 3,600 lanes at a time, a limit set by heat. Over 1 m, with fabrication tolerances included, the worst lane in use needs about 108 \textmu W of VCSEL output power for a bit-error ratio of $10^{-15}$ at 20 Gb/s without forward error correction. At an assumed total bandwidth of 2,600 Tb/s per compute die, 37 glass guides carry the traffic at about 0.21 pJ/bit for the link. At about the same energy, lane rate and margins, a fiber bundle link needs about 130,000 fiber cores, each aligned to its own VCSEL.
\end{abstract}


{\noindent \footnotesize\textbf{*}Pei-Cheng Ku, \linkable{peicheng@umich.edu} }

\begin{spacing}{2}

\section{Introduction}\label{sec:I}

Over the past two decades, peak compute throughput (FLOP/s) has grown about 3 times every two years, but memory and interconnect bandwidth only 1.6 and 1.4 times~\cite{r1}. This gap, known as the memory wall, has become a major bottleneck in computing~\cite{r2}. Studies project that moving high-bandwidth memory (HBM) off the die edge with optical links can speed up LLM decoding~\cite{r4} and raise the memory capacity of a package~\cite{r65}. For compute to keep growing without widening the memory wall, the memory bandwidth of a $26 \times 33$ mm compute die would need about 860 Tb/s by 2030 and 2,600 Tb/s by 2032, reads and writes combined using NVIDIA's B200 as today\textquotesingle s baseline~\cite{r5}. If HBM5 and HBM6 offer 32 and 64 Tb/s, 860 Tb/s and 2,600 Tb/s bandwidths need about 27 HBM5 and 41 HBM6 stacks, respectively. Because a compute die can fit at most about ten HBM stacks along its edge (current GPUs place four per die~\cite{r5}), the majority of the memory stacks must communicate with the die from centimeters or farther away~\cite{r4}. The fastest electrical links, UCIe-A on silicon interposers or bridges, can carry 21 Tb/s/mm but reach only about 2 mm due to RC limitation~\cite{r6,r7,r64}. No electrical link reaches centimeters at this density.

Optics is a promising candidate for such a link. It is not limited by RC. Optical loss is negligible at any data rate over the distances of a package (10 to 20 cm) or a board, so its energy per bit is set by the E/O and O/E converters at its two ends. Optical links already connect the racks of data centers, and co-packaged optics (CPO), optical I/O chiplets, 3D-integrated transceivers and photonic interposers are being evaluated at the package level~\cite{r12,r13,r15,r67,r87}. Studies place optically connected HBM centimeters from the GPU~\cite{r4,r65}. These links follow one of two approaches. Fast-and-narrow links, such as CPO, carry tens to hundreds of Gb/s per fiber to the chip and typically spend about 5 pJ/bit in the laser, modulator drivers, serializer--deserializer (SerDes) and error correction~\cite{r12,r13,r87}. At 5 pJ/bit, 860 and 2,600 Tb/s would draw 4.3 and 13 kW, creating a heat-dissipation bottleneck~\cite{r52}.

Slow-and-wide links remove the SerDes or replace it with simple electrical multiplexers. Lane rate is kept at a few Gb/s. The link uses a forwarded clock instead of clock recovery and equalization. Microring transceivers integrated in 3D on CMOS run 80 lanes (four per fiber) at 10 Gb/s with at least 0.35 pJ/bit, including ring tuning and the laser~\cite{r15}. Micro-LED (\textmu LED) links raise the lane count per fiber bundle to more than 300 and lower the transmitter energy to 80 fJ/bit~\cite{r17,r18,r20}. Photonic interposers further increase the lane density by routing the traffic in narrow and dense silicon or silicon nitride waveguides under the dies~\cite{r67}.

These slow-and-wide links achieve a low energy per bit. However, to carry 860 and 2,600 Tb/s at a lane rate below 20 Gb/s, they need $10^{5}$ to $10^{6}$ lanes. To reduce the routing complexity, the common practice is to share several lanes in one waveguide using wavelength-division multiplexing (WDM). Each WDM lane needs its own wavelength and tuned filter, so a fiber carries only a few tens of lanes. 32 has been reported using a comb laser~\cite{r16}. This paper proposes Lanes-in-Angle (LiA) using a single coupling lens as the multiplexer and demultiplexer. LiA can carry thousands of lanes in a single glass guide over centimeters to a meter at about 0.2 pJ/bit. Tens of LiA guides, rather than tens of thousands of fibers or waveguides, would carry 860 to 2,600 Tb/s per die. 

LiA is based on a two-dimensional angle-division multiplexing (ADM) architecture designed for manufacturable rectangular glass guides. ADM was proposed more than four decades ago to carry many lanes in one fiber~\cite{r22,r23,r24,r25}. A lens maps each emitter's position to a launch angle into a multimode fiber, which then carries the lanes as directions. In theory a round core conserves two quantities, the angle of a ray to the axis and its skew, so it could carry a two-dimensional code. In practice, fiber ADM resolved at most 16 lanes~\cite{r23} and reached about $-10$ dB of crosstalk with 11 to 13 lanes~\cite{r24,r25}. There are three failure modes. First, the coating and cable bend a flexible fiber at random on a small scale. These microbends couple neighboring modes, so neighboring lanes mix~\cite{r26}. Second, the skew invariant holds only in a perfectly round core. A core ellipticity of $10^{-3}$ smears it by up to 1.7 times the angular spacing of the lanes within a few centimeters. In our simulations each lane therefore exits as a ring (Supplement Fig.~S4), which limits the angle code to one dimension. Third, the demultiplexers were fixed. Fixed holograms could not absorb unequal lane widths or misalignment~\cite{r25}.

LiA changes two parts of fiber ADM. First, LiA replaces the round fiber with a polished glass guide of rectangular cross section. Its flat faces and side walls preserve both angle magnitudes, $|u_{y}|$ and $|u_{z}|$, over many reflections, so each lane is a two-dimensional direction. Experiments confirm this over 4.9 m and a few hundred reflections in bars of 17 mm $\times 35$ mm cross section~\cite{r90}. The bars add an estimated 2 to 3 mrad to the angle error of each photon~\cite{r122}. V1 uses cells 3.6 mrad wide in a 0.7 mm $\times 1$ mm guide. Glass substrates already guide light by total internal reflection (TIR) in substrate-guided-wave interconnects~\cite{r27,r28}. A lens maps each emitter's position to a beam angle, as in free-space interconnects~\cite{r29,r119,r120}, and a second lens maps each angle to a position on a photodiode array. Waveguide combiners for near-eye displays also carry an image through a glass plate as a set of angles~\cite{r101}, and planar-integrated free-space optics folds its beams inside a glass substrate~\cite{r102}. A light pipe with flat walls mixes the light in position, as a kaleidoscope does~\cite{r103}; LiA uses the same reflections but reads the angles. The étendue of the guide bounds the number $M$ of resolvable angles per axis, so the number of cells grows as $M^{2}$, to about $10^{4}$ per guide. Guard bands and crosstalk at the receiver set how many of them can be used to carry data.

Second, LiA replaces the fixed demultiplexer with a calibrated receiver. A photodiode array oversamples the footprint of each lane. Calibration lights each emitter once and records where its light lands, including the mirror images that the faces and walls create. For each lane it then reads the stronger of its two mirror images. The receiver then assigns each photodiode to the lane that dominates it and subtracts the spill of neighboring lanes. This step absorbs static distortions of the guide, such as wedge and warpage, and static receiver-side misalignment within the capture range of the calibration. Our link model turns on all 80 neighbors in a $9 \times 9$ block around each lane, subtracts the eight nearest and counts the noise that the subtraction adds. Multimode fibers have carried several channels with a receiver that inverts a measured channel matrix~\cite{r104,r105}, and a measured transmission matrix carries images through a multimode fiber~\cite{r106}. Free-space optics with two-dimensional arrays has been reviewed for low-energy interconnects~\cite{r107}. A similar technique has been used to relax the alignment of free-space and fiber links~\cite{r30,r31,r32}.

We evaluate the feasibility of LiA with a reference design. Its parameters come from vendor data, the literature and our own estimates. We compare LiA with other links in energy per bit, total bandwidth, and routing and multiplexing complexity. LiA carries 2,600 Tb/s per die in 37 guides at about 0.21 pJ/bit. This is within 0.007 pJ/bit of a node-to-node fiber bundle. The bundle is the simplest link and uses the least energy per bit. It needs no multiplexer, and it has no fabricated waveguides, whose errors add uncertainty to a waveguide interposer. It needs about 130,000 fiber cores, however.

This paper makes three contributions. First, it shows that a rectangular glass guide preserves a two-dimensional angle code over many reflections. Second, it introduces a calibrated, oversampled receiver that tolerates static optical and assembly errors. Third, it evaluates the bandwidth density, reach, tolerances and energy of a reference design to assess two-dimensional ADM\textquotesingle s feasibility. It also gives the lane capacity of the guide against its length, with and without neighbor subtraction (Fig.~\ref{fig:9}). Section~\ref{sec:II} describes the architecture and its lane capacity, Section~\ref{sec:III} the reference design, Section~\ref{sec:IV} the simulation methods, Section~\ref{sec:V} the results: guide tolerances, operating point and energy. Section~\ref{sec:VI} compares LiA with fiber bundles, discusses fabrication and packaging, and describes two emitter options, \textmu LEDs and modulator arrays. Section~\ref{sec:VII} concludes. The Supplement holds the \textmu LED option, the tolerance checks, scaling checks and process details.

\section{Architecture and Theory}\label{sec:II}

\subsection{Link Architecture}\label{sec:II-A}

\begin{figure}[t]
\centering
\includegraphics[width=\columnwidth]{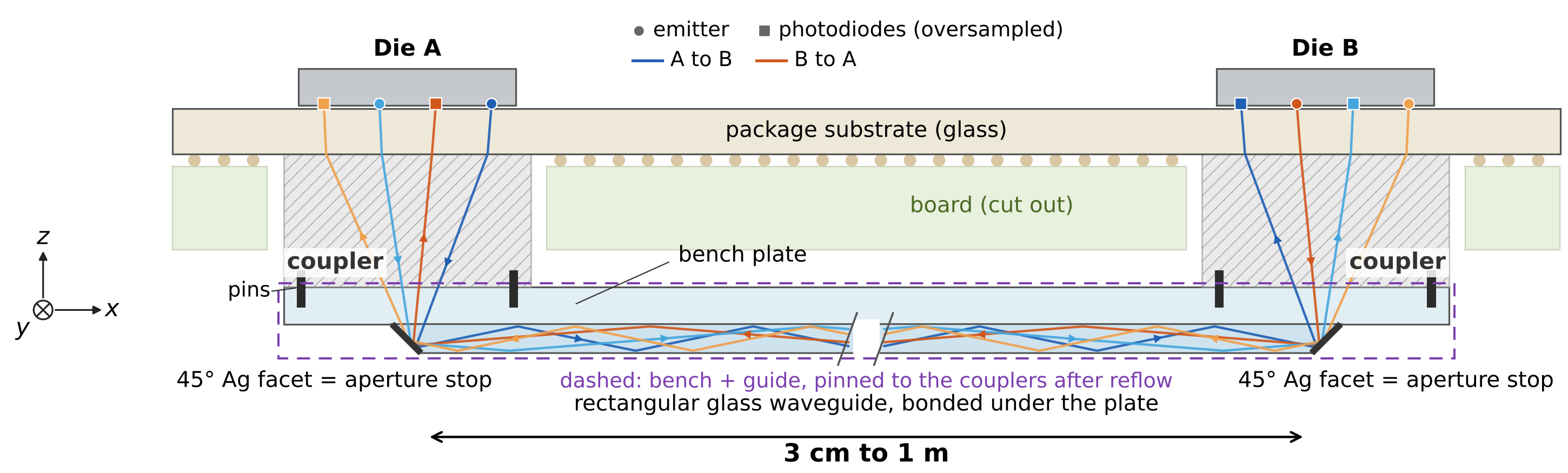}
\caption{The side view of a LiA link that carries both traffic directions in one guide. Each die holds the emitters of its outgoing lanes and the photodiodes of its incoming lanes. The dies sit face down on the package substrate. A coupler under each die (shaded) holds the Fourier lens. Its 45\textdegree{} facet is the aperture stop and turns all beams into the rectangular glass guide, which preserves the two angle magnitudes. Both facets are silver-coated. The two couplers are identical. The fold mirror in each coupler (not drawn) folds the $\pm u_{z}$ images of each incoming lane onto one side of the axis, where the photodiode array sits. All guides are bonded under one polished fused-silica bench plate, and the board is cut out under each coupler. The couplers can sit in a band beside the die or under it. The bench and the guide form one part (dashed), which mates to the couplers by alignment pins.}
\label{fig:1}
\end{figure}

Fig.~\ref{fig:1} shows a LiA link with both directions in one guide. We describe one direction first. The transmitter (Tx) die carries a two-dimensional array of emitters. Each emitter has its own driver. The emitters can be VCSELs or \textmu LEDs. VCSELs run faster than the bus and need a simple multiplexing SerDes; \textmu LEDs run at the bus rate with no SerDes. The emitter pitch sets the size of the array and of the coupler. One single-mode laser cannot feed neighboring lanes. It fits the angle budget, but its coherence turns scattered light into speckle and inter-lane crosstalk into beat noise. Even separate lasers beat when their wavelengths coincide, so nearby lanes use different wavelengths. A coupler sits under each die. It consists of a Fourier lens of focal length $f$, the 45\textdegree{} facet at the end of the guide, alignment pins that register the guide bench to the coupler and, at the Rx, a fold mirror. The aperture stop of each lens is the 45\textdegree{} coupling facet of the guide below it. The lens maps the emitter position ($x_{e}$, $y_{e}$) to the direction cosines of the beam in the guide, whose index is $n_{1}$:

\begin{equation}
(u_y, u_z) = (x_e, y_e)/(n_1 f) .
\label{eq:1}
\end{equation}

\noindent A 45\textdegree{} facet at the end of a glass guide turns all beams into the guide. The guide is a polished glass bar clad with a low-index layer. At the far end, a second 45\textdegree{} facet turns the beams out of the guide. Both facets are silver-coated. A receiver (Rx) lens maps each direction back to a position on a photodiode (PD) array with several pixels per lane.

The package substrate, which carries the dies, sits on a board through a ball-grid array. The board is cut out under each coupler. The couplers can sit in a band beside the compute die or under it, a choice between wire energy and die area. The guide is bonded under a polished bench plate that runs below the boards. The bench holds the guide flat and keeps the warp of the package substrate and the board out of it, so the shape of the guide stays constant.

Each lane is thus a direction in the guide, set by the position of its emitter. The guide has no lithographic features that must register to the emitters. Each die needs only its lens-to-array alignment. Duplex operation uses either one guide per direction or one guide whose lane disk is split between the two directions.

\subsection{Conserved Direction Cosines}\label{sec:II-B}

In the coordinates of Fig.~\ref{fig:1}, a plane wave in the core of index $n_{1}$ travels along the unit vector $u$ = ($u_{x}$, $u_{y}$, $u_{z}$). It is guided by TIR at the faces when

\begin{equation}
|u_z| < u_c = \sqrt{1 - (n_2/n_1)^2},
\label{eq:2}
\end{equation}

\noindent where $n_{2}$ is the index of the cladding. The side walls carry the same cladding and guide $|u_{y}| < u_{c}$. We place the lanes in the disk $u_{y}^{2} + u_{z}^{2} < u_{c}^{2}$, inside both limits, and call it the guided disk. TIR alone allows the square $|u_{y}|$, $|u_{z}| < u_{c}$, but its corners would need a Tx lens with a numerical aperture of about 0.81 in air, against about 0.57 for the disk. A flat face is invariant in $x$ and $y$, so it conserves the tangential wavevector $n_{1} k_{0}$ ($u_{x}$, $u_{y}$) at every reflection and reverses $u_{z}$. After multiple reflections the direction is ($u_{x}$, $u_{y}$, $\pm u_{z}$). The side walls reverse $u_{y}$ in the same way. A ray in a guide with side walls therefore occupies one of four images,

\begin{equation}
(u_x, \pm u_y, \pm u_z),
\label{eq:3}
\end{equation}

\noindent and the conserved quantities are $u_{x}$, $|u_{y}|$ and $|u_{z}|$. The faces fold the angle space at $u_{z}$ = 0, and the side walls fold it at $u_{y} = 0$. We call these two lines the fold lines. Eq.~(\ref{eq:3}) follows from translation symmetry and does not depend on the guide thickness, the number of reflections, or the polarization. Departures come only from features that break the symmetry: roughness, waviness, wedge and the edges of the side walls. Facet errors only shift the launched angles.

The position of a ray is not conserved. Its height $z$ is scrambled after a few reflections because the guide is many wavelengths thick. Its lateral position shifts by

\begin{equation}
\Delta y = L\, u_y / u_x
\label{eq:4}
\end{equation}

\noindent over a length $L$. At $L = 3$ cm and $u_{y} = 0.39$ the shift is 12 mm, much larger than our couplers, which are a few millimeters across. Side walls fold this shift back into the guide width $W$, so one Tx lens and one Rx lens serve the whole guide. A wide guide without side walls needs rows of lenses and a receiver that resolves position as well as angle. Such a receiver needs 16 times more pixels per lane (Supplement S4).

\subsection{Lane Code and Images at the Receiver}\label{sec:II-C}

\begin{figure}[t]
\centering
\includegraphics[width=\columnwidth]{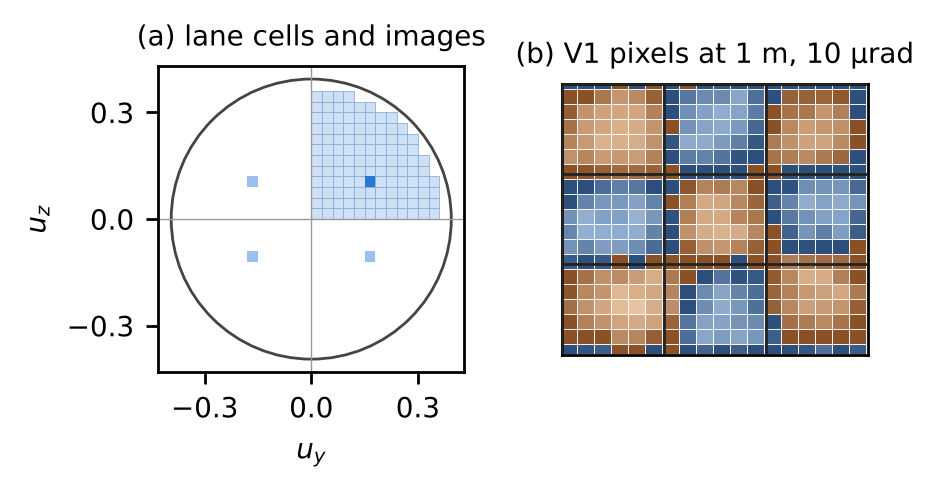}
\caption{(a) Lane code in direction-cosine space for a LiA guide. The guided disk $u_{y}^{2} + u_{z}^{2} < u_{c}^{2}$ is divided into cells of width $d$, and the Tx lens fills one quadrant. Each lane (dark cell in the first quadrant) also arrives at its three mirror images (light cells in the other three quadrants). (b) Calibrated pixel map around the worst lit lane of the reference design V1 at 1 m. Neighboring lanes alternate in blue and orange, and lighter pixels take a larger share of their light from the lane that owns them. Solid lines bound the cell images, $6 \times 6$ pixels each.}
\label{fig:2}
\end{figure}

Each lane occupies a cell of width $d$ in the conserved angle space ($|u_{y}|$, $|u_{z}|$) (Fig.~\ref{fig:2}). The Tx lens and the in-coupling facet fill one quadrant of the guided disk, with one sign of $u_{y}$ and one of $u_{z}$. The faces and side walls create the other three images. At the far end each lane leaves the guide as four image beams. TIR at a bare 45\textdegree{} facet would cover only part of these images, about 63\% of the Rx field, so the Rx facet is silver-coated, like the Tx facet. The Rx lens maps angle to position, so each cell lands on a square of $q \times$ q pixels on the photodiode array, its cell image. Each lane forms four spots there, at mirror positions. The receiver reads one of the spots of each lane. A mirror that continues a face of the guide through the Rx lens can fold pairs of images onto each other before detection. With one such mirror, each lane lands as two spots. The power split between the images depends on the exit position of each ray and varies across a lane's footprint, so the receiver must not assume equal weights.

\subsection{Lane Capacity}\label{sec:II-D}

Étendue is conserved through the lens, the facet and the guide. The étendue that a guide of thickness $t$ accepts per unit width is

\begin{equation}
\frac{G_{\rm guide}}{W} = t\, n_1^2 A_u, \qquad A_u = \frac{\pi u_c^2}{m},
\label{eq:5}
\end{equation}

\noindent where $A_{u}$ is the part of the guided disk that carries distinct lanes: one quadrant (m = 4) with side walls, one half (m = 2) without. An emitter of area $A_{e}$ that radiates into a numerical aperture NA\_e has étendue $G_{e} = \pi A_{e}$ NA\_e$^{2}$. The number of lanes per unit width cannot exceed the lane capacity

\begin{equation}
\frac{N}{W} \le \frac{t\, n_1^2 A_u}{\pi A_e \mathrm{NA}_e^2}.
\label{eq:6}
\end{equation}

\noindent With side walls, one quadrant of the guided disk holds $N$ cells of width

\begin{equation}
d = \sqrt{\pi u_c^2/(4N)}.
\label{eq:7}
\end{equation}

\noindent Eq.~(\ref{eq:6}) is an étendue limit. A guide reaches it only if each beam fills the guide aperture and each lane fills its cell. A \textmu LED needs a microlens to do both. A VCSEL needs no microlens. The Tx lens images the VCSEL onto its cell, and its narrow far field fills only part of the aperture. A VCSEL lane therefore uses only part of the étendue of its cell. Its lane count is then set by the cell width (Eq.~(\ref{eq:7})) and the reach (Eq.~(\ref{eq:13})), not by Eq.~(\ref{eq:6}). In both cases a lane fills the central fraction $F$ of its cell along each axis. The rest of the cell is a guard band between lanes.

The emitter pitch $p_{e}$ sets the focal length of the Tx lens,

\begin{equation}
f = \frac{p_e}{n_1 d},
\label{eq:8}
\end{equation}

\noindent so that neighboring emitters, one pitch apart, launch into neighboring cells, one cell width $d$ apart.

The capacity per unit width grows in proportion to the guide thickness and falls as 1/($A_{e}$ NA\_e$^{2}$), the inverse of the emitter étendue (Eq.~(\ref{eq:6})). A guide without side walls would double it, but its lanes shift sideways. The Fourier lens does not limit the lane count. It maps only the lanes of one guide through that guide's facet, so each guide needs one Tx lens and one Rx lens.

\subsection{Calibrated Receiver}\label{sec:II-E}

\subsubsection{Channel Model}\label{sec:II-E1}

The Rx lens images each cell onto $q \times$ q pixels of the photodiode array. For mutually incoherent lanes, the pixel currents are linear in the lane powers:

\begin{equation}
\mathbf{y} = \mathsf{H}\,\mathbf{x} + \mathbf{n},
\label{eq:9}
\end{equation}

\noindent where $x_{j} \ge 0$ is the optical power of lane j, $y_{p}$ is the photocurrent of pixel $p$, $H \ge 0$ holds the footprints, and $n$ is the receiver noise. The input noise of the amplifiers dominates it. The shot noise of the photocurrent raises the noise of the worst lit lane by about 7\% at the zero level and 16\% at the one level, and the model includes it. Column j of $H$ contains every image of lane j, its blur from waviness and lens aberrations, and its displacement from facet errors, wedge and misalignment. None of these needs a model, as long as the Tx errors leave each lane in its own cell. A calibration step measures $H$. The Tx lights the lanes in a known sequence, one lane at a time or in Hadamard patterns, and the receiver averages the pixel currents.

\subsubsection{Pixel Assignment and Neighbor Subtraction}\label{sec:II-E2}

Unmixing the pixels with the pseudo-inverse of $H$ in Eq.~(\ref{eq:9}) would need multi-bit samples of every pixel at the lane rate. Because we use on--off keying, each lane needs only one analog sum and one comparator. Calibration assigns each pixel $p$ to the lane that supplies most of its light,

\begin{equation}
j(p) = \arg\max_k H_{pk},
\label{eq:10}
\end{equation}

\noindent and the pixels of lane j form the set $S_{j}$. Their sum $s_{j}$ collects nearly all of the lane's light, including its images, and some spill of the neighboring lanes. A short linear filter removes most of the spill:

\begin{equation}
\hat{x}_j = s_j - \sum_{k \in \mathcal{N}_j} c_{jk}\, s_k,
\label{eq:11}
\end{equation}

\noindent where $N_{j}$ holds the eight neighbors of lane j in the angle grid. The weights $c_{jk}$ follow from $H$ by least squares and are refined in operation by a sign-sign least-mean-squares (LMS) loop. Each weight sets a small analog tap ahead of the lane's comparator and is stored in latches next to the lane's circuit. Multiple lanes can share one adaptation engine, because the weights drift slowly. One engine can serve a patch of $4 \times 4$ lanes, under the photodiode array. The weights are thus updated and stored locally and need no wiring to a central controller. The subtraction adds the noise of the neighbor sums. With independent noise of equal rms on each sum, $\hat{x}_{j}$ carries (1 + $\Sigma_{k} c_{jk}^{2}$)$^{1/2}$ times that noise.

With the fold, the two images of a lane lie on opposite sides of $u_{y}$ = 0, up to the width of the array apart. Each image has its own amplifier. The receiver reads the stronger image of each lane, chosen at calibration, and switches off the amplifier of the other image. Earlier work trained oversampled detector arrays into composite detectors in fiber-bundle links~\cite{r31,r32} and free-space links~\cite{r30}. Here the training also absorbs the image structure of the guide, which a fixed demultiplexer cannot do~\cite{r25}. We define the signal-to-crosstalk ratio (SIR) of lane j as its light on $S_{j}$ divided by the light of all other lanes on $S_{j}$.

\subsection{Perturbations and Crosstalk}\label{sec:II-F}

\begin{figure}[t]
\centering
\includegraphics[width=\columnwidth]{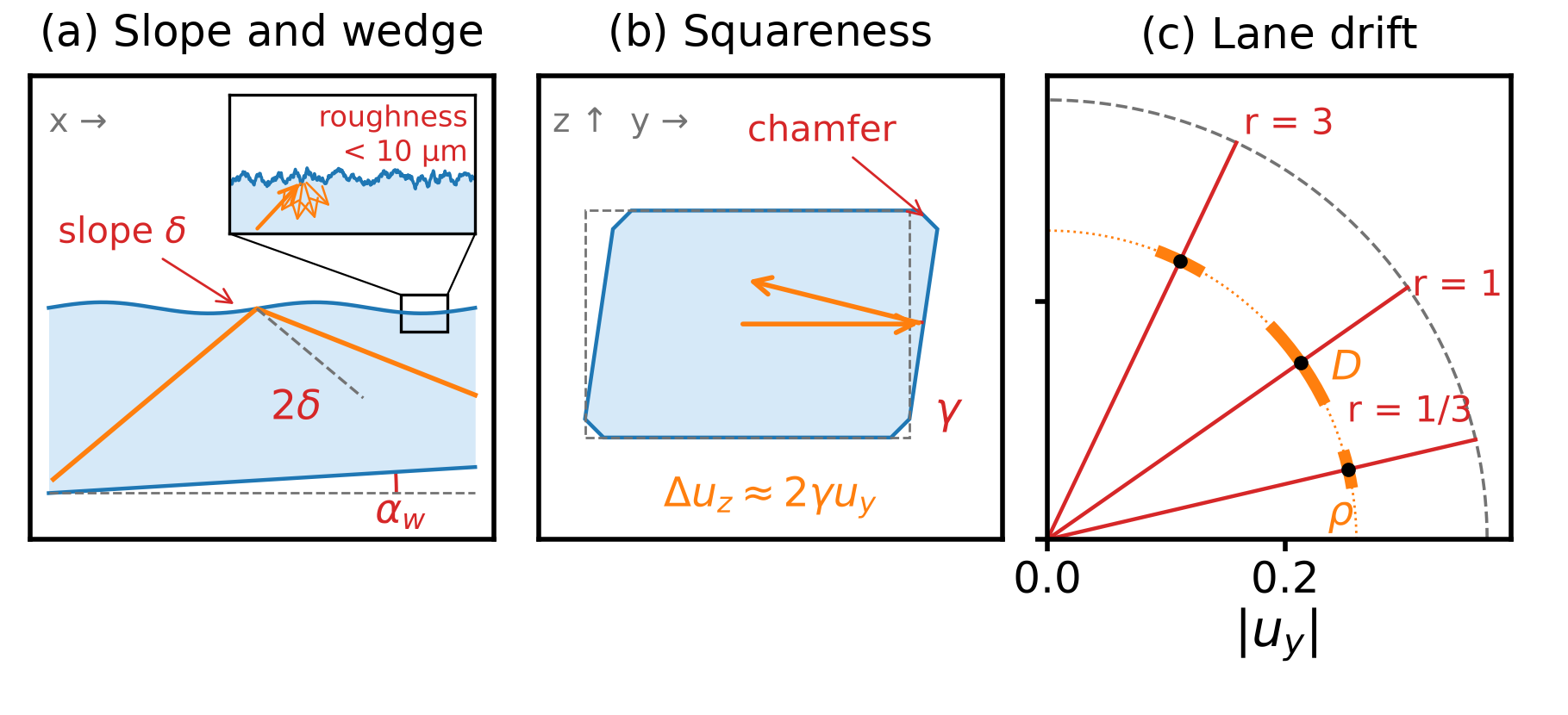}
\caption{Errors of a LiA guide, drawn exaggerated. (a) Side view: slope $\delta$, roughness and wedge $\alpha_{w}$. (b) Cross section: squareness error $\gamma$ and chamfered corners. (c) Lane drift from the squareness error: lanes near the resonance lines $r$ = 1, 3 and 1/3 spread along circles of radius $\rho$.}
\label{fig:3}
\end{figure}

We separate surface errors by their lateral scale (Fig.~\ref{fig:3}). Roughness with periods below about 10 \textmu m diffracts light into a broad range of angles. Its effect per reflection is a scattering kernel, which is handled by the full-wave simulations. Slope errors with periods much longer than the wavelength obey geometric optics. A local slope $\delta$ tilts the reflected ray by 2$\delta$. A lane makes

\begin{equation}
N_b = \frac{L\, |u_z|}{t\, u_x}
\label{eq:12}
\end{equation}

\noindent reflections over a length $L$. For $t = 0.7$ mm and $u_{z} = 0$.3, $N_{b} \approx 13$ at $L = 3$ cm, the shortest link in this paper, and $N_{b} \approx 450$ at 1 m. Uncorrelated slope errors of rms $\sigma_{\delta}$ broaden each lane by $\sigma_{u} \approx 2\sigma$\_$\delta \surd(N_{b})$ in $u_{z}$. The side walls broaden $u_{y}$ in the same way, with $W$ and $u_{y}$ in place of $t$ and $u_{z}$. A wedge $\alpha_{w}$, which accounts for imperfect parallelism of the top and bottom faces, shifts $|u_{z}|$ by 2$\alpha$\_w per round trip. A wedge between the side walls shifts $|u_{y}|$ in the same way, and it can be larger, because the walls are polished after slicing. These shifts are deterministic, so calibration at the receiver absorbs them as long as the lanes stay guided.

We define the squareness error $\gamma$ as the deviation of the angle between a face and a side wall from 90\textdegree{} (Fig.~\ref{fig:3}(b)). Each reflection from a side wall flips $u_{y}$ and rotates ($u_{y}$, $u_{z}$) in the angle space by 2$\gamma$. To first order in $\gamma$, $|u_{z}|$ changes by $\pm2\gamma|u_{y}|$ and $|u_{y}|$ by $\mp2\gamma|u_{z}|$, and $u_{y}^{2} + u_{z}^{2}$ stays constant. A lane is a bundle of rays with a common direction that enter the guide at different points. After multiple reflections, each ray drifts along a circle of radius $\rho$ = ($u_{y}^{2} + u_{z}^{2}$)$^{1}$/2 (dotted orange arc in Fig.~\ref{fig:3}(c)). The sign of each move follows the sign of $u_{y} u_{z}$, which flips at every reflection, so for most lanes the net changes average out. They survive when the ratio $r$ = ($|u_{z}|/t$)/($|u_{y}|/W$) of the face and wall reflection rates is close to a ratio $p$/n of two odd integers. The pattern of reflections repeats after $p$ face and $n$ wall reflections. We call this the squareness resonance. Over one repeat, the net change of $u_{z}$ per wall reflection is given by 2$\gamma|u_{y}|/n$, which decreases with $n$. Each resonance is a line $|u_{z}|/|u_{y}|$ = rt/W through the origin (solid red lines in Fig.~\ref{fig:3}(c)). Changing the aspect ratio $W$/t only rotates the lines. Because each line still passes through the origin and crosses the lane disk, no aspect ratio removes the resonances.

When a ray drifts along the circle (solid orange arcs in Fig.~\ref{fig:3}(c)), the ratio $|u_{z}|/|u_{y}|$, and hence $r$, changes. This detunes the ray from its resonance and stops the drift from growing. The largest drift from the resonance along the circle is $D$/2, where $D \approx$ (4$|u_{y}|/n$)(2$\gamma t/\pi W$)$^{1}$/2. The ray then drifts back, passes the resonance, and drifts up to $D$/2 to the other side, with a period $P$ = (2$\pi$Wt/$\gamma$)$^{1}$/2/$\rho$ along the guide. Rays that enter at different points drift in opposite directions, so the lane spreads over an arc of up to $D$ instead of shifting, and calibration cannot remove the spread.

The guard band absorbs most of this broadening. The light that still crosses a cell edge is crosstalk, which grows quickly once $\sigma_{u}$ approaches the half-width (1-F)d/2 of the guard band. The receiver subtracts a calibrated estimate of the spill from the nearest lanes (Fig.~\ref{fig:2}(b)), removing part of the crosstalk.

The crosstalk is unchanged if $\sigma_{u}$ is a fixed fraction of the cell width $d$. $N_{b}$ scales as $L$/t on the faces and as $L$/W on the walls, so the length at which a lane reaches a given crosstalk scales as

\begin{equation}
L \propto \frac{d^{2} h}{\sigma_\delta^{2}}, \qquad h = \frac{tW}{t + W},
\label{eq:13}
\end{equation}

\noindent Increasing the lane density decreases the reach proportionally. Halving $d$ gives four times the lanes per guide and a quarter of the reach. At high lane density the emitter, not the reach, sets the limit. Supplement S3 compares this scaling with the ray Monte Carlo.

Diffraction adds a second effect at the reflections. In the unfolded guide a lane is one straight beam that fills the aperture of the guide. The real guide reflects this beam at its top and bottom faces and at its side walls. In effect the reflections split the beam into two pieces along each axis, and the pieces leave in different directions. The piece that last reflected from the top face travels in the mirror direction, in $u_{z}$, of the piece that last reflected from the bottom face. The two side walls split the beam in the same way in $u_{y}$. Each piece fills only part of the exit window, and the Rx lens sends it to its own image. The light near the split therefore diffracts as if clipped by a sharp edge, and its sidelobes reach the neighboring cells. An unsplit beam has two sharp edges, set by the stop, and the split adds two more. The leakage per axis scales as the number of edges divided by $N_{d} = d n_{1} s/\lambda$, where $N_{d}$ is the number of diffraction widths per cell for an aperture of side $s$ ($W$ or $t$). In the reference design $N_{d}$ is about 6 along $W$ and 4 along $t$.

\section{Reference Design}\label{sec:III}

We choose a reference design, V1, so that most parts of the link use demonstrated technology and the others extend known processes (Table~\ref{tab:I}). V1 uses 850 nm VCSELs at 20 Gb/s per lane, molded glass aspheres, Ge-on-Si or GaAs photodiodes and a receiver back end in 7 nm CMOS. It carries both directions in one guide with one shared coupler at each end.

\begin{figure}[t]
\centering
\includegraphics[width=\columnwidth]{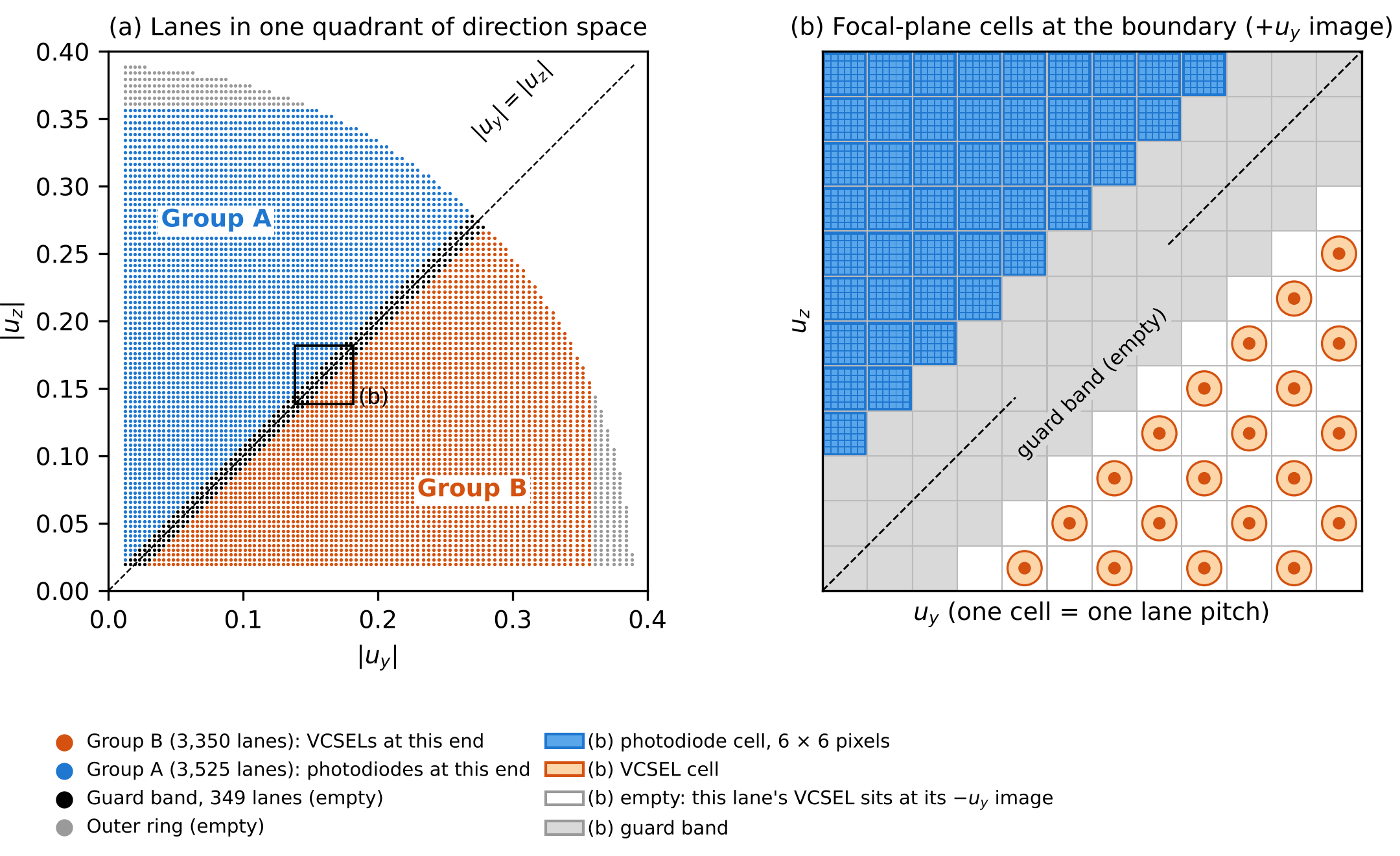}
\caption{Lane split of the shared coupler (lane positions from the design grid; the outer ring is drawn approximately). (a) The lanes in one quadrant of direction space. One end drives group B with VCSELs and reads group A with photodiodes; the far end swaps the two groups. The lanes within two pitches of the diagonal (guard band) and the outer ring, max($|u_{y}|$, $|u_{z}|$) $\ge 0.36$, stay empty. (b) Focal-plane cells at the +$u_{y}$ image near the diagonal, on a uniform grid. Each VCSEL sits at one of the two images of its lane, on a checkerboard. Each photodiode cell sits at both images of its lane.}
\label{fig:4}
\end{figure}

To share the coupler, the lanes are split into an outgoing and an incoming group. Each outgoing lane has one emitter, placed at one of its two image sites on a checkerboard in $\pm u_{y}$. Each incoming lane has photodiodes at both of its image sites. The far end swaps the two groups. The lane code keeps the two directions apart. We split the quadrant along the diagonal $|u_{y}| = |u_{z}|$, so the two groups are its two halves, and the lanes within two pitches of the diagonal stay empty (Fig.~\ref{fig:4}).

\begin{table}[t]
\centering\footnotesize
\caption{Reference design V1}\label{tab:I}
\begin{tabularx}{\linewidth}{@{}>{\raggedright\arraybackslash}p{0.22\linewidth}>{\raggedright\arraybackslash}p{0.26\linewidth}>{\raggedright\arraybackslash}X@{}}
\toprule
Parameter & V1 & Basis \\
\midrule
\multicolumn{3}{@{}l}{\textbf{Link}} \\
Wavelength; lane rate & 850 nm; 20 Gb/s & Ref.~\citenum{r97} \\
Emitter size (\textmu m) & 3.5 (oxide aperture), 10 (mesa) & Ref.~\citenum{r97} \\
Emitter pitch (\textmu m) & 18.4 to 24 across the disk (nearest neighbor on the checkerboard of Fig.~\ref{fig:4}) & design choice \\
Guides per link & one for both directions & design choice (Fig.~\ref{fig:4}) \\
Lanes used & 6,875 (3,350 and 3,525 each way) & design choice (Section~\ref{sec:V-D}) \\
\midrule
\multicolumn{3}{@{}l}{\textbf{Guide}} \\
Material; thickness $t$; width $W$ & fused silica; 0.7 mm; 1 mm & design choice \\
Cladding index $n_{2}$ ($u_{c}$) & $\le 1.335$, $\ge 8$ \textmu m thick (0.394) & nanoporous silica with protective coating \\
rms slope error, faces; walls & 10 \textmu rad; 20 \textmu rad & Refs.~\citenum{r43,r44} \\
Surface spectrum & power law, exponent 2.5, outer scale 100 mm & Refs.~\citenum{r43,r44} \\
Roughness & 0.3 nm rms & Ref.~\citenum{r76} \\
Wedge, faces; walls & 5 \textmu rad; 10 \textmu rad & Refs.~\citenum{r91,r92}, Supplement S4 \\
Squareness & 100 \textmu rad & Refs.~\citenum{r91,r92} \\
Edge chamfer & $\le$ 0.4 \textmu m & from simulation (Supplement S4) \\
\midrule
\multicolumn{3}{@{}l}{\textbf{Lanes}} \\
Cell width $d$ & $3.56\times 10^{-3}$ ($4.63\times 10^{-3}$ at the rim) & design choice (Eq.~(\ref{eq:7})) \\
VCSEL beam fill; guard band & 0.46 of a cell; 0.27~$d$ on each side & design choice \\
\midrule
\multicolumn{3}{@{}l}{\textbf{Coupler lens}} \\
Elements & three anamorphic aspheres (N-LAK14, SF6) & Ref.~\citenum{r82} \\
Focal length; cell image & about 2.5 mm; about 13 \textmu m & design choice (Eq.~(\ref{eq:8})) \\
Steepest surface slope & 55\textdegree{} & molding limit 65\textdegree{} \\
Focal-plane area in use & $2.6 \times 1.3$ mm & design choice \\
\midrule
\multicolumn{3}{@{}l}{\textbf{Assembly}} \\
Emitter array shift; rotation & 5 \textmu m; 2 mrad & Ref.~\citenum{r113} \\
Lens spacing error & 10 \textmu m & Refs.~\citenum{r114,r121} \\
Photodiode grid offset & random fraction of a pixel & calibration absorbs any offset \\
\bottomrule
\end{tabularx}
\end{table}

The cell width gives about 9,500 cells in one quadrant (Eq.~(\ref{eq:7})). The cell width trades lanes for reach: halving $d$ gives four times the lanes and a quarter of the reach (Eq.~(\ref{eq:13})). With the cell width of V1, slope errors of 10 \textmu rad broaden a lane at $u_{z} = 0.3$ by $\sigma_{u} \approx 0.12$ d over 1 m (Eq.~(\ref{eq:12})). A thicker guide would reach farther, but the facet is the stop of the coupler lens, and a taller stop blurs the cell images more. Lanes toward the rim of the disk reflect more often and spread more. We therefore grade the cell width along the two axes independently, up to 1.3 times at the rim, by varying the emitter pitch. The grading costs 12\% of the cell total. The rows and columns next to the fold lines stay empty to take up Tx shifts and bends of the guide, which leaves 7,426 lanes. V1 also leaves the lanes next to the Tx/Rx diagonal and the outer ring empty and uses 6,875.

The guard band sets the crosstalk budget. The VCSEL beam fills only the central 0.46 of a cell, which leaves a guard band of 0.27 d on each side, about twice the broadening $\sigma_{u}$ of this lane over 1 m.

One shared coupler lens at each guide end serves both directions. Its short focal length keeps the cell images small (Eq.~(\ref{eq:8})), and with them the photodiodes and their capacitance. In Eq.~(\ref{eq:8}), $p_{e}$ is the pitch of the cell images, about 13 \textmu m. The VCSELs sit on a checkerboard (Fig.~\ref{fig:4}), so their nearest neighbors are $\surd 2$ times farther apart. The cladding is thick enough that the outermost lanes at 850 nm do not tunnel through it.

The design must tolerate fabrication and assembly errors. We set the error budget of Table~\ref{tab:I} from vendor data, the literature and our own estimates. We also check other errors one at a time: a facet angle error of 0.2 mrad, lens surfaces decentered by up to 6 \textmu m and lens elements by 5 \textmu m, a guide bend radius down to 30 m, a twist of up to 30 mrad/m, a temperature difference of up to 2 K across the guide, a slide of the bench of up to 0.05 mm, and the drift of the fold phase over 0.75 to 1.5 K between calibrations.

\section{Simulation Methods}\label{sec:IV}

\subsection{Link Monte Carlo}\label{sec:IV-A}

A ray Monte Carlo builds the channel matrix $H$ of Eq.~(\ref{eq:9}). Each lane starts as a bundle of rays inside its cell. The far field of the VCSEL sets how the beam fills the cell and the stop. We trace the rays through the lenses, whose aperture stop is the facet, and blur them by the diffraction of the guide aperture. Each face and each side wall carries its own random surface with the power-law spectrum and the rms slope of Table~\ref{tab:I}, and every ray reflects from the local surface normal. At each reflection, roughness scatters a ray into another lane or out of the guide with the probabilities of a full-wave model for 0.3 nm rms and a correlation length of 2 \textmu m (Supplement S2). At the Rx each split piece of a beam fills only part of the aperture, so we sample the diffraction angle of each ray from the pattern of that narrower aperture. The model ignores polarization. The link has no polarization optics, and its silver facets and fold mirror pass $s$ and $p$ within about 0.1 dB in total at 850 nm.

The receiver assigns pixels and subtracts neighbors by Eqs.~(\ref{eq:10}) and (\ref{eq:11}). It uses $6 \times 6$ pixels per cell image, and the photodiode grid is shifted from the cell images by a random fraction of a pixel, because assembly does not align the two to within a pixel. We compute the BER of each lane from its signal, the receiver noise and its interferers, the other lanes whose light reaches its pixels. We evaluate every bit pattern of the ten strongest interferers and treat the rest as Gaussian noise. The receiver noise sets the BER, and the result does not depend on how many interferers are treated exactly (Supplement S1).

We draw 25 random samples of the V1 guide for statistical analysis. The samples stand for 25 manufactured copies of one guide. Each sample has its own random surfaces and carries the wedge, squareness and edge chamfer of Table~\ref{tab:I}.

\subsection{Full-Wave Models}\label{sec:IV-B}

Full-wave models supply one input to the Monte Carlo and check its ray approximations. Three-dimensional FDTD (Ansys Lumerical FDTD, cross-checked with MEEP~\cite{r34}) of a rough core--cladding interface gives the probability that one reflection scatters light into another lane or out of the guide. We solve a Bloch-periodic supercell at 10 nm rms, decompose the scattered field into its diffraction orders and scale the result to 0.3 nm rms (Supplement S2).

Two-dimensional wave models check the diffraction due to split beams at the receiver end as well as the scattering by chamfers narrower than about 0.3 \textmu m. The ray model reproduces the diffraction due to split beams within about 0.2 dB on the worst lane (Supplement S1), and it overstates the scatter of narrow chamfers (Supplement S4). The same model shows that the light a chamfer scatters goes toward the transposed lane, as the ray model assumes, with part of it spread into side lobes. Squareness and slope errors act over millimeters, where the ray model holds. A wave model of the squareness error gives the same resonance lines as the ray model. Near a line it moves more light out of a lane\textquotesingle s cell, by 0.2 dB on average and 0.5 dB on the worst lane (Supplement S1).

\subsection{From Bit-Error Ratio to Energy}\label{sec:IV-C}

Each lane uses non-return-to-zero on--off keying without forward error correction. We target a BER of $10^{-15}$ per lane at every length~\cite{r6,r7}. At 2,600 Tb/s per die this is about 2.6 raw bit errors per second, so the link layer detects errors and retries, as UCIe does at this BER~\cite{r6,r7}. Retries at this rate take a negligible share of the traffic. We model the VCSEL with rate equations fitted to a published 3.5 \textmu m device~\cite{r97} and its driver with HSPICE and 16 nm predictive FinFET models (Supplement S5). We model the receiver with HSPICE and 7 nm predictive FinFET models~\cite{r93} at 0.70 V and 85 \textdegree C. It uses an inverter amplifier with resistive shunt feedback~\cite{r94}. For each lane rate and photodiode capacitance we take the largest feedback resistor that keeps the bandwidth at 0.7 times the lane rate~\cite{r95}, and we integrate the noise up to the lane rate. A 16-fin amplifier has 0.59 \textmu A rms of input noise at 20 Gb/s (Supplement S1).

We state the power of a lane as the optical modulation amplitude (OMA) of its emitter, the on level minus the off level. The receiver model uses the extinction ratio of the VCSEL drive, 4.1 dB, and a relative intensity noise (RIN) of $-140$ dB/Hz, and the light at the guide input is 0.93 of the VCSEL output (launch efficiency). This RIN has not been measured at the drive of V1 (Supplement S7). The Monte Carlo is static, so we add the intersymbol interference (ISI) of the VCSEL afterwards, as the last row of Fig.~\ref{fig:5}(a). The energy per bit is the sum of the emitter with its driver, the receiver circuits, the serializer and deserializer, and 0.4 mm of electrical routing from each lane to its SerDes.

\section{Results}\label{sec:V}

\subsection{Power Budget of the Worst Lane}\label{sec:V-A}

\begin{figure*}[t]
\centering
\includegraphics[width=\textwidth]{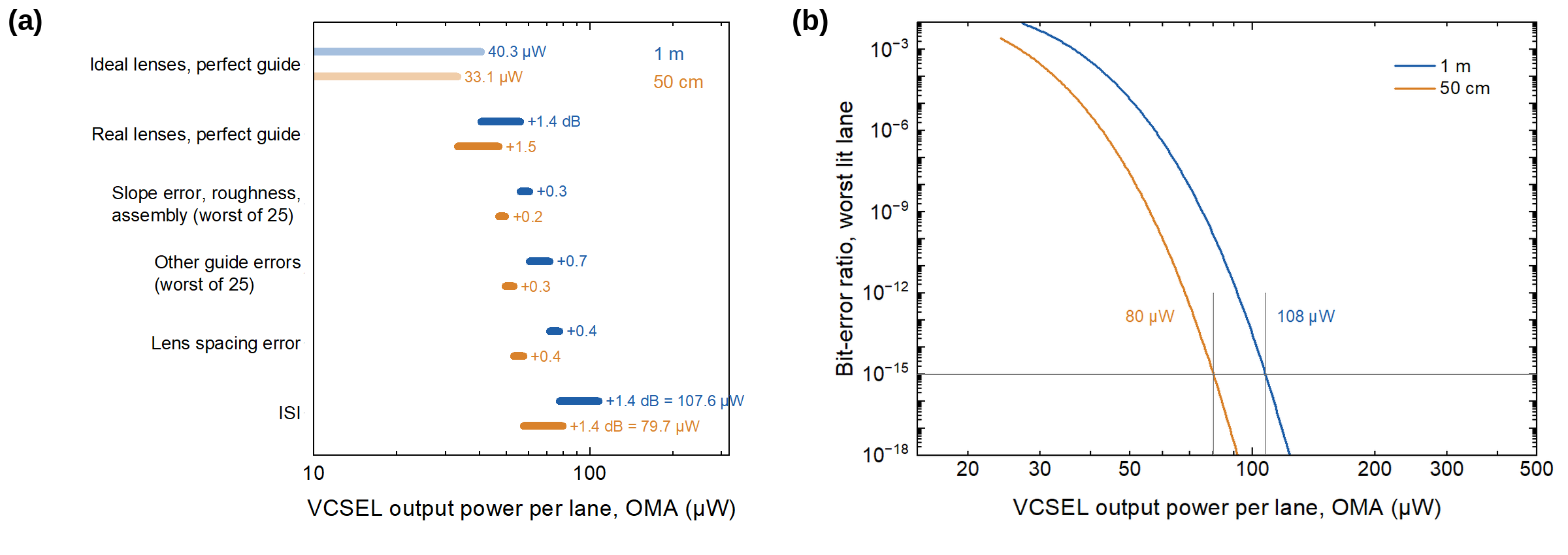}
\caption{(a) VCSEL output power (OMA) per lane that the worst lit lane needs for a BER of $10^{-15}$ at 20 Gb/s at 1 m (blue) and 50 cm (orange), over the 3,525 read lanes with 32\% dark lanes. Each row adds one effect: the real lenses; the slope error (10 \textmu rad on the faces, 20 \textmu rad on the walls), roughness and assembly errors; the other tolerances of Table~\ref{tab:I}; the lens spacing error; and the ISI of the VCSEL at 85 \textdegree C and the drive of Section~\ref{sec:V-B}, with $\pm 6$ ps of sampling error. (b) BER of the worst lit lane at 1 m and 50 cm versus VCSEL output power.}
\label{fig:5}
\end{figure*}

Some lanes of a guide stay unlit. We call them dark lanes and the others lit lanes. For each sample we find the power that its worst lit lane needs, and we report the worst of the 25 samples. Fig.~\ref{fig:5}(a) is an ablation study of the VCSEL output power that the worst lit lane needs for a BER of $10^{-15}$ at 20 Gb/s over 50 cm and 1 m. The coupler lenses and the VCSEL ISI at 20 Gb/s contribute the most to the link budget. The guide errors add about 1 dB at 1 m.

\subsection{Speed Sets the Drive}\label{sec:V-B}

The VCSEL must run well above threshold to switch at 20 Gb/s. Its speed, not the light that the lanes need, sets its drive currents, 0.89 mA off and 1.54 mA on at 85 \textdegree C. At 85 \textdegree C it emits about 290 \textmu W of modulated power. The worst lit lane needs 108 \textmu W, including the lens spacing error of Table~\ref{tab:I} and the ISI for a pseudo-random bit sequence of length $2^{15}-1$ (PRBS15) (Fig.~\ref{fig:5}(a)), so the drive current keeps 4.3 dB of margin at 1 m. The threshold rises and the speed falls with temperature~\cite{r108}, so a temperature sensor in each coupler sets the drive, with a small offset for the sensor error~\cite{r109}. At 105 \textdegree C the margin is 2.6 dB, and the coolant can run 11 K above its 35 \textdegree C before the junction reaches 105 \textdegree C. Above 85 \textdegree C the VCSEL model extrapolates measured data.

\subsection{Heat Sets the Bandwidth per Guide}\label{sec:V-C}

Heat sets how many lanes of V1 can be lit. Each VCSEL with its driver dissipates about 1.4 mW even near threshold and about 2.8 mW at 20 Gb/s. The junction must stay at or below 85 \textdegree C under standard cooling (heat transfer coefficient $3\times 10^{4}$ W/m$^{2}$K, coolant at 35 \textdegree C). We estimate the VCSEL self-heating at 4.4 K/mW for a hybrid-bonded device (p-side on the base die, substrate removed, emission through the n-side mirror), from measured devices of 6 to 14 \textmu m aperture scaled to 3.5 \textmu m~\cite{r99},~\cite{r100}, and include the estimated heat of the receivers at the same end. With twice as many reads as writes, a guide end can light about 2,390 of its 3,525 read VCSELs (the VCSELs at the memory end, which send the reads to the compute die) at 20 Gb/s, and the guide carries 72 Tb/s, reads and writes together. In all, about 3,580 of the 6,875 lanes are lit at a time. These VCSELs sit in a band beside the HBM stacks, so their heat does not pass through the DRAM. The other 32\% are dark lanes, those that need the most light.

Speed and heat together set the lane rate. The VCSEL and its driver use 0.19 pJ/bit at 10 Gb/s and 0.14 pJ/bit at 20 Gb/s, because their power changes little with the rate. A faster lane still dissipates somewhat more, so heat lets fewer lanes light. At 20 Gb/s the whole link uses 0.005 pJ/bit less than at 16 Gb/s. At 25 Gb/s it uses about 0.005 pJ/bit less again, but 46\% of the read lanes stay dark and the margin at 105 \textdegree C falls to 1.7 dB, so V1 runs at 20 Gb/s.

\subsection{Dark Lanes and Guide Tolerances}\label{sec:V-D}

Calibration cannot absorb every guide error. Some errors hurt a few lanes far more than the rest, and these lanes fall into three groups. The first group lies within two pitches of the diagonal $u_{y} = u_{z}$, the boundary between the Tx and Rx halves of the shared coupler. Runs with one error at a time show that the chamfer and the wedge cause the failures next to and on the diagonal, respectively. A 45\textdegree{} chamfer facet likely swaps $u_{y}$ and $u_{z}$. This swap mirrors a lane across the boundary into the VCSEL half of the coupler, where there is no photodiode. The wedge shifts the lane angles a little at each round trip, so the diagonal lanes drift across the boundary. The second group is the outer ring of lanes, $\max(|u_{y}|, |u_{z}|) \ge 0.36$, which fails at 1 m. We leave both groups empty (Fig.~\ref{fig:4}). They make up 7.4\% of the lanes.

The third group lies on the squareness resonances $r = 1$ and $r = 3$. Per lane, a squareness error of 100 \textmu rad costs a median of 0.2 dB at 50 cm and 0.4 dB at 1 m, but up to 4.3 dB on the resonance lines. At 1 m about 6 lanes per guide never reach a BER of $10^{-15}$.

Heat leaves 32\% of the read lanes dark (Section~\ref{sec:V-C}). Calibration measures every lane, so the link can choose which lanes stay dark. The choice is fixed at calibration. This choice does better than fixed empty bands around the resonance lines. With the dark lanes chosen, the other tolerances of Table~\ref{tab:I} cost the worst lit lane 0.3 dB at 50 cm and 0.7 dB at 1 m. The squareness makes up nearly all of this cost. Only the read lanes need the choice. The writes carry half the traffic of the reads, so about 64\% of the write lanes stay dark in any case.

We specify 100 \textmu rad of squareness, the perpendicularity that Belle II specified for its 1.25 m quartz radiator bars (20 arcsec)~\cite{r91,r92}. The edges must stay sharp to about 0.4 \textmu m (Supplement S4).

\subsection{Coherence}\label{sec:V-E}

Partly coherent light adds two penalties that the Monte Carlo leaves out: the beat noise of the fold and the drift of the fold phase. The receiver model adds intensities (Eq.~(\ref{eq:9})), and partly coherent light adds beat terms between lanes that share pixels. With all lanes at one wavelength the beats cost about 1 dB on a median lane and 3 to 5 dB on a bad lane at 1 m. V1 therefore needs a small wavelength offset between lanes that share pixels. The beat coupling runs along the rows and columns of the array. V1 therefore uses three wavelengths in diagonal stripes, so that lanes within two cells on a row or column differ in wavelength. The beats then cost 0.1 to 0.4 dB (Supplement S5). Neighboring wavelengths must stay at least 0.3 nm apart, and a design step of 0.7 nm keeps them apart against the spread between devices. A patterned etch in the output mirror can set these steps after growth; such an etch has been shown next to the cavity~\cite{r110}. For the same reason one single-mode laser cannot feed neighboring lanes. In the shared coupler the fold mirror sits at zero gap, so the direct and folded pieces of a lane interfere with a phase that drifts with the junction temperature. The receiver recalibrates when the temperature has moved by 0.75 to 1.5 K. This keeps the drift penalty at 0.11 to 0.24 dB and takes at most about 0.15\% of the link time. Lanes send scrambled data or an idle pattern at all times, so the junction temperature does not follow the traffic.

\subsection{Other Tolerances}\label{sec:V-F}

Slope error. The guide has an rms slope error of 10 \textmu rad on the faces and 20 \textmu rad on the side walls. We assume twice the slope error on the walls because they are polished as narrow strips of a sliced stack. Mid-spatial-frequency data for polished large optics imply 3 to 7 \textmu rad~\cite{r43,r44}. Slope data for polished bars remain to be measured. Supplement Fig. S9(a) shows the power that the worst lit lane needs against the slope error. Twice the slope error costs at most 0.4 dB at 50 cm and 0.8 dB at 1 m, and the power at 1 m stays below half of the VCSEL output.

Roughness. At 0.3 nm rms, one reflection scatters $3\times 10^{-6}$ to $3\times 10^{-5}$ of the light into other lanes (three-dimensional FDTD). Over 1 m this scatter costs the worst lanes 0.07 dB. Pad polishing of fused silica reaches 0.2 to 0.6 nm rms~\cite{r76}.

Assembly. LiA needs no active alignment of the guide to the emitters. Calibration absorbs most errors on the Rx side. On the Tx side, the empty rows and columns next to the fold lines take up a shift of the lane grid. A shift of the emitter array by 5 \textmu m, a rotation of 2 mrad and a facet angle error of 0.2 mrad each cost less than 0.05 dB on average and less than 0.1 dB at the worst lit lane (Supplement S2). A lens spacing error of 10 \textmu m at both ends costs about 0.4 dB, and an error of 20 \textmu m costs 0.6 to 1.4 dB. We therefore hold the lens spacing to 10 \textmu m (Table~\ref{tab:I}). A spacer between the lens and the array sets this spacing. Wafer-level optics hold the focus within about 10 \textmu m with glass spacers and no active alignment~\cite{r121}.

Rx lens centering. A lens surface that is decentered toward the fold mirror splits each image into its direct and folded pieces, and calibration cannot absorb the split. Surfaces centered within about 2 \textmu m widen the split by about 0.25 cell and cost at most 0.7 dB. This centering needs elements seated against the mirror plate, or active alignment along this axis. If a lower-cost passive assembly is desired, its typical accuracy of 5 to 6 \textmu m costs more light, about 1.4 to 1.7 dB. V1 has 4.3 dB of margin at 85 \textdegree C. Even with every other penalty at its upper bound at once, 2.1 dB is left for this error (Section~\ref{sec:V-G}), which covers either choice.

Bends and twist. Bow and camber broaden the lanes next to the fold lines, where the empty rows and columns absorb them. A radius of 30 m costs 0.1 to 0.2 dB, and a bow of 10 m radius costs 0.7 to 1 dB. A twist of 30 mrad/m costs nothing measurable, and 0.1 rad/m costs 2.4 dB at 1 m. The guide twists easily: 30 mrad/m takes only about 0.06 N$\cdot$mm of torque, so the mount must not apply any stress. Changing the direction of the guide uses an angled mirror instead of bending the guide. A corner facet that holds its angle within about 0.3 mrad costs at most 0.8 dB at 1 m. The twist and corner runs use one surface realization.

Temperature and skew. The empty rows and columns absorb up to about 3 K across the guide, and a thermal model puts at most 2 K there. The lanes arrive up to about 430 ps apart over 1 m, 8.6 unit intervals at 20 Gb/s. A per-lane delay set at calibration removes this fixed skew. The same calibration sets the sampling phase of each lane, and recalibration tracks it, because the eye of the VCSEL shifts by about 7 ps from 85 to 105 \textdegree C. The delay step, the drift between recalibrations, the mismatch of the two half-rate clock phases and the clock jitter leave a sampling error of about $\pm 6$ ps at a BER of $10^{-15}$. The ISI row of Fig.~\ref{fig:5}(a) includes this error. It costs about 0.2 dB at 85 \textdegree C and 1 dB at 105 \textdegree C.

Feedback. Light that the far-end photodiodes reflect returns through the guide to the VCSEL that sent it. With an antireflection coating of 2\% on the photodiodes, at most about 0.7\% of the emitted power returns to the VCSEL cell, a return loss of 21 dB. This bound assumes that all of the returned light enters the lasing mode. Transmitters for 850 nm multimode links must tolerate a return loss of 12 dB (Clause 95 of~\cite{r117}). The light that the VCSEL reflects a second time reaches the far end about 10 ns later with at most 0.7\% of the signal, and it costs about 0.03 dB.

\subsection{Link Energy and Margin}\label{sec:V-G}

Table~\ref{tab:II} gives the energy and heat of V1 at 1 m. The VCSEL and its driver take 0.142 pJ/bit. The receiver uses a 16-fin amplifier with a 2.5 k$\Omega$ feedback resistor. With its latch, clock, neighbor taps, recalibration and the electrical routing to the SerDes it takes 0.039 pJ/bit. The serializer and deserializer add 0.027 pJ/bit in 7 nm CMOS (estimate). The link then uses about 0.21 pJ/bit. This holds when every lit lane carries traffic. A lit lane without traffic sends an idle pattern to keep its junction temperature steady (Section~\ref{sec:V-E}), so its VCSEL draws the same power, and idle lanes raise the energy per bit. Six penalties that the Monte Carlo leaves out take up to 2.9 dB of the 4.3 dB margin of Fig.~\ref{fig:5}(a): the beat noise of the fold (0.1 to 0.4 dB), the drift of the fold phase between calibrations (0.11 to 0.24 dB), the bench slide (up to 0.5 dB), mode-partition noise (below 1 dB for a mode radius of 3 \textmu m), near-end crosstalk (below 0.1 dB) and the centering of the lens elements (up to 0.7 dB). This is a worst-case sum at 85 \textdegree C and leaves 1.4 dB. With passive lens centering (1.4 to 1.7 dB, Section~\ref{sec:V-F}) the sum is 3.6 to 3.9 dB and leaves 0.4 to 0.7 dB.

\begin{table}[t]
\centering\footnotesize
\caption{Energy and heat of V1 at 20 Gb/s, 1 m, standard cooling}\label{tab:II}
\begin{tabularx}{\linewidth}{>{\raggedright\arraybackslash}X>{\raggedright\arraybackslash}p{0.26\linewidth}}
\toprule
Item & Value \\
\midrule
Link energy & 0.21 pJ/bit \\
\quad VCSEL and driver & 0.142 pJ/bit \\
\quad Serializer and deserializer & 0.027 pJ/bit \\
\quad Receiver: amplifier, latch, clock, taps and recalibration, electrical routing & 0.039 pJ/bit \\
Wires from the logic to the band (not in the link energy) & 0.05--0.17 pJ/bit \\
Lit read VCSELs per guide end & 2,388 of 3,525 (32\% dark) \\
Heat per guide at HBM end & about 8 W \\
Junction rise & 42 K in the coupler + 8 K self-heating \\
Traffic per guide & 72 Tb/s, 37 guides per die \\
\bottomrule
\end{tabularx}
\end{table}

\section{Discussion}\label{sec:VI}

\subsection{Comparison with Fiber Bundles}\label{sec:VI-A}

Two kinds of fiber link are likely the most energy-efficient optical alternatives to LiA. Each lane has its own directly modulated emitter, so they need no external lasers, no ring tuning and no wavelength multiplexers. WDM links with microring transceivers use at least 0.35 pJ/bit, including the laser~\cite{r15}. In multicore fibers (MCFs), each lane has its own core, aligned to its VCSEL and photodiode. In imaging fibers, each \textmu LED lane spans many small cores, and no core is aligned to an emitter. A bundle of MCFs uses the same emitters, lane rate and receivers as V1, so we compare it in detail. We compare the two under the same assumptions: the same VCSEL and driver model, the same tracking of the drive with temperature, the same drive checks (a PRBS15 pattern, a threshold 15\% higher and 105 \textdegree C) with at least the margins of V1 in each, the same receiver rule, the SerDes and the electrical routing to it counted on both sides, and the same cooling. The bundle uses the densest core pitch demonstrated with VCSELs, 39 \textmu m~\cite{r98}, with seven cores in a 125 \textmu m cladding (assumed), transmit and receive cores interleaved, and 1.5 dB of coupling loss. The bundle model has no other errors: no spread in core or hole position, no crosstalk between cores and no bend loss. The comparison therefore favors the bundle. One silicon plate per die, with holes on a 160 \textmu m square grid, holds the fibers so that each core sits over its VCSEL. We assume a memory bandwidth of 2,600 Tb/s per die (scaled from B200) with reads twice the writes, the couplers in a band on the base die around the compute die, and the junction at 85 \textdegree C or below. Table~\ref{tab:III} lists each design at 20 and 25 Gb/s, and Fig. S11 draws a package with two such dies as in B200.

\begin{table*}[t]
\centering\footnotesize
\caption{Operating points for an example of 2,600 Tb/s per die with standard cooling. E1 is the LiA link using \textmu LED emitters (Section~\ref{sec:VI-E}). Band depth is the depth of the coupler band on the base die around the compute die. The bundle drive currents are set by the same rule as V1. V1 and the bundle are given to three digits because they differ by only about 0.007 pJ/bit.}\label{tab:III}
\begin{tabularx}{\linewidth}{>{\raggedright\arraybackslash}p{0.26\linewidth}>{\raggedright\arraybackslash}X>{\raggedright\arraybackslash}X>{\raggedright\arraybackslash}X>{\raggedright\arraybackslash}X}
\toprule
Design & Lane rate & Link energy (pJ/bit) & Band depth (mm) & Guides or MCFs \\
\midrule
LiA V1 & 20 Gb/s & 0.209 & 5.4 & 37 \\
LiA V1 & 25 Gb/s & 0.204 & 5.4 & 37 \\
Bundle, Si hole plate & 20 Gb/s & 0.202 & 3.9 & 18,600 \\
Bundle, Si hole plate & 25 Gb/s & 0.196 & 3.2 & 14,900 \\
LiA E1 (\textmu LED, under the logic) & 4 Gb/s & 0.14 (up to 50 cm) & under the logic (2.2 die areas) & 88 \\
\bottomrule
\end{tabularx}
\end{table*}

\begin{figure}[t]
\centering
\includegraphics[width=\columnwidth]{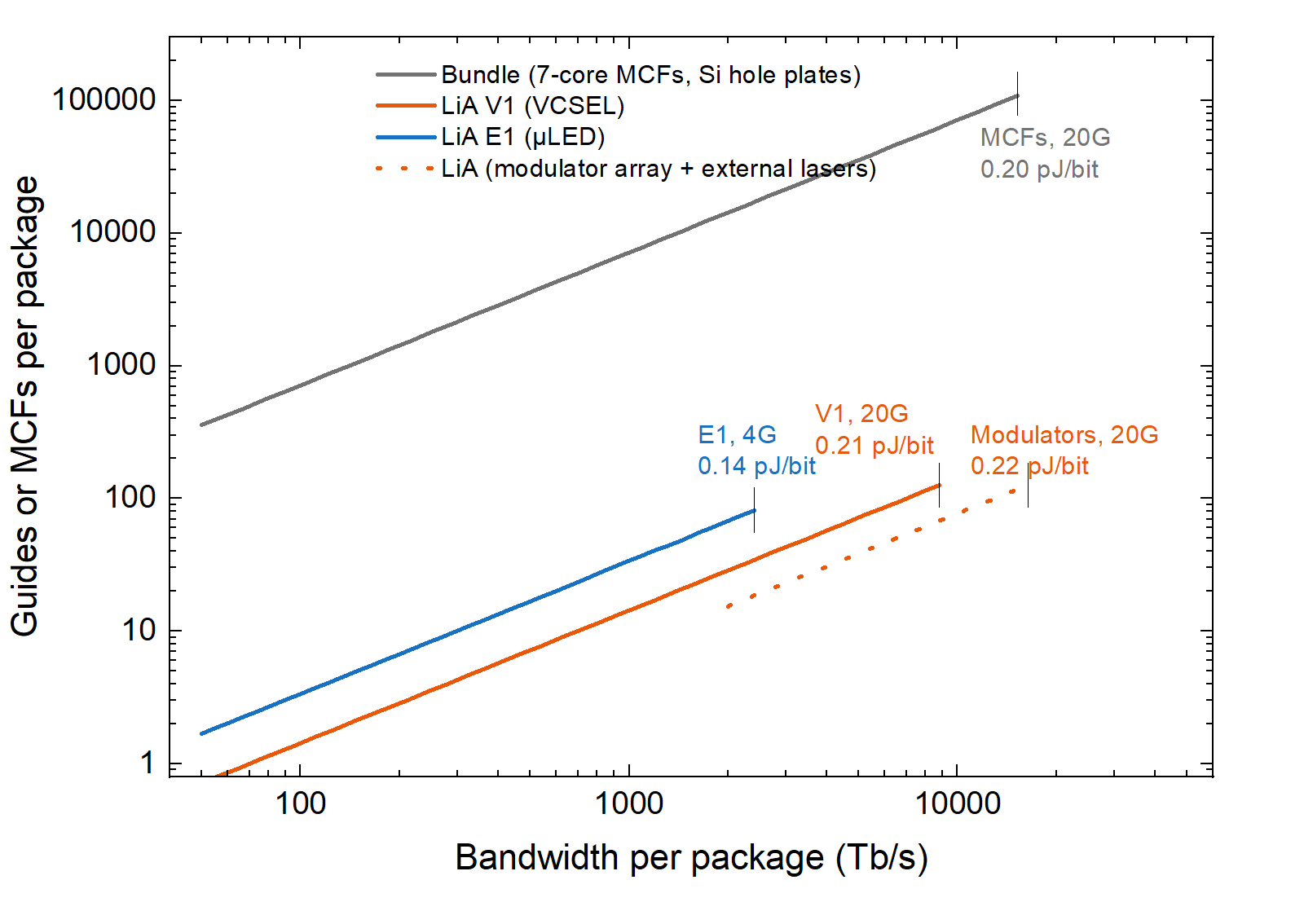}
\caption{Comparison of waveguide count. Guides of V1 and E1, or seven-core fibers (MCFs, 39 \textmu m core pitch), per package with two compute dies; labels give the lane rate and the link energy. Lines end at four staggered rows of V1 couplers, at the area of both dies for E1, and at a 13 mm plate ring for the MCFs. The dotted line is a LiA implementation using a modulator array fed by external lasers at 20 Gb/s (Section~\ref{sec:VI-E}).}
\label{fig:7}
\end{figure}

The energy is about equal (Table~\ref{tab:III}), so the difference is the part count. V1 needs 37 guides, each on a bench that plugs into its couplers with alignment pins. The bundle at 20 Gb/s needs about 18,600 seven-core fibers (130,000 cores), each inserted into the plate and routed to the memory end. The ratio is about 500 here and stays of that order at every bandwidth (Fig.~\ref{fig:7}). V1 needs no spare parts. A failed VCSEL is replaced by the best dark lane at the next calibration, so the spares need no extra parts. At 1 to 100 FIT per VCSEL and up to 1\% wear-out failures in 10 years at 85 \textdegree C, about 2\% of the lit lanes need replacing. This raises the power that the worst lit lane needs by about 0.05 dB.

The part count follows from where each link needs registration. A calibrated receiver could absorb the core-position errors of a bundle as it absorbs the mapping errors of LiA. At the transmitter, however, each core of a bundle must sit over its own VCSEL, and calibration cannot recover light lost there. In LiA one lens maps the whole array.

The layouts differ less. V1 fits its 37 couplers in two staggered rows around the die. Supplement S10 compares the package layouts (Fig.~S11). One row of 18 V1 couplers carries up to about 1,300 Tb/s with standard cooling, two rows of 40 about 2,900 Tb/s, and four staggered rows about 6,800 Tb/s. Beyond that, V1 needs modulators fed by external lasers (Section~\ref{sec:VI-E}). At 0.2 pJ/bit, 6,800 Tb/s already takes about 1.4 kW of I/O power per die, so the energy per bit, not the optics, sets the practical limit for both.

An imaging fiber, a coherent bundle of many fused cores, cannot be registered core by core to its emitters. Demonstrations carry about 300 \textmu LED lanes at 4 Gb/s over one imaging fiber shorter than 10 m~\cite{r20} and 2 Gb/s per lane over 20 m~\cite{r18}. At 2,600 Tb/s per die such links would need about 2,000 to 3,000 fibers, 50 to 80 times the parts of V1. Their lanes run at the bus rate, so they save the SerDes energy of V1 but carry about 1/60 of its traffic per part. Supplement S10 compares LiA with other electrical and optical links.

\subsection{Guide Fabrication}\label{sec:VI-B}

\begin{figure}[t]
\centering
\includegraphics[width=\columnwidth]{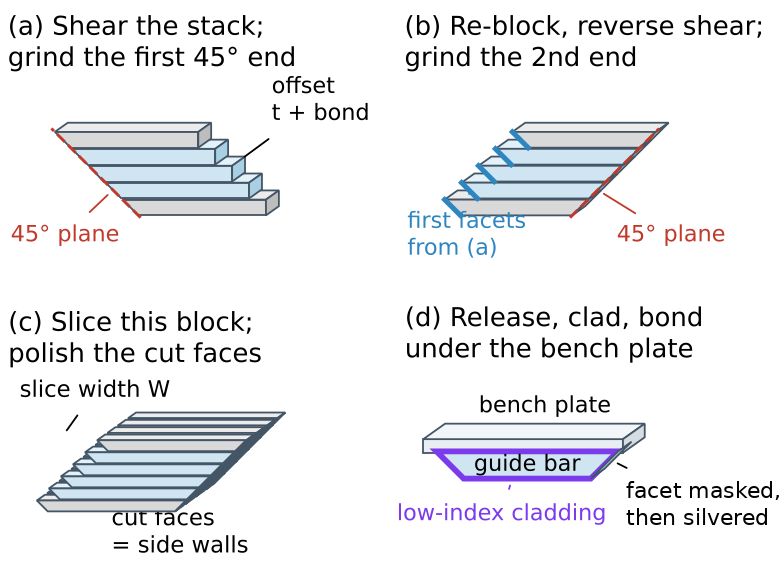}
\caption{A possible guide fabrication process (schematic, not to scale). (a) Polished fused-silica plates of the core thickness $t$ are bonded in a stack sheared by $t$ plus the bond line, so one 45\textdegree{} plane grinds and polishes the first facet of every plate. (b) The plates are re-blocked with the opposite shear, and the second facets are ground and polished. (c) A wire saw cuts this block into slices of width $W$, and the cut faces are polished into the side walls. (d) The bars are released and clad with the facets masked. The facets are then silver-coated, and the bars are bonded under the bench plate.}
\label{fig:8}
\end{figure}

Each guide is a separate polished glass bar. Fig.~\ref{fig:8} shows one possible fabrication flow. Polishing large glass plates to the roughness and slope error that the faces need is well established~\cite{r43,r44}. Four steps need development. First, the side walls are polished as narrow strips of a sliced stack, so they may not reach the slope error of the faces. Our results already assume twice the slope error on them. Second, the walls must be square to the faces within 100 \textmu rad. Belle II specified this perpendicularity for its 1.25 m quartz radiator bars~\cite{r91,r92}. Third, the long edges must stay sharp, because a chamfer sends light to the transposed lane. A 1 m guide needs edges sharper than about 0.4 \textmu m (Supplement S4). A hard sacrificial film or optical contact of the plates may protect the corner. Fourth, a 1 m guide needs faces parallel within about 5 \textmu rad. Bars specified at 19 \textmu rad reach 50 cm but not 1 m (Supplement S4). Alternatively, glass wafers 300 mm across and 0.5 to 1 mm thick are polished to a thickness variation of 0.4 \textmu m~\cite{r115}, a wedge of about 1.4 \textmu rad, so bars cut from them meet this parallelism. A longer guide would join such bars end to end, as BaBar joined four 1.225 m bars into each 4.9 m DIRC radiator~\cite{r116}. A shallow groove etched in the bench can align the segments.

The cladding of V1 must have an index of 1.335 or less and be at least 8 \textmu m thick. A nanoporous silica film, coated in several layers and sealed by atomic layer deposition, can satisfy both (Supplement S4).

\subsection{Package and Drift}\label{sec:VI-C}

Calibration cannot follow a footprint that moves after calibration, so the image must stay still. The Rx lens is fixed over the photodiodes, and the end of the guide slides under it when the two packages move apart. For example, a slide of 0.03 mm moves the worst image by about 0.06 of a cell and costs about 0.3 dB at 1 m. Adjusting the neighbor weights without a new calibration recovers less than a third of this, because the weights cannot return light that falls on another lane\textquotesingle s pixels.

System boards, such as FR-4 and low-loss laminates, expand about 15 ppm/K more than fused silica. When both packages sit on one system board, a 30 K rise moves couplers 1 m apart by about 0.4 mm relative to the guide, more than ten times the 0.03 mm slide above. The guide is bonded under a fused-silica bench plate that matches its expansion. The bench mates with alignment pins to the coupler under each die, as an MT ferrule does. The bench keeps the guide straight and registers its ends, but it cannot stop the couplers from moving apart, so the board under the packages must also limit the slide. Up to about 50 cm, a glass board of about 3.3 ppm/K can hold the slide. For longer links each package sits on its own module board pinned to a low-expansion rail, which holds the slide within about $\pm 0.02$ mm (Supplement S9). Temperature changes the size of the image by only about 0.001 of a cell per kelvin at the edge of the array.

A calibration that lights each emitter in turn takes about 7 ms. Training all lanes at once with orthogonal codes takes about 60 \textmu s. V1 can be configured to recalibrate on a temperature trigger. To avoid even this pause, the receiver can calibrate one group of lanes at a time while spare lanes carry that group\textquotesingle s traffic.

\subsection{Coupler Placement}\label{sec:VI-D}

The couplers connect to the compute die in one of two ways. In the first, they sit in a band on the base die beside the compute die, and wires across the base die carry the data to them. The band of V1 is 5.4 mm deep at 2,600 Tb/s per die. Its wires add 0.05 to 0.17 pJ/bit. In the second, the arrays sit under the logic, and hybrid bonds of less than 0.05 pJ/bit replace the wires. The couplers then cover die area.

At the compute end, V1 pays the receiver and deserializer for the reads and the VCSEL, driver and serializer for the writes. At 2,600 Tb/s per die, with reads twice the writes, this is about 230 W of heat.

At the memory end, we assume that neighboring HBM stacks share guides. A coupler sits between two neighboring stacks, and its lanes are split between them. A guide carries 72 Tb/s and an HBM6 stack provides 64 Tb/s, so the 41 stacks of a die need 37 guides rather than 41. The couplers sit in a band beside the stacks, within about 2 mm of each base die, so a shared interposer or bridge carries the data at the density and reach of UCIe-A. The couplers do not sit under a stack. This end lights the read VCSELs and gives off about 8 W per guide end (Table~\ref{tab:II}). Beside the stacks, this heat flows to the cold plate on the same path as at the compute end, so the junction rise is the same. Under a stack, it would heat the DRAM, which has the lowest temperature limit in the package.

\subsection{Emitter Options}\label{sec:VI-E}

A \textmu LED option, E1, trades reach and capacity for a lower energy per bit. It uses blue \textmu LEDs at 450 nm and 4 Gb/s per lane, as in a commercial \textmu LED link~\cite{r17}, with one guide per direction and the same guide core and lane grid. Its \textmu LEDs run at the 4 Gb/s bus rate, requiring no SerDes, and they stay far below the heat limit of the coupler. Unlike a VCSEL, each \textmu LED emits only the power that the worst lane needs. Light therefore sets the transmitter energy of E1, and the guide errors raise it. The worst lane needs about 33 \textmu W at 50 cm, and the link uses about 0.14 pJ/bit. At 1 m the outermost ring of lanes fails in some guides, so we state E1 for links up to 50 cm. The emitter bandwidth limits the lane rate to about 5 Gb/s with measured devices, so a \textmu LED guide carries at most about 37 Tb/s. Supplement S7 gives the \textmu LED, its microlens and driver, and the power and energy budgets of E1.

Heat leaves 32\% of the read lanes of V1 dark (Section~\ref{sec:V-C}), so a cooler transmitter would let each guide carry more traffic. Lasers outside the package can feed LiA through electro-absorption modulators, as long as no two nearby lanes share a laser (Supplements S1 and S8). A modulator dissipates about 0.2 mW per lane at 20 Gb/s, less than a tenth of a VCSEL, so the Tx array stays cool, and a guide could carry about 130 Tb/s. The modulator needs a resonant cavity, because one pass through a quantum-well stack changes the transmission only about twofold~\cite{r71}. Resonant surface-normal modulators work at 1 to 2 V~\cite{r72}, but none yet in transmission at 20 Gb/s.

\subsection{Guide Capacity}\label{sec:VI-F}

\begin{figure*}[t]
\centering
\includegraphics[width=\textwidth]{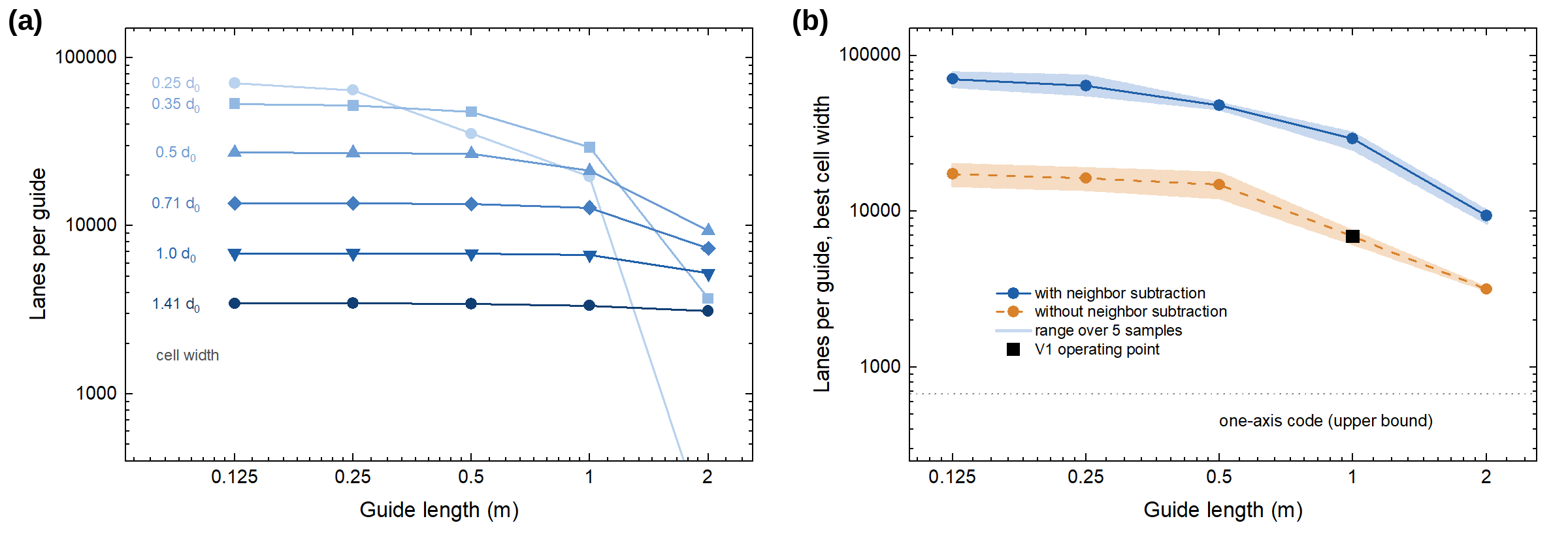}
\caption{Lane capacity of the V1 guide with the tolerances of Table~\ref{tab:I}. (a) Lanes per guide against guide length for six cell widths, with neighbor subtraction. (b) Lanes per guide at the best cell width, with and without neighbor subtraction. The bands show the range of five samples. The square marks the 6,875 lane positions of V1. The dotted line is the upper bound of a one-axis code.}
\label{fig:9}
\end{figure*}

V1 does not use all the lanes that its guide can carry. We repeat the Monte Carlo of Section~\ref{sec:IV-A} with the cell width scaled from 0.25 to 1.41 times the V1 width $d_{0}$ and with guide lengths from 12.5 cm to 2 m. We assume that the coupler scales with the cell, so its blur, the fill and the pixels per cell stay those of V1 in units of the cell. A lane counts if it reaches a BER of $10^{-15}$ with the tolerances of Table~\ref{tab:I} and the same 2.9 dB reserve as V1. Fig.~\ref{fig:9}(a) shows the count for each cell width. A smaller cell gives more lane positions, but the guide errors and diffraction grow in units of the cell, so the lanes of a small cell start to fail first as the guide gets longer. Fig.~\ref{fig:9}(b) shows the count at the best cell width. At 1 m the guide carries about 29,000 lanes at 0.35 $d_{0}$, four times the count of the V1 cell. The neighbor subtraction proposed in this work raises the count three- to fourfold. From 50 cm to 2 m the capacity falls about fivefold. The smallest cell is about one diffraction width of the guide aperture, so diffraction sets the capacity up to a reach of 25 cm. A code along one direction cosine carries at most about 700 lanes. The coupler and heat therefore limit V1, not the guide. Supplement S1 gives the capacity for other power margins.

\section{Conclusion}\label{sec:VII}

We propose a two-dimensional ADM optical link and evaluate it by simulation from the emitters to the receiver circuits. A glass guide with a rectangular cross section conserves the magnitudes of both transverse direction cosines. ADM then becomes a two-dimensional code whose lane count grows as the square of the number of resolvable angles, to about $10^{4}$ per guide. A calibrated receiver absorbs the mirror images and distortions of the guide, and neighbor subtraction recovers the light that diffraction spills. V1, the main design, uses 850 nm VCSELs at 20 Gb/s and one shared coupler per guide end. Its guide, lenses, emitters and receivers build on technologies made at scale today: polished fused silica, molded glass aspheres, VCSEL arrays, blue \textmu LED links and photodiodes. Over 1 m, with 10 \textmu rad of rms slope error on the faces and the other tolerances of Table~\ref{tab:I}, the worst lit lane needs about 108 \textmu W of VCSEL output power (OMA) for a BER of $10^{-15}$ in all 25 simulated samples. At an example 2,600 Tb/s per die, V1 uses 37 guides at about 0.21 pJ/bit and reaches 1 m. With a coupler scaled to a smaller cell, the same guide carries about 29,000 lanes at 1 m and about 9,000 at 2 m (Fig.~\ref{fig:9}), so the coupler and heat limit V1, not the guide. LiA removes the die-edge limit behind the memory wall. Memory stacks no longer need to sit at the edge of the compute die: 37 glass guides carry 2,600 Tb/s per die, the bandwidth that compute growth calls for by 2032, from stacks up to 1 m away. At about 0.21 pJ/bit these links draw about 0.55 kW, against about 13 kW for fast-and-narrow links at 5 pJ/bit. Memory bandwidth and capacity can then grow with the compute die rather than with the length of its edge.

\subsection*{Disclosures}
The author has filed an invention disclosure with the University of Michigan on the link described in this paper. The author declares no other conflicts of interest.

\subsection*{Code, Data, and Materials Availability}
The lens prescriptions, the simulation scripts and the data behind the figures are available from the author upon reasonable request.

\subsection*{Acknowledgments}
This research is supported by the National Science Foundation under awards 2317047 (for device design and simulation) and 2532643 (for the calibrated receiver). This research was supported in part through computational resources and services provided by Advanced Research Computing at the University of Michigan, Ann Arbor. The author used Claude (Anthropic) to edit the language of the manuscript.

\vspace{2ex}\noindent\textbf{Pei-Cheng Ku} is a professor of electrical engineering and computer science at the University of Michigan, Ann Arbor, and faculty director of the Lurie Nanofabrication Facility. He received his PhD in electrical engineering and computer sciences from the University of California, Berkeley, in 2003. His research interests include optoelectronic devices, integrated photonics and semiconductor light sources. He is a fellow of Optica.

\listoffigures
\listoftables

\end{spacing}

\clearpage


\section*{Supplementary material}

# List of Tables

# Supplementary Material for “Lanes-in-Angle: Two-Dimensional Angle-Division Multiplexing for Chip-to-Chip Links”


**Pei-Cheng Ku**[a]

[a]University of Michigan, Department of Electrical Engineering and Computer Science, Ann Arbor, Michigan 48109, United States


This supplement contains the following materials: model details (S1), the tolerance checks (S2), scaling checks of the guide (S3), secondary results (S4), the aperture, modes and heat of VCSELs (S5), the receiver circuit (S6), the µLED option E1 (S7), the modulator array fed by external lasers (S8), the module rail for long links (S9), and the receiver fold, package budget and other link types (S10). Figures, tables and equations here carry the prefix $S$. Reference numbers are those of the main text. Results for E1 use the emitter power $P_L = 20.6$ µW of Fig. S8(b), the power that the worst of 1,895 lanes (Section S1) needs.

## S1 Simulation and Model Details

This section holds details of the models of Section 4.

*Rough-interface FDTD.* The supercell of Section S2 has side $L_s = 6$ µm with 1.6 µm of core and 1 µm of cladding, terminated by perfectly matched layers. The height map lies on a 10 nm grid and is meshed conformally at 20 nm. We decompose the scattered field into the diffraction orders of the supercell, a grid of spacing $\lambda/(nL_s) = 0.05$ in direction cosine. A side wall has normal cosine $u_y$ and tangential cosines ($u_x$, $u_z$). Lumerical and MEEP agree within about 15% in the power scattered back into the core and into the cladding, for 10 nm rms roughness at $u_z = 0.30$ and different realizations. Doubling the rms height to 20 nm raises the scattered power by 3.7 to 3.8, close to the factor of 4 that Eq. (S1) predicts. Refining the mesh from 20 to 14 nm lowers it by 7 to 26%, most at grazing incidence. At $u_n = 0.08$, a 12 nm mesh lowers the light redirected into the core by 22% for the dielectric cladding and 37% for air, against 20 nm. The power into the cladding falls by about the same fractions. The 14 to 12 nm step lowers it about as much per nanometer as the 20 to 14 nm step, so the result has not converged and the kernels are upper bounds. A 10 nm mesh does not fit in the 16 GB of the GPU. Near the face cutoff the evanescent field reaches the absorbing layer through the 1 µm cladding of the production supercell and overstates the power into the cladding by up to 20 times, so there we use the cross-check.

*Receiver limit.* A lane at 4 Gb/s needs an optical modulation amplitude of about 1.4 µA of photocurrent for a BER of $10^{-15}$, assuming a receiver noise of 0.077 µA rms: one 8-fin inverter amplifier in 7 nm CMOS at 85 °C with a 20 fF photodiode and 5 fF of wiring (HSPICE, Section S7), reading the stronger image of the lane. Section S4 gives the back end. At 0.25 A/W (70% quantum efficiency at 450 nm), which needs an antireflection layer on the photodiodes (a blue-optimized silicon photodiode reached 62% at 405 nm[66]), and after the Tx lens (95%), the two silver facets and guide absorption (91%) and the Rx lens (95%), a lane without crosstalk whose stronger image holds 50% to 59% of its light needs about 11 to 13 µW from the Tx, and the worst lane of Fig. S8(b), whose stronger image holds 50%, needs 12.8 µW. This is the receiver limit behind the first row of Fig. S8(b), before the diffraction of the split beams. For V1 the 16-fin amplifier has 0.59 µA rms of input noise at 20 Gb/s with a 20 fF photodiode and 5 fF of wiring, so a BER of $10^{-15}$ needs an OMA of about 9.4 µA of photocurrent, about 17 µW at the photodiodes

at an assumed 0.55 A/W (Ge-on-Si or GaAs). The extinction ratio and the RIN add 0.4 to 0.8 dB (Section S7).

*BER model (4.1).* The BER of a lane follows from its signal, the Gaussian receiver noise and its interferers. We tested how many interferers must be treated exactly on 90 lane samples of the 25-sample runs of V1 and 45 of the baseline guide, at 50 cm and 1 m. Treating 6, 10, 13 or 16 interferers exactly gives the same required power within 0.01 dB. Treating all of them as Gaussian noise raises it, by up to 3.5 dB for the worst lanes at 1 m, so the Gaussian treatment of the weaker interferers is conservative. After the neighbor subtraction the interferers sum to 7% of the signal on average and to 20% at most at 1 m. A BER target of $10^{-12}$ lowers the required power by 0.6 dB, and a target of $10^{-18}$ raises it by 0.5 dB, as expected when the receiver noise sets the BER.

*Surfaces (4.1).* The samples with fabrication errors use the power-law spectrum of Table 1. The third row of Fig. 5(a) uses the same spectrum without the wedge, the squareness error and the chamfer. The baseline guide is the reference for the runs that change one parameter at a time. Its faces have an rms slope error of 10 µrad and its walls 20 µrad, with a Gaussian autocorrelation and a correlation length $l_c = 1$ mm. It carries the roughness and the combined assembly errors, and it has no wedge, squareness error or edge chamfer.

*Lane sampling (4.1).* The baseline guide (1 m, 10 µrad, walls with twice the slope error, combined assembly errors), the slope-only case and the 12 cm case run every one of the 7,426 lanes of E1 with three surface sets. Each lane is traced with its $9 \times 9$ neighbors. These runs read both images. Their worst lane needs 0.30 dB more than the worst of the 18 positions that the sweeps use; at 12 cm the gap is 0.48 dB. Without photodiodes outside the lane disk, lanes within one cell of the disk edge lose about half their light, because the Rx lens spreads it outward. A ring of photodiodes two cells wide outside the disk, under no emitters, recovers it. Graded cells with 1.1 to 1.2 times the central cell area then set the worst lane, so they also use 12-fin amplifiers (HSPICE at 40 fF: 59 nA at 175 µW, against 65 nA at 117 µW for 8 fins). The Rx blur of the ring lanes comes from a trace of the lens at 21 points along $|u| = 0.384$; it shows no vignetting. The one-image runs of E1 in Fig. S8(b) and Fig. S9(b) use the 1,000 lanes that need the most power in the baseline guide and the 895 lanes next to the fold lines ($|u_y| < 0.03$ or $|u_z| < 0.035$), 1,895 lanes in all. On 14 cases run over all lanes, the 1,000 lanes reproduce the worst lane within 0.04 dB. The 18 positions are ($|u_y|$, $|u_z|$) = (0, 0), (0, 0.18), (0.18, 0), (0, 0.28), (0.28, 0), (0, 0.37), (0.37, 0), (0.05, 0.05), (0.05, 0.18), (0.18, 0.05), (0.05, 0.32), (0.32, 0.05), (0.05, 0.37), (0.37, 0.05), (0.18, 0.18), (0.16, 0.30), (0.30, 0.16) and (0.25, 0.27).

*Wave-optics check (4.2).* We check the ray Monte Carlo and its diffraction of the split beams against a two-dimensional wave model along the thickness of the guide. The wave model propagates the guided modes of the clad slab ($n = 1.4656$ in a 1.35 cladding at 450 nm, 1,776 modes) and lets the local slopes of the faces couple them. It keeps the interference between the pieces of a split beam, which the Monte Carlo drops. Each lane fills 0.77 of its cell with 64 incoherent directions. Both models use the same surfaces and the same receiver fold. Fig. S1 compares 52 lanes along $u_z$ at 1 m. For a perfect guide, 5.07% of the light falls outside each lane's cell in the wave model and 5.03% in the Monte Carlo. At 10 and 20 µrad of slope error the averages agree within 0.4 percentage points at 12 cm, 50 cm and 1 m (6.84% against 6.56% and 11.44% against 11.47% at 1 m). The worst lanes agree within 0.5 point (14.2% against 14.0% and 26.0% against 25.5%). Single lanes differ by 1 to 2.5 points rms, and by up to 11 points for a lane next to the cutoff, because the pieces interfere; these differences average out. A power-law surface with a 5 µrad wedge gives the same agreement. We expect the difference to change the power of the worst

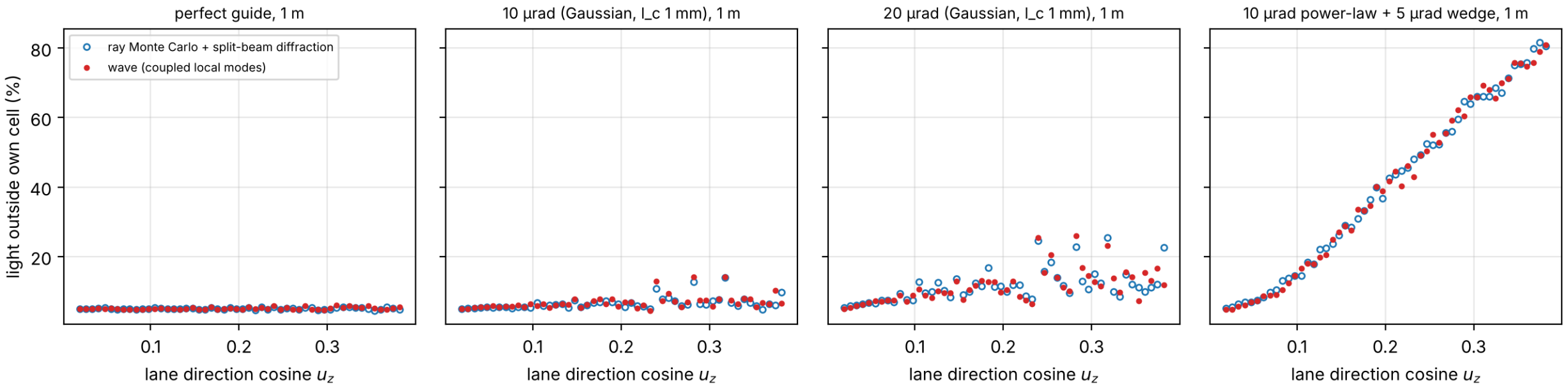


**Fig S1** Light outside the lane's own cell after the receiver fold for 52 lanes of E1 along $u_z$ at 1 m: ray Monte Carlo with split-beam diffraction (circles) and the two-dimensional wave model (dots) on the same surfaces. From left to right: perfect guide; 10 and 20 µrad rms slope error with a Gaussian spectrum, $l_c = 1$ mm; 10 µrad with a power-law spectrum and a 5 µrad wedge of the top face. The wedge moves the lanes out of their cells, which calibration absorbs.

lane by less than 0.1 dB (estimate). At 850 nm with the values of V1 ($n = 1.4525$ in a 1.335 cladding, 943 modes, lanes filling 0.46 of a cell), the averages agree within 0.4 percentage points at 10 and 20 µrad (8.54% against 8.22% and 11.58% against 11.15% at 1 m). Single lanes differ by about 1 to 3 points rms. At 10 µrad and 1 m the worst lane has 4.4 points more spill in the wave model than in the Monte Carlo, about 0.2 dB of signal (estimate). With the face errors of Table 1 (10 µrad with a power-law spectrum and a 5 µrad wedge) and 40 lanes, the two models put the same share of the light into the calibrated cell from 12.5 cm to 2 m, within 0.003 (0.918 against 0.918 at 1 m). Single lanes differ by 0.011 to 0.018 rms and by 0.05 at most. For cells of 0.35 and 0.25 times the V1 width the wave model keeps more light in the cell than the Monte Carlo (0.772 against 0.714 and 0.670 against 0.582 at 1 m), so the ray model is conservative for the small cells of Section 6.6. The check covers the faces and the exit facet. A cross-section model of one edge checks the chamfer (Section S4).

*Guide capacity (6.6).* We scale the cell of V1 to 0.25, 0.35, 0.5, 0.71, 1 and 1.41 times its width $d_0$ and run the ray Monte Carlo on 632 lanes at 12.5 cm, 25 cm, 50 cm, 1 m and 2 m, for five guide samples with the tolerances of Table 1. The coupler blur, the fill and the pixels per cell scale with the cell. We do not design these couplers. We leave out the lanes with $|u_y|$ or $|u_z|$ above 0.36, which keeps 605 lanes. The guide holds $6{,}875\,(d_0/d)^2$ lane positions, and the count is this number times the fraction of lanes that pass. A lane passes if it needs at most 92 µW at the guide input in the units of Fig. 5(a), where the worst lit lane of V1 needs 66.6 µW. The 92 µW is the 290 µW OMA less the ISI, the coupler loss, the 2.9 dB reserve of Section 5.7 and the 0.35 dB of the lens spacing error. The ray runs hold the other tolerances of Table 1. The lens spacing error enters as this power allowance, taken from the V1 cell. The count is optical. It does not apply the heat limit of Section 5.3. With neighbor subtraction the best cell gives 70,700, 64,200, 47,600, 29,300 and 9,400 lanes at the five lengths, with cells of 0.25, 0.25, 0.35, 0.35 and 0.5 $d_0$. The five samples give 25,000 to 31,700 lanes at 1 m. Without neighbor subtraction the best cell gives 17,300, 16,300, 14,800, 6,900 and 3,200 lanes. The V1 cell gives 6,870, 6,860, 6,840, 6,710 and 5,210 lanes. At 0.25 $d_0$ the lanes fail in two groups, in all five samples. The lanes with $|u_y|$ above 0.15 reflect most often from the side walls and fail between 25 and 50 cm (9 to 16% pass at 50 cm). The lanes with $|u_y|$ below 0.06 hold to 1 m (51 to 56% pass) and fail by 2 m. The 0.25 $d_0$ curve of Fig. 8(a) therefore falls in two steps. At 1 m the count is 12,200 if a lane may need no more than the worst lit lane of V1 (66.6 µW), 33,800 with the reserve alone (100 µW) and 81,100 with no margin (195

µW). A perfect guide gives 92,700 lanes at 1 m. The wave model keeps more light in a small cell than the rays (wave-optics check above), so the counts are conservative in that respect. A code along one direction cosine resolves at most $W \cdot \mathrm{NA}/\lambda = 1$ mm $\times$ 0.572/0.85 µm $\approx 670$ directions across the width $W$. All counts are estimates.

*Squareness error in a wave model (4.2).* The ray model of Section 2.6 moves a lane along a circle in the angle space when the lane lies near a resonance line $u_z W/(u_y t) = r$. We check this with the modes $(p, q)$ of a rectangular guide with hard walls, of width $W$ and thickness $t$. To first order, a tilt $\gamma$ of both side walls couples two modes by $\delta(\beta^2) = -(2/W)\, k_y k_y' \gamma \langle q|z|q' \rangle [1 - (-1)^{p+p'}]$, with $\langle q|z|q' \rangle = -8tqq'/(\pi^2(q^2 - q'^2)^2)$ for odd $q - q'$ and zero for even $q - q'$. A parallelogram therefore couples only modes with odd $p - p'$ and odd $q - q'$. A trapezoid couples even $p - p'$ with odd $q - q'$. The coupling is phase-matched where $u_z W/(u_y t) = \Delta p/\Delta q$. These are the resonance lines of the ray model. Elsewhere the coupling moves less than $10^{-3}$ of the light. Near $r = 1$ the modes $(p + j, q - j)$ form a ladder. Neighbors couple with $\kappa \approx (4/\pi^2)\gamma(t/W)k u_y^2/u_x$, where $k = 2\pi n_1/\lambda$. This is 12.6 $m^{-1}$ at $u_y = 0.2$ and $\gamma = 100$ µrad. The detuning of step $j$ is $(\beta''/2)j^2$ with $\beta'' = -2.9$ $m^{-1}$. The ladder then traps the light within 5.9 steps of the line, 0.026 in $r$. The ray formula gives 0.023, smaller by $(4/\pi)^{1/2}$. We solve the ladder for lanes within $\pm 3$ cells of the line $r = 1$ and compare it with an ensemble of rays in the same guide. At 100 µrad and 1 m, the share of the light that leaves the lane's own cell is 0.027 in the wave model against 0.023 for the rays at $u_y = 0.1$, 0.058 against 0.044 at $u_y = 0.2$, and 0.207 against 0.177 at $u_y = 0.3$ (averages over the lanes; the worst lane has 0.48 against 0.42). At 50 cm the shares are 0.006 against 0.004, 0.124 against 0.113 and 0.178 against 0.154. At 50 and 200 µrad ($u_y = 0.2$, 1 m) they are 0.035 against 0.027 and 0.204 against 0.189. On the line $r = 3$ ($u_y = 0.1$) both models stay below 0.04. For a cell of 0.35 $d_0$ the shares at 1 m are 0.28 against 0.22 at $u_y = 0.1$ and 0.61 against 0.55 at $u_y = 0.2$. The rms move of the light agrees within 5%. For the V1 cell the wave model thus moves at most 0.03 more of the light out of the cell than the rays on average, and 0.06 on the worst lane. This is 0.2 dB of signal or less on average and 0.5 dB on the worst lane (estimates). V1 leaves the worst lanes on these lines dark (Section 5.4). The model has hard walls and one error. It is not a three-dimensional wave solution of the clad guide with all tolerances.

*Photodiodes and amplifiers.* One active amplifier per lane gives 0.077 µA rms (Section S7). The thermal noise of the amplifiers dominates the receiver noise. The shot noise of the signal at the one level, about 46 nA, adds in quadrature and raises the total there by about 16%, and the link model includes it (estimate). Silicon absorbs 450 nm light within about 0.4 µm ($\alpha \approx 2.5 \times 10^4$ $cm^{-1}$[67]). A shallow CMOS photodiode therefore collects nearly all carriers without the slow diffusion tail of deep absorption, and its area, and with it the capacitance, need only cover the image of a lane. The Rx lens has 0.65 times the focal length of the Tx lens (Section S10), so an image is about 13 µm wide. An image of 170 $µm^2$ at about 0.1 fF/$µm^2$ for an n-well diode gives about 17 fF, and wiring and the amplifier input bring this to 30 to 40 fF (estimate). The amplifier noise of Section S7 assumes 20 fF of photodiode and 5 fF of wiring; the 12-fin amplifiers of the graded cells are checked at 40 fF. The widest cells cover up to 1.4 times the central area, which raises the capacitance to about 46 fF and the amplifier noise by up to 15% (HSPICE). Each lane therefore connects only the pixels that raise its signal-to-noise ratio, about half of them. The lanes whose cells are 1.2 times the central area or larger, a third of all lanes, and the lanes in the first column beside the empty columns, which camber and an index difference across the width broaden most, use amplifiers with 12 instead of 8 fins. This keeps their noise near the central value for about

0.01 pJ/bit more (ray Monte Carlo with the capacitance of each image, estimate). The aspheres pass about 97% each with antireflection coatings (Section S7); the budget above takes 95% as a margin, and the emitter lights the stop uniformly, so no light is lost to a taper.

*Emitter model.* μLEDs grown on GaN substrates, as ours are, have about a thousand times fewer threading dislocations than on sapphire and a 40% higher peak efficiency, with an internal efficiency of 73% from temperature-dependent photoluminescence against 61% on sapphire.[68] Our peak of 84% is about 15% higher. Raising A fourfold to match 73% changes the internal efficiency by less than 1% above 1 $kA/cm^2$, where our emitters run and Auger recombination dominates, so it leaves the drive currents unchanged. The walls of the recycling box cut the wells, but the p-contact sits 0.35 to 0.4 μm inside them. We therefore attenuate $v_s$ by $\exp(-\mathrm{s}/0.3\ \mathrm{μm})$ over this inset $s$, as for a lateral diffusion length of 0.3 μm (estimate).

*Emitter coherence.* The angle code does not depend on coherence, but the receiver model adds intensities (Eq. (9)). Coherent light breaks this in two ways. Light scattered by roughness and wall edges forms speckle that drifts with wavelength and temperature, so $H$ drifts between calibrations. Crosstalk between two lanes becomes beat noise, which scales with the field ratio $\sqrt{\varepsilon}$ rather than the power ratio $\varepsilon$. A single-mode laser that feeds neighboring lanes suffers both. Mutually incoherent lasers in a $3 \times 3$ pattern of cells avoid the beat noise between lanes (Section S8). The speckle comes only from the scattered light, less than 1% of a lane over 1 m (Section S2), so its drift changes $H$ by less than that, and recalibration follows it. Neighbor subtraction removes the mean crosstalk but not its beat noise. Section S5 gives the beat-noise cost for V1. Section S5 estimates the mode-partition noise of VCSELs; other modal noise is not modeled.[69]

## S2 Tolerance Checks

This section holds the checks behind Section 5.6 of the main text. Most sweeps were run on the E1 design, which shares the guide core and lane grid of V1.

### *Full-wave simulations*

We compute the light scattered by the guide boundaries with a three-dimensional finite-difference time-domain (FDTD) solver. The guide is millimeters thick and centimeters long, so we solve Maxwell's equations only where the field depends on sub-wavelength structure and propagate the field exactly elsewhere. We use Ansys Lumerical and cross-check the results with MEEP.[51] The domain is a Bloch-periodic supercell, and we decompose the scattered field into its diffraction orders (Section S1).

### *Transfer function of a rough interface*

We describe the scattering of a rough interface by a transfer function that we compute from the full-wave simulations. For roughness much smaller than the wavelength, the scattered field is linear in the height profile $\mathrm{h}(x,y)$, and each diffraction order $(\mathrm{m}, n)$ of the supercell is driven by one Fourier coefficient $h_{mn}$ of the profile. We therefore define the transfer function by

$$\frac{P_{mn}}{P_{\mathrm{inc}}} = G(\mathbf{u} \to \mathbf{u}'_{mn}; \mathrm{pol})\, k_0^2 |\hat{h}_{mn}|^2, \tag{S1}$$

where $P_{mn}$ is the power scattered into order $(\mathrm{m},n)$. One simulation with a broadband random profile samples $G$ at every propagating order at once. $G$ depends only on the materials, the incident

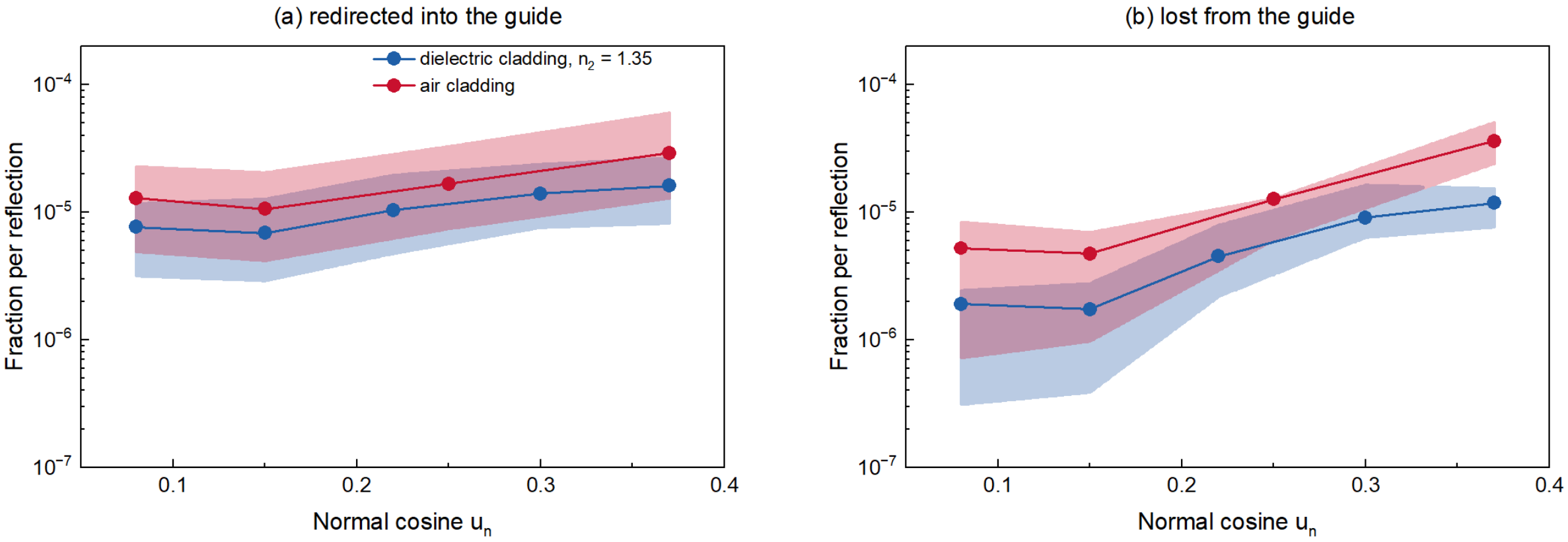


**Fig S2** Fraction of the light that one reflection from a rough core–cladding interface (a) redirects into other guided directions and (b) sends out of the guide, versus the normal direction cosine $u_n$ of the incident light, for a dielectric cladding of $n_2 = 1.35$ (blue) and an air cladding (red). The interface has 0.3 nm rms roughness with a Gaussian correlation length of 1 µm (lines) or 0.5 to 2 µm (bands). The values come from three-dimensional FDTD of a fused-silica core at 10 nm rms and 50 nm correlation length, scaled with Eq. (S2); $s$ and $p$ are averaged, and the in-plane direction changes them by less than 5%. The values are upper bounds (mesh check in Section S1). Near $u_n = 0.37$ most of the lost light is scatter just outside the guided cone.

direction and the polarization. The scattering of any surface with height spectral density S(f) then follows as

$$\frac{d^2P}{du_1'\,du_2'} = P_{\mathrm{inc}}\,G\,k_0^2\,S\!\left(\frac{n_1}{\lambda}(\mathbf{u}_t' - \mathbf{u}_t)\right)\frac{n_1^2}{\lambda^2}, \tag{S2}$$

where $u_t = (u_1, u_2)$ is the tangential part of the direction. Eq. (S2) separates the electromagnetic physics from the surface statistics S(f).

### *Guide roughness*

Roughness and slope error are the short- and long-period parts of the same surface (Section 2.6). Ideally, a reflection off a face or side wall changes only the sign and not the magnitude of a lane angle. Slope error tilts each reflection and broadens the lanes (Section 5.6). Roughness scatters light into other lanes and leads to crosstalk.

The amount of scattering due to roughness depends on the cladding index. Fig. S2 shows the scatter of one reflection for a dielectric and an air cladding. We simulate a rough interface with 10 nm rms in three-dimensional FDTD because smaller heights fall below the FDTD mesh. We then scale the result to 0.3 nm rms and correlation lengths of 0.5 to 2 µm with Eq. (S2). An air-clad wall scatters about twice as much as a dielectric-clad face. The walls of the design carry the same cladding as the faces, so the air-clad values bound their scatter from above. Over 1 m, a lane scatters less than 1% of its light into other lanes, which adds a background of the same size to each lane’s signal, and the steepest lanes lose up to 2% out of the guide (Section S4). At 0.3 nm and $l_c = 2$ µm, the ray Monte Carlo shows that the power of the worst lanes needs to increase by 0.07 dB at 1 m and 0.02 dB at 50 cm to keep the same BER.

Full-aperture pad polishing of fused silica workpieces up to 100 mm across gives 0.2 to 0.6 nm rms, set by the largest particles of the slurry, over 5 and 50 µm AFM fields.[44] With a fine slurry it

meets the 0.3 nm rms of the design. Superpolishing goes further: a fused silica surface has been finished to 0.04 nm rms,[70] and chemical-mechanical polishing and ion-beam finishing reach 0.04 to 0.12 nm rms over micrometer fields.[71]

### *Assembly errors*

LiA needs no active alignment of the guide to the emitters. Calibration absorbs the errors on the Rx side, and empty cells absorb most errors on the Tx side (Fig. S3). Fig. S8(b) combines three errors typical of precision assembly: a shift of the whole emitter array by 0.25 cell (5 µm), 2 mrad of array rotation and 20 µm of lens spacing at the Tx lens. Our Monte Carlo model still adds 1 µm rms of random emitter placement. Averaged over the 1,895 lanes, each of the three errors requires the emitter power to be increased less than 0.05 dB at 1 m and 12 cm. For V1 we ran each error alone on the baseline guide (1,895 lanes, 32% dark lanes, 1 m). On the worst lit lane, a shift of 5 µm costs 0.06 dB, a rotation of 2 mrad costs less than 0.01 dB and a facet error of 0.2 mrad costs 0.01 dB. A lens spacing error of $-10$ µm at both ends costs 0.43 dB; $-20$ µm costs 1.4 dB and +20 µm costs 0.6 dB. In the shared coupler of V1 a spacing error of 20 µm raises the mean blur from 0.16 to 0.23 cell and the split of the two fold pieces from 0.14 to 0.33 cell. The E1 figure above applies the error at the Tx lens only, with 20 µm cells. V1 therefore holds the lens spacing to 10 µm (Table 1). With the full tolerances, $-10$ µm at both ends costs the worst lit lane of 25 guide samples 0.36 dB at 50 cm and 0.35 dB at 1 m (Fig. 5(a)).

The angle of the in-coupling facet adds one more Tx error. An error $\varepsilon$ tilts every beam by $2\varepsilon$ and shifts the grid along $u_z$ by $2\varepsilon/d$ cells (Eq. (3)). The empty rows next to the fold line $u_z = 0$ take up this shift, and calibration reassigns the pixels. Optical polishing can hold a 45° face within 0.2 mrad (estimate). This error increases the emitter power by less than 0.01 dB (Section S4).

Bow, a bend of the guide along its length out of the plane of its faces, and camber, a bend toward a side wall, are the errors that calibration cannot absorb, because they broaden the lanes near the fold line across the bend, $u_z = 0$ or $u_y = 0$. The design leaves 5 rows and 3 columns next to the fold lines empty, at a cost of about 10% of the lanes. We leave more rows than columns empty because bow is the more likely error during operation. The guide is bonded under the bench plate, which is stiff in its own plane, so warpage, mounting, gravity and temperature differences bend it mainly out of the plane of the faces, together with the plate. Bonding also flattens any bow of the bar itself. Camber can arise only from the bar, through the straightness of its polished side walls. With these empty cells, a bow of radius 100 m (a sag of 1 µm over 3 cm) increases the emitter power by about 0.01 dB at 1 m. A radius of 30 m increases it by 0.07 dB on average at 1 m (Section S4).

### *Temperature, skew and backscatter*

Temperature, skew and backscatter have negligible impacts on the emitter power of Fig. S8. Temperature matters mainly through index differences across the guide, which bend each ray toward the warmer side. The empty rows and columns absorb up to about 3 K across the guide, an index step of $3 \times 10^{-5}$ in silica. A thermal model of the die stack, the coupler and the bench puts at most about 2 K across the guide next to the coupler and less than 0.05 K along the route (Section S4, estimate). The emission line may shift from $-10$ to +15 nm. Skew, the spread in arrival time between lanes, is fixed: steeper lanes travel farther, so over 1 m the lanes arrive up to about 430 ps (1.7 unit intervals at 4 Gb/s and 8.6 at 20 Gb/s) apart. A per-lane delay set at calibration removes

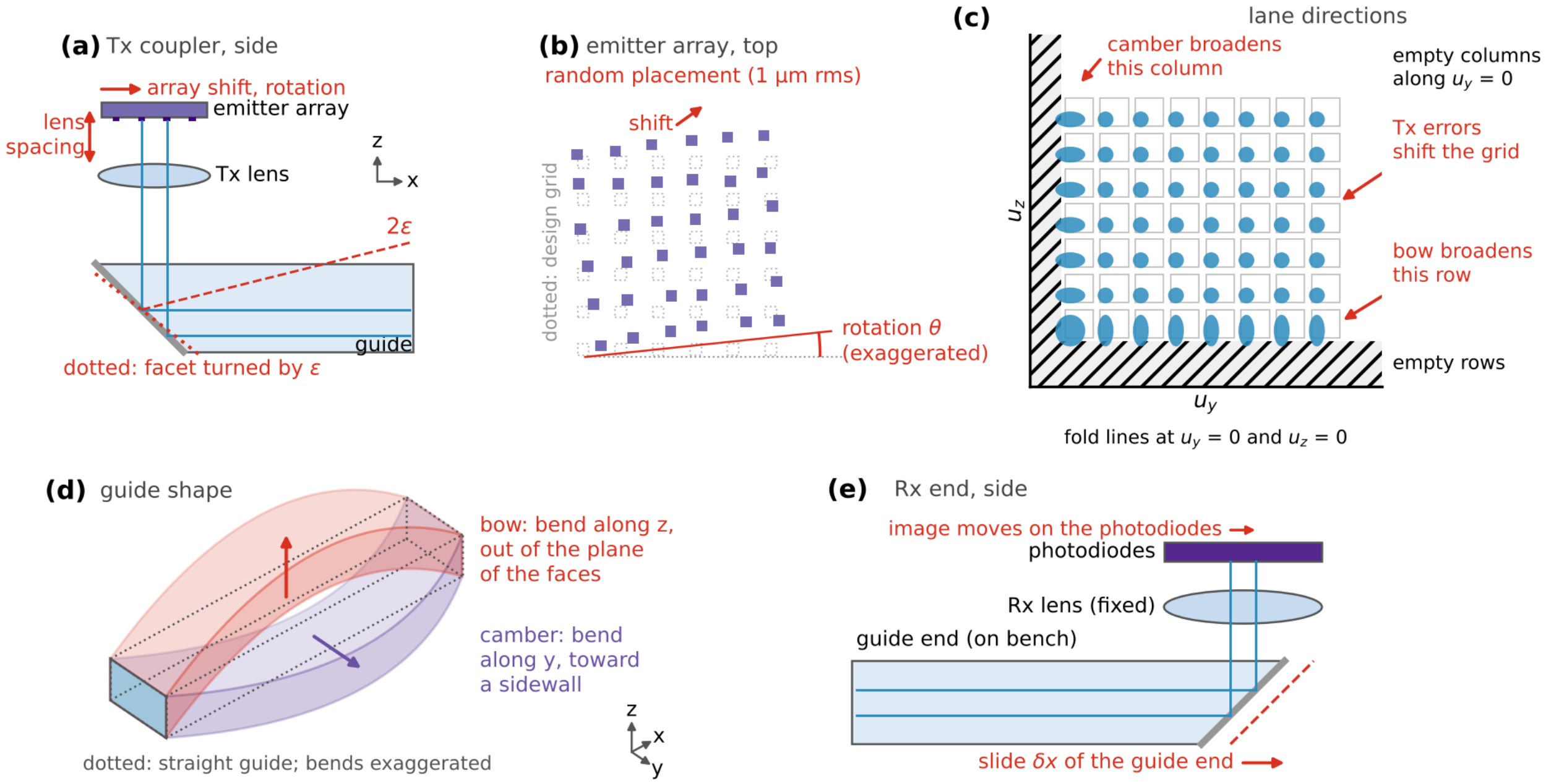


**Fig S3** Assembly errors and bends of the whole guide (schematic, not to scale); Fig. 3 shows the surface and cross-section errors of the bar. (a) Tx coupler, side view: a shift or rotation of the emitter array, the spacing of the Tx lens, and an angle error $\varepsilon$ of the 45° facet, which tilts every beam by $2\varepsilon$ (dotted: the turned facet). (b) Emitter array, top view: shift, rotation $\theta$ and random placement against the design grid (dotted). (c) Lane directions in one quadrant. Tx errors shift the grid of lanes, and the empty rows and columns next to the fold lines $u_z = 0$ and $u_y = 0$ take up the shift. Bow broadens the lanes next to $u_z = 0$ along $u_z$, and camber broadens those next to $u_y = 0$ along $u_y$. (d) Guide shape, 3D view: bow out of the plane of the faces (red) and camber toward a side wall (purple), each with radius $R$, drawn over the straight guide (dotted). (e) Rx end, side view: the Rx lens is fixed over the photodiodes, and a slide $\delta x$ of the guide end moves the image (Section 6.3).

it. The delay is a FIFO in the back end, and its energy is part of the SerDes estimate of Table 2. Backscatter is below $10^{-4}$ per reflection (Section S4).

### *Mounting and routing errors of V1*

Twist and bends act on the whole guide. We test them on the baseline guide of V1 with one surface realization. A twist of up to 30 mrad/m costs nothing measurable, but 0.1 rad/m costs 2.4 dB at 1 m. These twist runs use 1 mm steps and have not been checked for convergence. The guide twists easily, so the mount must apply no torque. Bow and camber cost at most 0.2 dB down to a radius of 30 m (Section S4). A route therefore turns at mirror corners rather than through twists or tight bends.

A mirror corner turns the guide with a 45° facet. An ideal corner costs nothing when the far coupler is laid out for the mirrored lane pattern. In the simulation, with the corner at 25 cm, a facet angle error of 0.3 mrad costs at most 0.8 dB at 1 m, and 1 mrad costs several dB. The facet angle must therefore stay within about 0.3 mrad (1 arcmin) on both axes. Some rays meet the facet below the critical angle, so it needs a coating (Section S4).

**Table S1** Scaling checks (4 Gb/s per lane)

| | E1 | E2 | E3 |
| --- | --- | --- | --- |
| Guide cost at 1 m, 10 / 20 µrad (dB)* | 0.0 / 0.6 | 0.5 / 1.3 | 0.2 / 0.6 |
| Guide cost at 20 µrad, 50 cm / 3 m (dB)* | 0.0 / 2.3 | 0.6 / 3.3 | 0.3 / 1.6 |
| Drive current per lane (µA) | 87 | 91 | 73 |
| Current density ($kA/cm^2$) | 4.4 | 4.5–4.6 | 2.3 |
| Tx driver (pJ/bit) | 0.045 | 0.048 | 0.039 |
| Heat density at the Tx array ($W/mm^2$) | 0.36 | 0.35 | 0.15 |
| Mean wire joining the images (mm) | 0 (one image) | – | 2.6 |
| Optical link (pJ/bit) | 0.09–0.11 | – | 0.18–0.28 |
| Guide cost at 1 m, 30 µrad (dB)* | 1.7 | 2.5 | 1.1 |

## S3 Scaling Checks E2 and E3

Two checks change one dimension of the E1 guide to test the reach scaling of Eq. (13) (Section 2.6). E2 keeps the lane density with guides 0.5 mm wide, which enlarges each cell. E3 doubles the thickness and leaves 12% of its cells empty for the bow. The empty band next to $u_z = 0$ is $u_b = 0.018$ for E1 and E2 and 0.036 for E3, whose thicker guide bends the rays more for the same bow. E2 and E3 use the features of E1 in Section S7 scaled to their pitch: graded cells with $F = 0.77$ at the center, the resin-cap microlens and the re-optimized molded Tx lens. Both also use $q = 6$, a uniform stop, neighbor subtraction and one mirror fold at the receiver.

Table S1 compares the power that the guide costs each design: the worst lane at a given slope error and length, relative to the same design at 10 µrad and 30 cm. The thicker guide of E3 pays less at long lengths, as Eq. (13) predicts. At 20 µrad its guide costs 0.6 dB at 1 m, as for E1 in this earlier model (Fig. S9(b) gives 1.7 dB for E1 with the present receiver at a BER of $10^{-15}$), and 1.6 dB at 3 m, against 2.3 dB for E1. The 0.5 mm guide of E2 pays more, 1.3 dB at 1 m and 20 µrad. A uniform stop spreads each lane by $\lambda/(n_1 W)$, 0.12 of a cell in E2, and the random walk behind Eq. (13) leaves this out.

*Ray Monte Carlo with aspheres and neighbor subtraction, $l_c = 1$ mm, worst of 18 lanes and three surface realizations, in an earlier receiver model than Section S7: the Rx lens at the full focal length, separate images for E1 to E3. * Guide cost: the power that the worst lane needs at the stated slope error and length, relative to the same design at 10 µrad and 30 cm. Differences below about 0.1 dB are Monte Carlo noise. The rows below the guide cost give E1 in the current model (Table S4). Currents with sidewall recombination, from the ray Monte Carlo of each box. Link energy as in Table S4, with the wire length of each design. Currents of E2 and E3 at 20 µW with the microlens of Section S7 scaled to each pitch: its FDTD factor 0.89 is scaled by the scalar diffraction loss of each aperture against the stop (E2 0.95 and E3 1.04 of E1), and the chief-ray factor 0.94 is kept. Driver energy and heat scale with the current from the earlier circuit results (estimates). – not computed.*

## S4 Additional Results and Discussion

This section holds the secondary numbers of the main text and of Sections S2, S7 and S10. The label in parentheses gives the section of each item.

*Scatter (S2).* The in-plane cosine and the polarization change the scatter of Fig. S2 by less than 15%. Near the cutoff, at $u_n = 0.37$, a face with $n_2 = 1.35$ scatters about $7 \times 10^{-4}$ into the cladding at 10 nm rms. For Gaussian-correlated surfaces with a correlation length of 0.5 to 2 µm and 0.3 nm rms roughness, a face redirects $3 \times 10^{-6}$ to $3 \times 10^{-5}$ per reflection into guided directions and an air-clad wall $4 \times 10^{-6}$ to $6 \times 10^{-5}$ (kernel integration of the Fig. S2 results, $s$ and $p$ averaged). Shorter correlation lengths send more of the scatter out of the guided cone. Over 1 m of the reference guide, a lane at the mean $|u_z|$ and $|u_y|$ of 0.17 reflects about 240 times from the faces and 170 times from the walls, and redirects 0.2 to 0.7% of its light. The steepest lanes reflect about 570 times from the faces ($|u_z| = 0.37$) or 400 times from the walls ($|u_y| = 0.37$). They redirect 0.5 to 2.5% and lose 0.5 to 2% out of the guide near the cutoff, 0.04 to 0.2 dB in all (the kernel is least accurate near the cutoff). The redirected light spreads over many lane cells, so each lane receives about as much background from its neighbors as it loses (estimate).

*Facets (S7).* A bare facet would put the Tx lanes on its TIR side, where it passes only $1 - \tan \alpha$ of a lane, where $\tan \alpha = |u_z|/u_x$: 0.94 at $|u_z| = 0.06$ and 0.61 at 0.37. With silver facets the Tx lanes sit on the other side, where the whole lane enters and a shift of the footprint by $\pm 20$ µm keeps at least 0.97 of it. A bare facet fails there within a few degrees of TIR. A titanium adhesion layer of 1 nm would cost about 8% of the reflectance, so the silver goes on a thin $Al_2O_3$ layer. The 91% allowed for the facets and guide absorption (Section S1) assumes 0.965 per facet. At the Rx the image that leaves away from the facet edge spreads over $t(1 + \tan \alpha)$ of the top face, up to 1.0 mm along the guide axis instead of $t = 0.7$ mm. The unfolded Rx aspheres accept this footprint: their blur grows from at most 0.023 to 0.035 of a cell, the lens grows from 4.6 to 4.7 mm across, and the worst lane changes by at most 0.07 dB at 10 µrad and 0.2 dB at 20 µrad and 1 m.

*Round core and guides without side walls (2.2 and Introduction).* Fig. S4 shows the lanes of a round core and a slab guide after 1 m. A lane counts if its zero-forced eye, divided by the noise factor of the subtraction, is at least half that of a fully collected lane. In a ray Monte Carlo of a round core 0.7 mm in diameter, a core ellipticity of $10^{-3}$ spreads the skew of a meridional lane by 0.5 to 1.7 lane spacings within a few centimeters, and an ellipticity of $10^{-4}$ by 0.15 to 0.5. Without side walls, a ray Monte Carlo of a 10 mm-wide guide with 1 mm Tx tiles gives a median SIR of about 0 dB. A light-field receiver with Rx lenslets at a quarter of the tile pitch, which keeps only the pixels that one lane dominates, keeps 75 to 79% of the light at a median SIR above 21 dB from 1 to 3 cm.

*Reach (5.6).* Eq. (13) of the main text gives how the slope error that a link tolerates falls with its length, and Fig. S9 gives the power that the worst lane needs versus slope error. The Monte Carlo stops at 1 m. At the 10 µrad baseline the worst lane needs 17.5 µW at 1 m with roughness and one image, before the emitter ISI. Side walls with twice the slope error of the faces cost 0.14 dB at 1 m. The combined assembly errors are a shift of 0.25 cell, 2 mrad of rotation, 20 µm of lens spacing and 1 µm rms of random emitter placement. An accelerator baseboard with eight modules spans about 40 cm (estimate). Results for $l_c = 0.1$ mm follow those for 1 mm. With $l_c = 100$ mm a link spans only a few correlation lengths, so the three surface realizations scatter widely. Pitch laps and dressed pads give 3 to 5 µrad and plain polyurethane pads about 7 µrad.[42,43] Large laser optics are specified for periods above 33 mm as an rms wavefront gradient of $\lambda/90$ per cm at 633

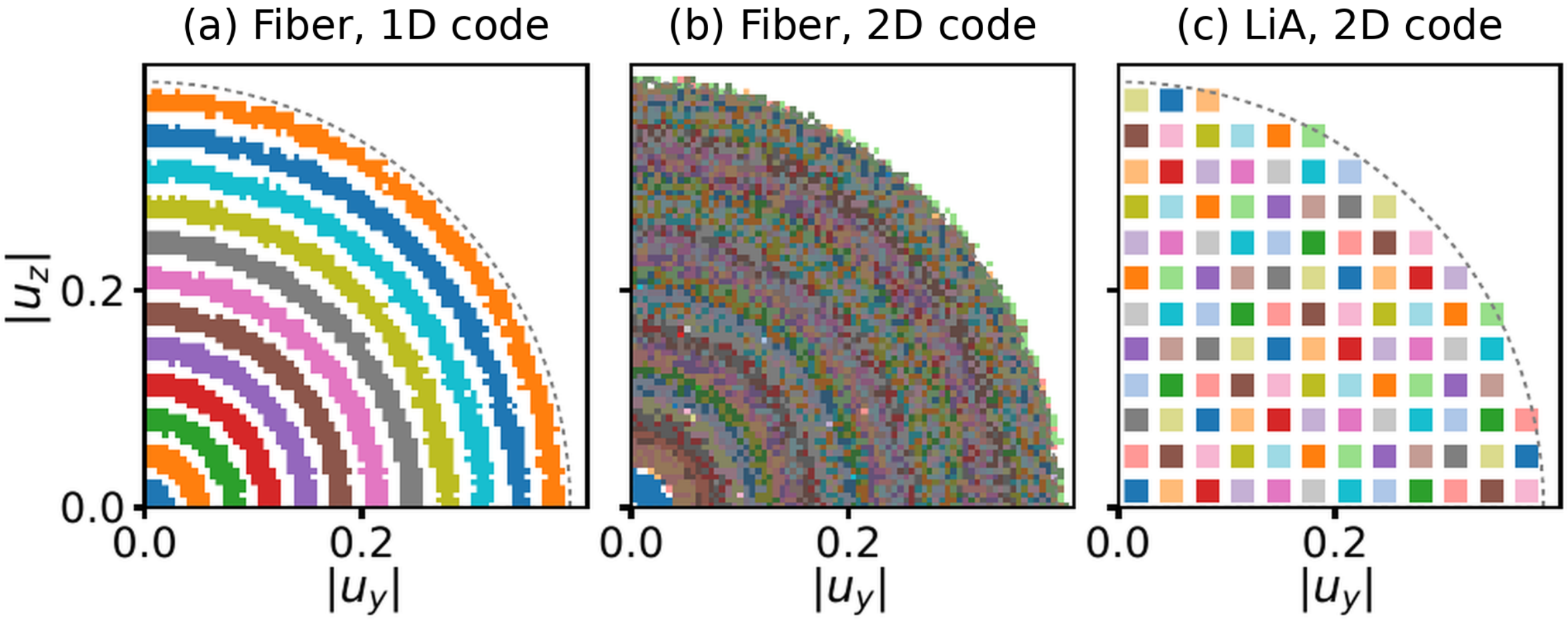


**Fig S4** A round fiber core carries a one-dimensional angle code, and a LiA guide carries a two-dimensional one. After 1 m, 12 angles per axis; darker pixels take more than 10% of their light from other lanes. (a) A round core 0.7 mm across, one lane per ring: each lane spreads into its ring. (b) The same core, one lane per cell: the rings overlap and the lanes mix. (c) A slab guide $0.7 \times 1$ mm with 10 µrad of slope error: each lane stays in its cell.

nm, which Beamlet amplifier slabs met.[43] This is 1 to 1.6 µrad of surface slope. The 1.4 mm guide of E3 reaches at least as far as $L \propto d^2h/\sigma_\delta^2$ predicts, with $h$ = tW/($t + W$). Guides 0.5 mm wide fall short, because the uniform stop diffracts at their narrow aperture (Section S3).

*Split beams and receiver (S7).* Through the aspheres the illumination of the stop is flat to 1.6%. With a uniform stop and $F = 0.77$, the one-dimensional wave calculation puts 4.1 to 4.4% of the power of a lane outside its cell along $W$ and 6.4 to 6.6% along $t$ after the split, against 2.3 and 3.3% for the unsplit aperture. A taper to $1/e^2$ would need an absorbing apodizer, which passes only 36% of the light, and still leaks 2.1 to 3.6% after the split, against 0.46% without the split ($F = 0.65$). A receiver that keeps only the pixels that one lane dominates loses too much light to this leakage: at 10 µrad the 10th-percentile lane keeps 68% of its light at 30 cm and 65% at 1 m. The cell sum without subtraction needs about 0.2 dB more than the receiver with subtraction at 10 µrad and 1 m. The noise of each lane output, from the subtraction, $(1 + \Sigma_k c_{jk}^2)^{1/2}$, and from the capacitance of its pixels, is 0.92 to 1.23 times that of a central lane at 10 µrad and up to 1.35 times at 20 µrad and 1 m, and the BER includes it. The eight weights of a lane fit in about 48 latch bits, and one adaptation engine serves a patch of $4 \times 4$ lanes (Section S6). Three pixels per cell along each axis need 0.35 dB more power than six.

*Assembly (S2).* The farthest lanes on the fold lines sit about 96 graded cells from the corner. The grid may move by 2 cells away from the fold lines. A rotation $\theta$ moves a lane $r$ cells from the corner by $r\theta$ cells. A focal-length error $\delta$ of the Tx lens scales the grid by about $-\delta$ and moves the outermost lanes toward the cutoff of the faces or the walls, so the cells whose light would reach beyond $u_c/1.04 = 0.375$ along either axis stay empty, about 2% of the cells. A yaw of the facet or the bench moves the grid along $u_y$ alone. A facet angle error $\varepsilon$ tilts all beams by $2\varepsilon$ and shifts the grid along $u_z$ by $2\varepsilon/d$ cells, so 1 mrad is a shift of 0.56 cell. Facet errors of $\pm 0.2$ mrad, 1 mrad toward the fold line and 2 mrad away from it change the all-lane mean by at most 0.02 dB and the mean of the 20 worst lanes by at most 0.06 dB (1,895 lanes, one seed, 10 µrad, walls $2\times$, 1 m and 12 cm). The change of each lane scatters by 0.10 to 0.22 dB, so the change of the worst lane, up to 0.19 dB, is Monte Carlo noise. A tilt $\theta$ of the bench at the pin mate shifts the grid by

$\theta/d$ cells in the same way. Offsetting the grid by 3/4 of a cell away from the fold lines keeps every lane and widens the window for bench tilt about three times. In a Monte Carlo of 200 Tx asphere lenses with precision tolerances, chiefly the first two elements centered to 5 μm and their surfaces to 2 μm, the displacement left after removing a common shift, scale and rotation is 0.6 μm rms per axis for the median lens and 1.2 μm for the 98th percentile. These numbers are for the first design; the re-optimized Tx lens is not yet toleranced. Our ray trace and Ansys Zemax OpticStudio agree on them. Commercial tolerances, 10 and 5 μm, double them. The common shift, 5 to 11 μm, is removed by aligning the array to the lens. A facet error of 14 mrad would need 10 empty rows. In earlier 18-lane runs without the empty columns, a lateral bend of 100 m cost about 0.5 dB at 1 m (estimate). The 5 rows remove about 6% of the lanes and the 3 columns about 4%. With these empty cells, a bow out of the plane of the faces of 100 m costs at most 0.01 dB, and one of 30 m costs 0.07 dB on average and 0.11 dB for the 20 worst lanes at 1 m, and at most 0.03 dB at 12 cm. A lateral bend (camber) of 100 m costs about 0.02 dB, and one of 30 m costs 0.16 dB on average and 0.41 dB for the 20 worst lanes at 1 m, and 0.08 and 0.17 dB at 12 cm. At 30 m the change of each lane scatters by 0.25 dB, so the worst-lane change of 0.50 dB is partly Monte Carlo noise (1,895 lanes, one seed, 10 μrad, walls $2\times$). For V1 (baseline guide, one seed): a twist of up to 30 mrad/m costs nothing measurable, 0.1 rad/m costs 2.4 dB at 1 m, and 1 rad/m or more breaks the link. Bow and camber of 30 m cost 0.1 to 0.2 dB, and a bow of 10 m costs 0.7 to 1 dB. A mirror corner at 25 cm with a facet angle error of 0.3 mrad costs up to 0.8 dB at 1 m (Section S2).

*Temperature, skew and backscatter (S2).* Without an empty band next to $u_y = 0$, the link would tolerate an index difference of only $3 \times 10^{-6}$ across the width, about 0.3 K across a 1 mm silica guide. The heat at the couplers flows mostly through the thickness of the guide, so we expect a smaller difference across the width (estimate). Over 30 mm the skew between the steepest and the shallowest lane is 13 ps. A counter-propagating link could carry emitters in one quadrant of the focal plane at each end and photodiodes in the other three, so the direction of each lane could be chosen at run time, at the cost of about a quarter of the light, which falls back on the emitters (estimate). The coated aspheres reflect little, and a small tilt keeps their reflections away from the emitters of the opposite direction. A two-dimensional thermal model (COMSOL) checks the difference across the thickness. It holds the die stack with 1 W/mm$^2$ under the die and a cold plate at $3 \times 10^4$ W/(m$^2$K), a glass substrate, a glass coupler column 10 mm tall, the guide and a glass bench cooled from below at 10 to $10^4$ W/(m$^2$K). If the column butts the end of the guide, the mean difference across the thickness is 0.1 to 0.25 K over the first 5 mm. If the column rests on the guide, it is 0.6 to 2.1 K under the column. Farther than 10 mm from the coupler it stays below 0.05 K. The column corners reach 2.5 to 8 K over a fraction of a millimeter. All cases stay within the 3 K that the empty rows absorb (estimates; the geometry is assumed).

*Lane density and reach (2.6).* The exponents of Eq. (13) follow from Eq. (12) and $\sigma_u \approx 2\sigma_\delta\sqrt{N_b}$. The reach ends when $\sigma_u$ reaches a fixed fraction of $d$, and $N_b$ grows as $L$/t at the faces and as $L$/W at the walls. In the Monte Carlo the 1.4 mm guide of E3 pays less at long lengths, as Eq. (13) predicts (Table S1). Halving $W$ to 0.5 mm doubles the number of guides and enlarges each cell by $\sqrt{2}$, which lengthens the reach by 1.4 times by Eq. (13). With aspheres and a uniform stop the Monte Carlo gives the opposite: at 1 m the guide of E2 costs 0.5 dB at 10 μrad and 1.3 dB at 20 μrad, against 0.0 and 0.6 dB for E1 (Table S1), because the random walk of Eq. (13) leaves out the diffraction at the narrower aperture (Section S3). At 20 μrad a 0.7 mm guide is limited by its emitters below about 40 cm, and a 1.4 mm guide below about 26 cm.

*Folded receiver (S10).* The Rx lens is cut along the mirror plane, and the mirror runs from the

facet through the lens to the photodiodes. After the 45° facet the plane of the exit face becomes the plane normal to the guide axis through the edge where the facet meets the exit face. A second mirror in the plane of a side wall would fold $\pm y$ as well. If the beams filled only the exit window, the virtual aperture would be $W \times 2$t for one mirror or 2W $\times$2t for two. Behind the silver facet the beams reach t(1 + tan $\alpha$) from the mirror, so for one mirror the aperture grows to about $W \times 2.8$t at the edge of the field. The Tx aspheres miss the Tx mapping by 0.26 of a cell for one mirror and by several cells for two. A three-asphere Rx lens optimized for one mirror and the exit window alone keeps every ray within 0.05 of a cell of the Tx mapping, but the wider footprint blurs the edge lanes by up to a cell. Re-optimized for the real footprint at the focal length of the Tx lens, the lens keeps the rms error of each lane within 0.064 of a cell over the 20 nm line and registers the two pieces within 0.034 of a cell. Its cells, however, are as large as those of the Tx, 20 µm, so each image needs about 40 fF of photodiode, which costs the worst lane about 1.5 dB at 1 m. The 0.65 lens keeps the rms error within 0.20 of a cell at worst. It spans $\pm 2.0$ mm across the guide and 2.2 mm from the mirror, against $\pm 2.3$ and 2.6 mm for the lens at the full focal length, so the coupler band with one fold shrinks from 18.5 to 17.3 mm. The Rx array shrinks to 0.42 of the Tx array per image. A mirror offset of 0.2 of a cell (2.6 µm at the 13 µm Rx cell) costs 0.04 dB at 1 m, and one of 0.3 of a cell (3.9 µm) costs 0.26 dB. Our best lens for two mirrors keeps the median ray within 0.08 of a cell, but 2% of the rays at the edge of the field miss by more than a cell.

*Receiver back end (S10).* The dynamic integrating preamplifier uses 50 fJ per decision with 0.24 mV of input noise and adds about 10% to the noise of the amplifier of a lane. The taps of the neighbor subtraction sit after the preamplifier gain; at the amplifier input they would raise its noise by 13 to 23%. Silicon nitride guides at 850 nm need about 2.5 µm of pitch for 12 cm (our estimate), so one layer at 20 Gb/s carries only 5 to 8 Tb/s/mm. Faster lanes will raise the density of advanced-package links further, but their reach stays near 2 mm.

*Coupler placement and photonic interposers (S10).* In a band beside the compute die, as in E1, the couplers serve any amount of traffic, but the data cross the base die on wires that cost 0.16 to 0.54 pJ/bit. Under the compute die, the arrays need no such wires. A hybrid bond at 9 µm pitch carries about 32 Tb/s/mm$^2$ at under 0.05 pJ/bit,[7] so the 260,000 lanes of a die in 2030 (215,000 plus 20% spare) need about 30 mm$^2$ of bonds. The couplers then set the limit. Each guide needs about 17 mm$^2$ of coupler at each end. Full disaggregation in 2030 needs about 35 guides (29 plus 20% spare), or about 600 mm$^2$, 70% of a $26 \times 33$ mm die, and 2032 needs about twice the die. The board is cut out under the couplers, so power would enter from the edge of the die, and the arrays would run near the temperature of the logic. With a quarter of the traffic off the package, 2030 needs about 10 guides, which fit. In 2032 and later, an array of 20 Gb/s modulators fed by lasers outside the package would cut the number of guides about fourfold. VCSELs with one shared coupler per guide end (design V1) carry 2,600 Tb/s per die in 37 couplers, about 330 mm$^2$ of coupler lenses (main text Sections 3 and 5). At the memory end, 41 stacks of a die share 37 guides, and their couplers sit beside the stacks (Section 6.4). A photonic interposer with slow electro-absorption modulators has small couplers, and a waveguide photodiode of a few fF needs less receiver energy. Its waveguides, however, carry about 4 Tb/s/mm per layer with four wavelengths, so the 2032 traffic of a die would need about seven layers across the whole perimeter of the die, or four with eight wavelengths. Each waveguide also needs a multiplexer and a demultiplexer, about 190,000 of each per die, and a splitter tree feeds every modulator. Only demultiplexers a few tens of micrometers across[72] would fit, and with these losses the laser needs about 0.1 to 0.3 pJ/bit. LiA carries the same traffic in one plane of guides, but its couplers need a band about 5.4 mm deep

around the die for V1, and the wires to this ring bring back part of the energy that the vertical bond saves. Between packages, the loss of LiA from emitter to photodiode is about 3 to 4 dB with one image read (Section S1), against about 11 dB for a modulator and two fiber couplings. All numbers in this paragraph are estimates.

*Waveguide links of Table S6 (**).* 20 Gb/s VCSELs, each coupled into its own silicon nitride waveguide in $SiO_2$ at 850 nm: crosstalk below $-20$ dB per neighbor over 12 cm needs a pitch of about 2.5 µm for $0.6 \times 0.22$ µm strips and 3.8 µm for $1.2 \times 0.1$ µm low-loss guides (scalar mode solver and coupled-mode theory, identical neighbors). Each layer then carries 5 to 8 Tb/s/mm, so 30 Tb/s/mm needs 4 to 6 layers at 20 Gb/s, or 19 to 29 layers at 4 Gb/s. The reach is set by a guide loss of 0.1 to 1 dB/cm (assumed) against about 10 dB of optical margin. Energy as in Section S5. At 1310 nm, silicon nitride guides with electro-absorption modulators need about 4 µm pitch (same criterion), about 250 guides/mm per layer. With four wavelengths per guide, one layer carries about 4 Tb/s/mm at 4 Gb/s, with about 0.06 pJ/bit of laser energy for a germanium photodiode and a laser efficiency of 15%, or about 0.1 to 0.3 pJ/bit once the multiplexers, demultiplexers and a splitter tree of 9 to 11 stages are counted, or 32 Tb/s/mm at 32 Gb/s with a serializer and clock recovery per lane (estimates). At 20 Gb/s per lane without a serializer, one layer carries about 20 Tb/s/mm, and the link uses about 0.2 to 0.9 pJ/bit with the modulator drive and the receiver, depending on whether the receiver keeps the photons per bit constant or is limited by amplifier noise. Beyond its package the interposer needs fibers.

*Guide fabrication (6.2).* Each plate loses only its own wedge in the sheared stack, so every bar has the same length. The facets are masked during cladding and silver-coated afterwards. A wall that is not square to the faces mixes $|u_y|$ and $|u_z|$ slightly at each reflection: over 1 m, a wall 100 µrad off square spreads a typical lane by about 0.04 of a cell rms, and 300 µrad by 0.15 of a cell, with no systematic shift (ray trace). Lanes near the resonances below spread much more. An angle error of the in-coupling facet up to 2 mrad costs less than 0.06 dB (Section S2). In the 18-lane ray Monte Carlo at 10 µrad, with 45° chamfers along all four long edges, a chamfer 30 nm wide costs the worst lane 0.1 dB at 1 m. A chamfer of 0.1 µm costs 0.8 dB at 1 m and 0.2 dB at 30 cm, one of 0.2 µm 2.1 dB at 1 m and 0.6 dB at 30 cm, and one of 0.3 µm 3.1 dB at 1 m and 0.9 dB at 30 cm. The light that meets an edge grows with the edge width times the length, so the tolerated width scales inversely with the reach. In the 25-sample runs of V1 (Section 5), a 0.1 µm chamfer mirrors the lanes next to the 45° Tx/Rx boundary into the transmit half, and a guard band of two pitches removes these failures. With 32% dark lanes, the worst lit lane of V1 needs 0.7 dB more at 1 m with the fabrication errors, mostly a squareness of 100 µrad, than with the slope error, roughness and assembly errors alone, for the worst of 25 samples. For E1, in runs that add one error at a time to the design case (mean over its 33 worst lanes, five realizations each), the squareness alone costs 2.7 dB at 50 cm and 3.4 dB at 1 m, and all the fabrication errors together cost 2.2 and 2.9 dB, so the errors do not add. In V1 at 1 m, a geometric chamfer of 0.2 µm leaves lanes that never reach $10^{-15}$ in 3 of 5 samples. At 50 cm, 0.2 µm costs nothing and 0.3 µm costs up to 3 dB. So the ray model allows a geometric chamfer of 0.1 µm at 1 m and 0.2 µm at 50 cm. A two-dimensional full-wave simulation of one edge (MEEP, 850 nm) shows that a real edge of 0.2 µm or less scatters like a geometric chamfer under 1 nm wide, one of 0.4 µm like one of 0.11 µm, and one of 0.5 µm like one of 0.33 µm. A real edge of about 0.4 µm therefore suffices at 1 m, and about 0.45 µm at 50 cm (estimate from one geometry and one lane angle). The same model shows that the scattered light goes toward the transposed lane, as the ray model assumes, and that part of it spreads into side lobes. The plates are stacked with a temporary bond, so each edge forms where a polished

wall meets a bond line. Abrasive grains smaller than the bond line erode it, and the glass corner beside the recess then rounds (estimate). A hard sacrificial film, 0.3 to 1 µm thick, on each plate face polishes no faster than the glass, so the recess and the rounding form at the outer edge of the film, and the glass corner stays inside hard material with no gap. Silicon nitride suits ceria slurries, in which additives slow its removal to about 1/80 of that of silicon dioxide,[73] and hot phosphoric acid strips it. Amorphous carbon strips in an oxygen plasma that does not etch glass. The strip must leave the faces as smooth as polished. Optical contact of the plates, with no bond, would put the corner inside one glass block and may reach the 1 m width. It needs plates flat to about $\lambda/20$ over their length, contact that reaches the rim, where unbonded spots usually sit,[74] and a release that does not chip the edges (to be verified with a polishing vendor).

*Wedge (6.2).* Belle II specified its 1.25 m quartz bars at a parallelism of 4 arcsec, 19 µrad.[45,46] We rerun V1 with a wedge of 19 µrad on the 134 lanes next to the Tx/Rx boundary and on the 130 worst lanes elsewhere, five samples each. At 50 cm the power does not change. At 1 m a face wedge of 19 µrad leaves lanes that never reach a BER of $10^{-15}$ in three of five samples, with the walls at 10 µrad. A wall wedge of 19 µrad, with the faces at 5 µrad, raises the power of the worst lit lane by 2 to 6 dB at 1 m. The face wedge therefore sets the reach. Glass wafers 300 mm across are polished to a thickness variation of 0.4 µm,[62] a face wedge of about 1.4 µrad; a 1 m plate at this level has not been shown.

*Squareness resonance (2.6, 5).* Take the faces at $z = 0$ and $z = t$ and the walls at $y = \gamma z$ and $y = W + \gamma z$, a parallelogram cross section with squareness error $\gamma$. To first order in $\gamma$, a wall reflection maps $(u_y, u_z)$ to ($-u_y$ + 2$\gamma$u_z, $u_z$ + 2$\gamma$u_y), which keeps $\rho^2 = u_y^2 + u_z^2$. Write a = $|u_z|$ and $b = |u_y|$. The k-th wall reflection changes a by $2\gamma b s_k$, where $s_k = \pm 1$ is the sign of $u_y u_z$ before it. The sign flips once at every wall and every face reflection, so $s_k = s_0(-1)^{k+m_k}$, where $m_k$ = $\lfloor$rk + $\phi\rfloor$ is the number of face reflections before it, $r$ the ratio of the face and wall reflection rates, and $\phi$ set by the entry point. Expanding $(-1)$^$\lfloor$x$\rfloor$ in its odd Fourier harmonics shows that the mean of $s_k$ vanishes unless $r = p/n$ with $p$ and $n$ odd. At $r = p/n$ it is $\pm 1/n$, with the sign set by $\phi$.

Near $r = p/n$, the phase of the n-th harmonic advances by $\pi n(r - p/n)$ per wall reflection. At fixed $\rho$, $r$ changes with a as dr/da = $(W/t)\rho^2/b^3$. The pair of a and this phase then obeys a pendulum equation. Its separatrix spans $D = (4b/n)(2\gamma t/\pi W)^1/2$ along the circle of radius $\rho$, and its small oscillations have a period of $(2\pi Wt/\gamma)^1/2/\rho$ along the guide. A ray that starts on the resonance reaches its largest move after about half this period; before that the move grows as about $2\gamma b\rho L/(nW)$. The separatrix holds the directions whose angle $\theta$ on the circle lies within $\pm D/2\rho$ of the resonance line. Since $r = (W/t) \tan\theta$, this range is $\Delta r/r = (D/2\rho)/(\sin\theta \cos\theta) \approx (2/(n \sin\theta))(2\gamma t/\pi W)^1/2$, independent of $\rho$. For $r = 1$ ($\theta = 35°$, $n = 1$) at $\gamma = 100$ µrad it is about $\pm 2.3\%$.

A ray trace of the parallelogram checks these results (single rays, 16 entry points, detuning scanned across the separatrix, $\rho = 0.26$, $W = 1$ mm, $t = 0.7$ mm). At $\gamma = 100$ µrad the largest moves are 1.46, 0.77, 0.61, 0.50 and 0.35 cells for $r$ = 1, 3, 1/3, 5 and 3/5, against $D = 1.60$, 0.84, 0.63, 0.54 and 0.36 cells. At 25 µrad both halve, as $D \propto \gamma$^1/2. At $r = 1$ the largest move is 0.39, 1.61 and 1.77 cells after 12 cm, 50 cm and 1 m at 100 µrad, and 0.08, 0.32 and 0.65 cells at 20 µrad. The $r = 1/3$ line has $n = 3$, so it is weaker than $r = 3$ although its lanes have a larger $|u_y|$. Ratios with an even numerator cancel because both walls tilt alike. A symmetric trapezoid, with the walls tilted by $\pm\gamma$, swaps the two sets: ratios of two odd integers cancel, and ratios with an even numerator drift ($r$ = 2, 4, 2/3 and 4/3). Ratios with an even denominator, such as $r = 1/2$, cancel in both shapes because the two faces are parallel. A ray trace of all 6,875 V1 lanes over 1 m

(200 rays per lane) gives the largest move of 2.9 cells at $r = 1$ for the parallelogram and 2.1 cells at $r = 2$ for the trapezoid; one wall tilted by $\gamma$ acts as half of each. The Monte Carlo of Section 5 tilts both walls alike. With the walls tilted as a trapezoid, a Monte Carlo of 2,985 lanes (16 Gb/s, 3% dark lanes) needs 0.1 to 0.3 dB less power than with the parallelogram. In the 25-sample runs of V1 at 1 m, the lanes within $\pm 3\%$ of $r = 1$ need on average 2.0 dB more power than without the fabrication errors and those at $r = 3$ need 1.6 dB more, against 0.6 dB for the lanes next to these lines.

*Values behind the main-text summaries (5 and 6).* Fig. 5(a), light at the guide input for the 3,525 read lanes with 32% dark lanes, at 50 cm and 1 m: 30.8 and 37.5 µW with ideal lenses and a perfect guide, 43.5 and 52.0 µW with the real lenses (one guide each), 46.0 and 56.2 µW with the slope error, roughness and assembly errors alone and 49.2 and 66.6 µW with the fabrication errors (worst of 25 samples each). The VCSEL output is the guide input divided by 0.93: 52.9 and 71.6 µW with the fabrication errors (medians 51.4 and 69.0 µW), 57.5 and 77.7 µW with the lens spacing error of Table 1 (0.36 and 0.35 dB; Section S2), and 79.7 and 107.6 µW with the ISI. With every read lane lit, the guide with the slope error, roughness and assembly errors alone needs 3.8 dB more at 50 cm and 3.2 dB more at 1 m on its worst lane. The guard band holds 4.7% of the lanes and the outer ring 2.7%. Without the guard band, the worst lane next to the diagonal needs about 300 to 1,110 µW at 1 m in the 25 samples. With both groups empty, a median of 58 lanes per guide still need more than 150 µW at 1 m. Without the squareness error, the 130 worst lanes need 72.3 µW at 50 cm and 90.7 µW at 1 m in 90% of the guides (1,895 lanes, all lit). Leaving the lanes within $\pm 5\%$ of $r$ = 1, 3 and 5 empty, another 8% of the array, would lower the 90th percentile to 74.8 and 102.1 µW (same runs; the bands were chosen on these runs). In the roughness runs the steepest lanes scatter up to 2.6% of their light into other lanes over 1 m. A twist of 30 mrad/m needs about 0.06 N·mm of torque (estimate). At a mirror corner, a facet angle error of 1 mrad costs 2.5 to 3.9 dB at 1 m, a facet flatness of 200 µrad rms slope costs at most 0.4 dB, and the facet coating adds about 0.04 to 0.13 dB per corner (estimate, not modeled). In the baseline guide the worst lane of E1 needs 18.9 µW at 12 cm, 19.6 µW at 50 cm and 20.6 µW at 1 m. With the fabrication errors it needs about 33.5 µW at 50 cm in the worst of the 25 samples, about 155 µA (estimate), and 22.5 µW at 12 cm. A VCSEL dissipates about 1.4 mW even near threshold. With standard cooling ($3 \times 10^4$ $W/m^2K$) a guide end lights 2,388 of its 3,525 read VCSELs. Recalibration every 0.75 to 1.5 K keeps the fold-phase drift penalty at 0.11 to 0.24 dB, and a static slide of the bench is calibrated out to 0.2 dB or less. The 37 couplers of V1 take a band about 5.4 mm deep in two staggered rows, and the 74 couplers of the two-die package take about 8.1 mm in three rows. One row of 18 couplers carries up to about 1,300 Tb/s with standard cooling and two rows of 40 about 2,900 Tb/s (estimates). A modulator array fed by external lasers carries about 130 Tb/s per guide at 20 Gb/s (Section S8; estimate). The write lanes, with 64% of them dark, need 65.6 and 86.1 µW of VCSEL output with the ISI. The median lit lane needs 0.8 to 1.0 dB less than the worst lit lane. V1 receiver at 20 Gb/s (pJ/bit; HSPICE, 7 nm, 0.70 V, 85 °C): amplifier 0.0084, latch with its clock buffer 0.0058, clock 0.012, eight neighbor taps merged into the latch 0.0013, weight storage 0.0002, phase adjust and recalibration 0.0022, electrical routing 0.0095. The bundle at 20 Gb/s, with its drive set by the same rule as V1: 0.89 mA off and 1.45 mA on at 85 °C, margins 6.9, 5.9 and 4.8 dB, 0.138 pJ/bit for the VCSEL and driver, 0.037 pJ/bit for the receiver without taps and recalibration (estimates).

*Cladding (6.2).* At 450 nm (E1), fused silica has an index of 1.466 and needs a cladding of index 1.35 or less to keep $u_c = 0.39$. The outermost lanes reach $|u|$ = 0.375 (Section S2), where

3 μm lets through about 0.03 dB over 1 m; at 0.385 the same film would lose 0.6 dB (three-layer calculation, $s$ and $p$ averaged). At 850 nm (V1) the index of fused silica falls to 1.4525, and the evanescent field reaches farther into the cladding. A cladding of index 1.335 gives $u_c = 0.394$. Through 5 μm of it, a lane at $|u|$ = 0.384 would lose 0.18 dB over 1 m. Through 8 μm it loses less than 0.01 dB. V1 therefore needs an index of 1.335 or less and a thickness of at least 8 μm. At the couplers the light of all lanes, about 0.15 W per guide, crosses the cladding at about 25 W/cm$^2$, so the film is inorganic. V1 launches up to about 0.8 W per guide end, about 130 W/cm$^2$ (estimate). Nanoporous silica is dip- or spray-coated conformally in several layers, to 3 to 5 μm for E1 and to 8 μm or more for V1, because thick single layers crack, and sealed with a few tens of nanometers of ALD $Al_2O_3$ or $SiO_2$, because water in the pores raises the index. Fluorides such as $MgF_2$ ($n \approx 1.38$) would shrink the guided cone of fused silica from 0.39 to about 0.34 and cost about a quarter of the lanes.

*Bench and module rail (6.3).* The bar carries its own cladding, so the bond lies outside the optical field. On silicon, the coupler body can be a borosilicate glass of about 3.3 ppm/K, close to the 2.6 ppm/K of silicon. On an organic substrate (about 15 ppm/K) no glass matches, and a compliant bond takes the mismatch, about 1 μm across a 3 mm coupler for a 30 K swing (estimate). The aspheres do not depend on the substrate material. The bench expands at 0.5 ppm/K. The rail is a carbon-fiber composite (about 0 ppm/K) or Invar (1.2 ppm/K). Each module board is pinned next to its coupler, with a pin in a slot at its far edge, and has its own voltage regulators and management. Twinax cables carry the electrical I/O between modules, and power and management cables run to a busbar and a backplane on the tray. The tray holds the rail at one fixed and one flexure mount, and the slack of the cables takes the motion between them. Over 1 m and 30 K the rail and the bench differ by about 15 μm, and the module board and package substrate between each pin and its coupler add about 13 μm per end. Mating the bench at the middle of the operating range keeps the slide within about $\pm 0.02$ mm (estimate). The fold mirror rides on the bench, so it moves with the exit window, and a slide in either direction loses no light. A slide of 0.05 mm moves the image by up to 0.09 of a cell (ray trace). On a shared FR-4 board the slide would reach $\pm 0.2$ mm, and the lens would allow a swing of only about 4 K on a 1 m link. Within one package the substrate sets the distance, and an organic substrate keeps the slide within $\pm 0.03$ mm up to about 10 cm (estimate).

*Drift (6.3).* An untracked image shift along both axes costs the worst lane about 0.2 dB at 1 m for 0.05 of a cell, 0.3 dB for 0.06 and 0.5 dB for 0.08. A shift of 0.08 of a cell costs about 0.2 dB along $u_y$ alone and 0.4 dB along $u_z$ alone (18 lanes, three seeds, 10 μrad). Re-solving the neighbor weights on the shifted image recovers 23 to 30% of the cost of a 0.06-cell shift at 1 m and almost none at 30 cm. The Rx lens sits on the photodiode side, so the slide of the bench moves the image only through the lens aberrations. Thermal expansion and the index change of the Rx lens scale the image by about $1 \times 10^{-5}$ per kelvin. A full calibration lights each of 6,875 lanes for 1 μs.

*Lens tolerances (5.6).* We perturb the three elements of the shared coupler lens (decenter, tilt and clocking of each element and of its back surface, thickness, gaps, index and form; 200 trials per tolerance set) and trace the direct and folded pieces of 80 images. The split is the distance between the centroids of the two pieces of one image. A decenter along $y$, toward the fold mirror, moves the two pieces in opposite directions: 10 μm on the first element splits the worst image by 1.0 cell. The same decenter along $x$ mostly shifts the image, which calibration absorbs. Tilts of 0.5 mrad, clocking of 2 mrad, an index error of $10^{-3}$ and a form error of 0.25 μm peak to valley each split the image by 0.07 cell or less. With element decenters of 5 μm and surface decenters of 6 μm

**Table S2** 20 Gb/s VCSEL versus aperture (estimates)

| Aperture (µm) | Energy (pJ/bit) | Heat per lane (mW) |
| --- | --- | --- |
| 3.5 | 0.12–0.15 | 1.9–2.4 |
| 5 | 0.22–0.41 | 3.6–6.5 |
| 6 | 0.33–0.79 | 5.2–12.5 |
| 8 | 0.57–0.75 | 9–12 |

($2\sigma$), the split grows by 0.39 cell in the median lens and by 0.82 cell at the 90th percentile. With the elements seated on the mirror plate by datum flats (1 µm) and the surfaces centered within 2 µm, it grows by 0.13 and 0.24 cell. With each element aligned along $y$, it grows by 0.10 and 0.16 cell. A link Monte Carlo with the point-spread functions of five such lenses at both ends (baseline guide, one surface set, 1,815 lanes, 20 Gb/s, 26% dark lanes) gives the cost to the worst lit lane at 50 cm and 1 m: 0.0 dB for a split growth of 0.16 cell, 0.7 dB for 0.26 cell, 1.4 to 1.5 dB for 0.40 cell, 1.7 dB for 0.82 cell, and 4.5 to 5.0 dB for 1.22 cell, where 70 to 81 lanes fail. The 0.82 cell lens costs 1.0 dB at the Tx end alone and 0.7 dB at the Rx end alone. Each case is one lens draw (estimates).

## S5 VCSELs: Aperture, Modes and Heat

V1 uses oxide-confined VCSELs with a 3.5 µm aperture. This section estimates how the aperture sets the energy and the heat. All numbers in this section are estimates.

We scale a rate-equation model fitted to a 3.5 µm VCSEL (threshold 0.25 mA) to larger apertures a. The threshold grows about as $a^{1.33}$, and the series resistance falls about as $a^{-1.55}$. For each aperture we choose the drive levels with the lowest energy at 20 Gb/s for an eye penalty of at most 1.5 to 2.5 dB with a decision-feedback tap. The energy includes 0.6 V of driver headroom. The heat per lane is the electrical power minus the light. A VCSEL at 20 Gb/s emits more light than its lane needs (V1 keeps 4.3 dB at 1 m, Section 5.2), so its current is set by the speed, not by the power. A wider aperture therefore costs energy. For V1 at 20 Gb/s and 85 °C the drive is 0.89 mA off and 1.54 mA on (main text, Section 5.2). The off level is 1.9 times the threshold. The drive gives an extinction ratio of 4.1 dB and an OMA of about 290 µW. Against the OMA, the eye closes by 1.4 dB (PRBS15, worst case over the pattern, no decision-feedback tap, receiver of second order at 0.7 times the lane rate; worst eye over a sampling error of $\pm 6$ ps around the best phase, Section 5.6). Fig. 5(a) adds this as the ISI row. The lens spacing error of Table 1 costs another 0.35 dB (Section S2). The margin at 1 m is 4.5 dB. It is 3.7 dB with a threshold 15% higher, 3.8 dB at 95 °C, 2.7 dB at 105 °C, and 1.8 dB at 105 °C if the sensor reads 3 K low. A temperature sensor in each coupler sets the drive. From 85 °C to 105 °C the off level rises by 7.5 µA/K and the on level by 12.0 µA/K, to 1.04 and 1.78 mA, and the drive is set 3 K high for the sensor error. The 85 °C drive, held fixed, closes the eye at 105 °C. A fixed drive that passes the same checks, 1.04 and 1.78 mA, costs 0.021 pJ/bit more (estimates).

Rate-equation model scaled from a 3.5 µm fit; ranges span two scalings of the differential gain with aperture.

Each mode of a VCSEL has its own line. A line of one VCSEL can fall within the receiver band, about 14 GHz at 20 Gb/s, of a line of its neighbor. With a spread of $\pm 1$ nm between devices, one pair of lines collides with a probability of about 3%, so with $M$ modes each, collisions are common once $M \geq 3$. One collision closes the eye by about $2(x_1)^{1/2}/M$, where $x_1$ is the share of

one edge neighbor in the light on the pixels of a lane. The Monte Carlo gives a signal-to-crosstalk ratio of 12 to 16 dB on these pixels. The penalty is then 0.75 to 1.26 dB for one mode, 0.24 to 0.38 dB for three, 0.12 to 0.19 dB for six and 0.08 to 0.12 dB for nine. A penalty of 0.2 dB or less needs four to six modes. Table 2 does not rely on this estimate. It takes three wavelengths in diagonal stripes, in which every pair of lanes at one wavelength collides (below). Mode-partition noise acts through the stop, which passes less of the higher modes. A coherent mode Monte Carlo at 1 m gives 0.3 to 0.8 dB for a mode-partition coefficient of 0.3 and a mode radius of 3 µm, at most 0.07 dB for a coefficient of 0.1, and 2 dB or more for a mode radius of 2 µm (estimates). Other modal noise within one lane is not modeled.

Design V1 (main text Sections 3 and 5) runs the VCSELs at 20 Gb/s in 13 µm cells and shares one coupler per guide end between both directions. We model the VCSEL with two-level rate equations fitted to a published 3.5 µm oxide-aperture device[41] and scale them to 85 °C (threshold $\times 1.91$, D-factor $\times 0.89$, slope efficiency $\times 0.75$, the ratios measured between 25 and 85 °C on a 3.5 µm device of the same generation;[55] at 105 °C we extrapolate them to $\times 2.45$, $\times 0.79$ and $\times 0.61$). With the driver (HSPICE), the transmitter uses 0.19 pJ/bit at 10 Gb/s and 0.14 pJ/bit at 20 Gb/s. A hybrid-bonded VCSEL heats by about 4.4 K/mW. Measured devices of 6 to 14 µm aperture have a thermal resistance of about 17 K·µm/mW divided by the aperture,[57].[58] This gives 5.0 K/mW at 3.5 µm on the substrate, and a heat model of the bonded device lowers it by about 10%. With the junction at 85 °C or below, heat sets the number of lit lanes: about 72 Tb/s per guide at 20 Gb/s with standard cooling, with about 32% of the read lanes left as dark lanes, those that need the most light, and the receiver heat counted. We model the beats with a coherent field model of $7 \times 7$ lanes (coupled guide modes, ideal lenses, a 20 µm emitter pitch with mode radii of 2 to 4 µm, 36 cases of lane position, mode radius and slope error, random beat phases). The model uses the 4.1 dB extinction of V1, so the beat acts on both levels, and the decision threshold does not follow the beat. With all lanes at one wavelength, beat noise at 1 m costs 1.0 dB in the median case and 4.8 dB in the worst for one mode, and 0.9 and 2.7 dB for three modes. At 30 cm or less the worst case costs 1.1 to 1.6 dB. The beat coupling runs along the rows and columns. A side neighbor couples about 0.02 of the signal, a lane two cells away 0.005 to 0.010, a lane three cells away 0.003 and a diagonal neighbor 0.0005 (medians at 1 m). V1 therefore uses three wavelengths in diagonal stripes, with the wavelength set by (row + column) modulo 3. The lanes that share a wavelength then cost 0.10 dB in the worst case at 1 m and 0.30 dB at the 99th percentile of the phases (0.14 and 0.38 dB for three modes). Lanes at different wavelengths must stay at least 0.3 nm apart to keep their beat outside the receiver band. A design step of 0.7 nm leaves 0.38 nm in the worst case of aperture, etch depth, self-heating and temperature gradient, and a residue of about 0.1 dB or less. V1 is bonded with its p-side on the base die, the substrate is removed, and the VCSEL emits through the n-side mirror. A step of about 14 nm etched into this mirror, about eleven pairs from the cavity and under three dielectric pairs, shifts the wavelength by about 0.7 nm in a transfer-matrix model (0.04 to 0.06 nm per nm of etch). Such an etch has been shown next to the cavity, with a depth control of 1 nm.[59] The VCSEL with this mirror is not modeled. With the two directions interleaved cell by cell and one wavelength, the beats cost 0.5 dB in the worst case, and the ray Monte Carlo needs 0.5 to 1.4 dB more light on the worst lit lane, so V1 keeps the two directions in separate halves. Near-end crosstalk in the shared coupler comes from reflections at the lens surfaces. With an antireflection coating of 0.25% per surface, a ghost trace gives a signal-to-ghost ratio of 28.8 dB rms on the worst lane, which costs less than 0.1 dB; the coatings must stay at 0.5% or below. Reflections from the far end return to the cells of the lane

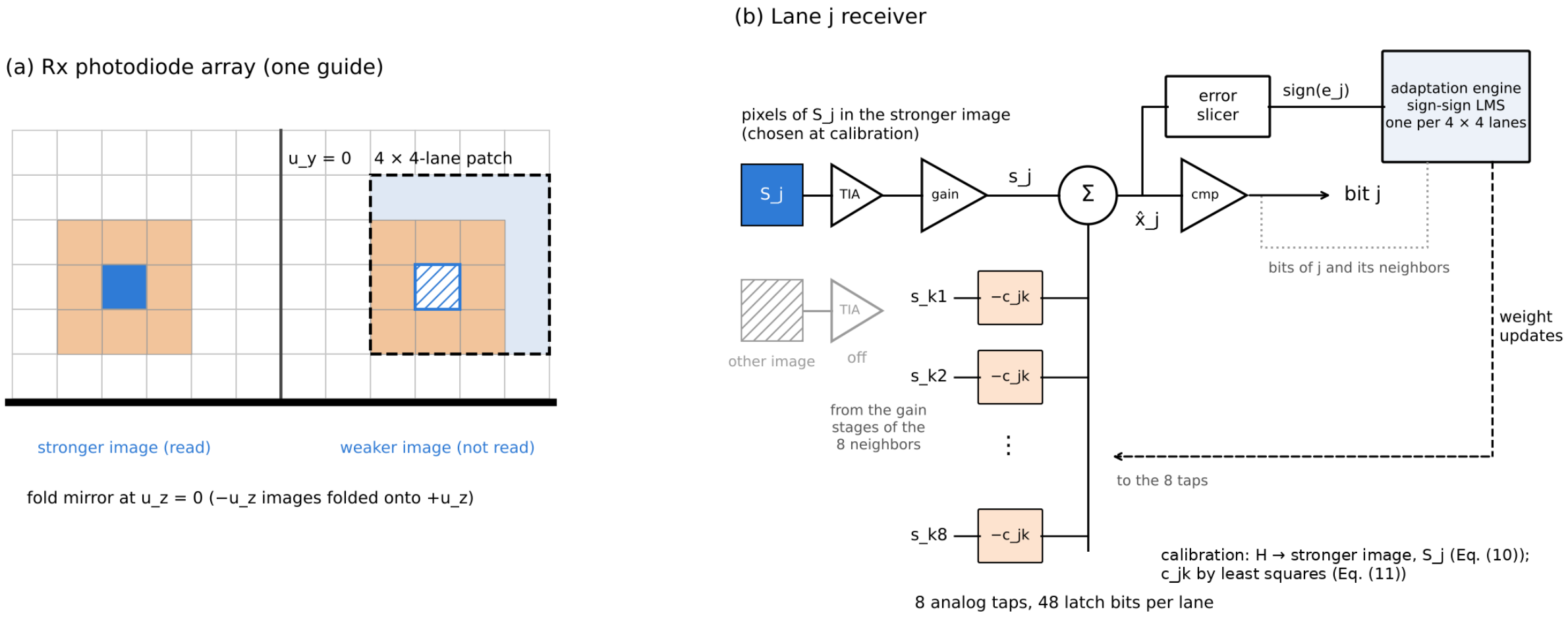


**Fig S5** Receiver of Section 2.5 (schematic). (a) Photodiode array of one guide with one mirror fold at $u_z = 0$ (Section S10). Lane j (blue) has two images, mirrored about $u_y$ = 0, and eight neighbors (orange). Each square is one cell of $q\times$ q pixels. Lane j uses the stronger of its two images. The dashed square (light blue) marks a patch of $4 \times 4$ lanes that shares one adaptation engine. Lane j and its neighbors need not fall in one patch, so the engine also reads the decided bits of neighbors in adjacent patches. (b) Circuit of lane j: the amplifier of the stronger image (the amplifier of the other image is off), a gain stage, eight neighbor taps, the comparator, the error slicer and the shared adaptation engine.

that sent them and reach its VCSEL; Section 5.6 of the main text bounds this optical feedback. All numbers in this paragraph are estimates.

## S6 Receiver Circuit

Fig. S5 sketches the receiver of Section 2.5 for E1, where a mirror folds the images at $-u_z$ onto those at +$u_z$ before detection (Section S10). Each lane then has two images, at $\pm u_y$. Calibration measures the light in both images of lane j and assigns the pixels of the stronger one to its set $S_j$ (Eq. (10)). One amplifier converts the summed photocurrent of these pixels into $s_j$; the amplifier of the other image is switched off. Without the fold, each lane has four images and four amplifiers. A second mirror in the plane of a side wall leaves one image and one amplifier. A gain stage follows. Eight analog taps then subtract the weighted sums of the neighbors (Eq. (11)) before the comparator. An error slicer gives the sign of the residual. One adaptation engine per patch of $4 \times 4$ lanes updates the 48 weight bits of each lane by sign-sign LMS from this sign and the decided bits. The engine and the lane circuits sit under the photodiode array, so the weights stay inside the patch.

## S7 µLED Option E1

This section holds the µLED design E1: its design steps, lens and emitter models, losses, driver and energy budget. E1 uses blue µLEDs at 450 nm at the 4 Gb/s bus rate, one guide per direction and the same guide core and lane grid as V1. Section 6.5 of the main text summarizes it.

### *Microlens and emitter coupling*

The capacity of Eq. (6) is reached only if each beam fills the guide aperture and each lane fills most of its cell. A µLED needs a microlens for both. The microlens holds the emitter at its focus and collimates the light of each point of the emitter. The Tx lens maps the direction of each collimated beam to a position in its stop, so an emitter $f_m W$/f wide along $y$ and $f_m t$/f along $z$, where $f_m$ is the focal length of the microlens, fills the rectangular aperture of the guide. A round Tx stop would reach only $\pi t$/(4W) of the capacity. The Tx lens also maps each position on the microlens aperture to a lane direction, so an aperture $F p_e$ wide fills the central fraction $F$ of the pitch cell along each axis. The coupler is thus a Köhler arrangement:[75] the emitter is imaged onto the stop, and the square microlens aperture, acting as the field stop, onto the lane cell. A Lambertian emitter of uniform brightness then fills both its cell and the stop uniformly.

Each lane thus receives the étendue $G_{\text{lane}} = F^2 G_{\text{guide}}/N$. A Lambertian emitter of area $A_e$ behind a microlens that collects $|u_y|$, $|u_z| \leq u_m$ couples the fraction

$$\eta_c = \min\left(P(u_m),\ \frac{G_{\text{lane}}}{\pi a^2}\right) \tag{S3}$$

of its light, where a = $\surd A_e$ is the effective width of an emitter of any shape, such as the rectangular µLED of E1, and P($u_m$) is the fraction of the light of a Lambertian emitter inside the square $|u_y|$, $|u_z| \leq u_m$: 4u_m$^2/\pi$ for $u_m \leq 1/\surd 2$, and $1 - (4/\pi)[\arccos u_m - u_m(1 - u_m^2)^{1/2}]$ above, where the unit circle clips the corners of the square. The emitter that just fills the lane has the matched width

$$a_m = \frac{\sqrt{G_{\text{lane}}}}{2u_m}. \tag{S4}$$

A wider emitter loses the light that the lane cannot accept. A narrower one couples all the light the microlens collects, but must run at a higher current density. The emitter pitch does not enter $G_{\text{lane}}$. It sets the focal length $f$ of the Tx lens (Eq. (8)). The microlens scales with the pitch. Its aperture $F p_e$ fills the cell, and its focal length is

$$f_m = \frac{F p_e}{2u_m}. \tag{S5}$$

The emitter that fills the stop, $f_m W$/f wide along $y$ and $f_m t$/f along $z$, is then

$$a_y \times a_z = \frac{F n_1 d\, W}{2u_m} \times \frac{F n_1 d\, t}{2u_m}. \tag{S6}$$

Fig. S6 shows the emitter and its microlens in cross section, to scale. The lens is a cap of high-index imprint resin ($n \approx 1.94$ at 450 nm, estimate) on an OrmoComp spacer 3.3 µm thick, 0.9 µm above the box top. Its square aperture is 15.4 µm wide. The land between the lenses lies at the height of the aperture corners and carries the black matrix.

We trace the light that leaves the box in the ray Monte Carlo of Section S7 through this lens. The lens shape alone puts 0.96 of the light that an ideal lens collects ($|u_y|$, $|u_z| \leq 0.8$) into the stop. The resin–spacer interface passes 0.985 and the curved face 0.994 with a conformal (ALD) $MgF_2$ coating, so the lens passes 0.94 (ray trace of the earlier 13 µm lens; three-dimensional FDTD of the 15.4 µm lens, with diffraction at its aperture, gives 0.89, Section S7). A coating that thins as the cosine of the slope gives 0.92, and a bare face 0.84. The gap may range from 0.8 to 1.0 µm

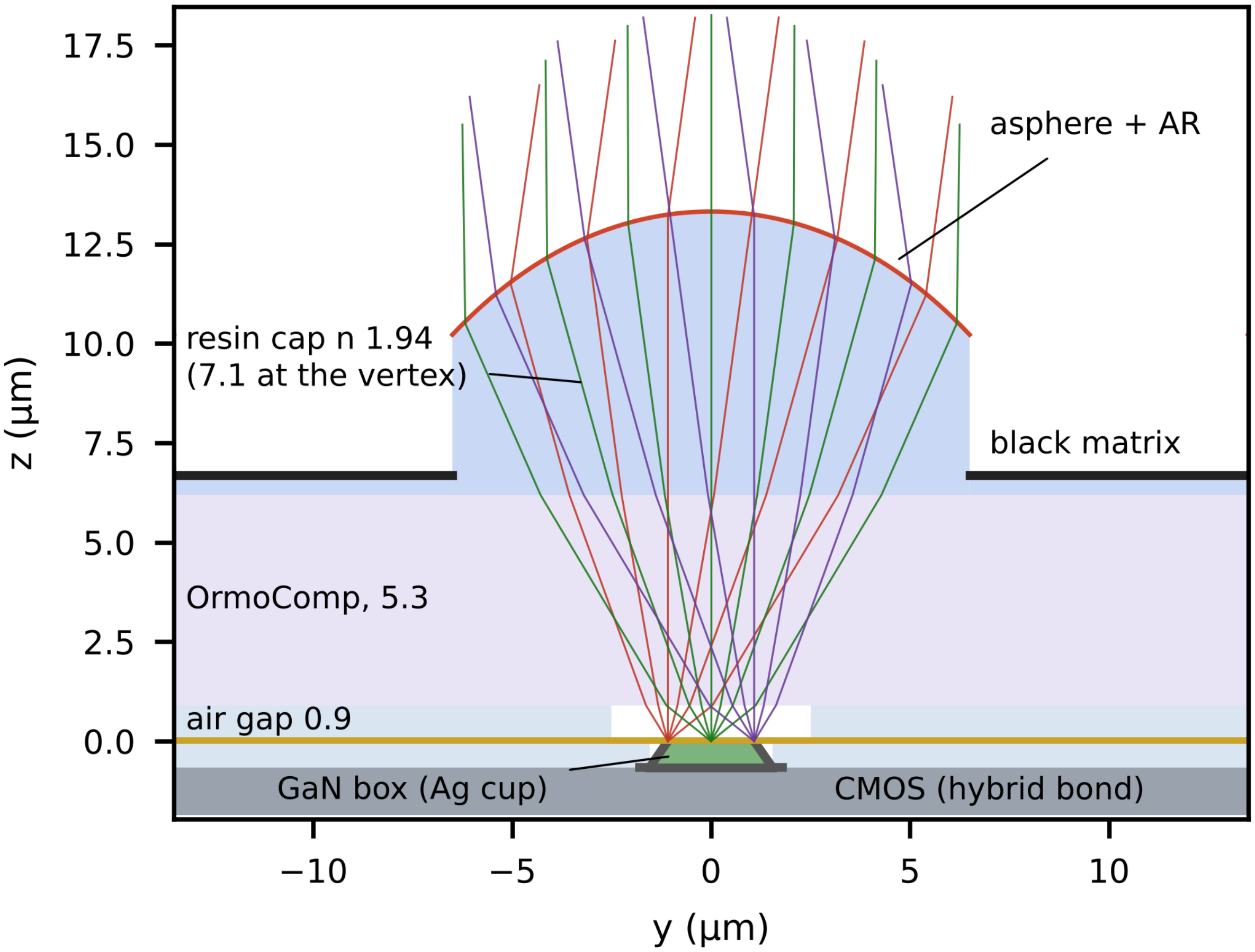


**Fig S6** E1 µLED and microlens in cross section through the lens center along $y$, to scale (one 20 µm cell; thicknesses in µm). Rays from the center and the two edges of the box top leave the asphere ($R = 7.6$ µm, $k = -0.58$) collimated, each at its own tilt.

(0.90 to 0.93), and the cap index from 0.01 below to 0.02 above its design value (0.91 to 0.94). An offset between lens and box costs 3% at 0.1 µm and 10% at 0.25 µm. Less than $10^{-7}$ of the light reaches the stop of a neighboring lane through the neighboring lens.

A ray trace misses diffraction at the lens aperture. A two-dimensional full-wave simulation of the lens section (MEEP, 40 and 60 pixels per micrometer agree within 0.002) places line sources of both polarizations on the box top and counts the light that leaves within the stop, relative to the light that enters the spacer. A source at the center gives 0.83 (s) and 0.90 (p), against 0.88 and 0.94 for a ray trace of the same section. Sources near the edge of the box lose more, 0.56 and 0.61 at 1.0 µm from the center against 0.86 and 0.94, because diffraction at the 13 µm aperture spreads each beam by about 0.035 in direction cosine past the edge of the stop. Averaged over the box width, the full-wave result is 0.86 of the ray trace. A scalar estimate of this spill gives 0.93 along the 2.17 µm side and 0.91 along the 1.52 µm side, so the full lens delivers about $0.94 \times 0.84 \approx 0.79$ of an ideal lens. This two-dimensional check used the earlier 13 µm lens. Three-dimensional FDTD of the 15.4 µm lens gives 0.80 of an ideal lens with a bare face (Section S7).

**Table S3** Reference designs E1 and V1 (E1: $F = 0.77$ at the center with graded cells, $q$ = 6, aspheric lenses, 4 Gb/s per lane; V1: VCSELs at 20 Gb/s per lane, shared coupler)

| Parameter | E1 | V1 (VCSEL, shared coupler) |
| --- | --- | --- |
| Thickness $t$ (mm) | 0.7 | 0.7 |
| Guide width $W$ (mm) | 1 | 1 |
| Cladding index $n_2$ ($u_c$) | 1.35 (0.389) | $\leq 1.335$ at 850 nm, $\geq 8$ µm thick (0.394) |
| Cell width $d$ | $3.56 \times 10^{-3}$ ($4.63 \times 10^{-3}$ at the rim) | same lane grid as E1 |
| Capacity (cells/mm) | 9,500 | 9,500 |
| Lanes used | 7,426 | 6,875 (3,350 and 3,525 each way; guard band and outer ring empty) |
| Bandwidth density | 30 Tb/s/mm of edge; 1.4 Tb/s/$mm^2$ under the die (est.) | Up to 138 Tb/s per mm of guide width at 20 Gb/s, both directions in one guide; about 10 Tb/s/$mm^2$ under the die (heat-limited, Section 5) |
| Emitter size (µm) | $2.2 \times 1.5$ | 3.5 (oxide aperture) |
| Emitter contact (µm) | $1.8 \times 1.2$ | 10 (mesa) |
| Pitch $p_e$ (µm) | 20 (26 at the rim) | 18.4 diagonal, 26 along the axes (24 and 34 at the rim) |

### *Design steps*

We choose two reference designs, E1 and V1, so that most parts of the link rest on demonstrated technology. V1 is the main design. E1 is the lower-energy option for links up to 50 cm. Both use the same guide core and lane grid; V1 needs a cladding of lower index and greater thickness. Table S3 lists the design parameters. In E1, the emitters are blue µLEDs at 450 nm, modulated at 4 Gb/s per lane as in a commercial µLED link,[15] at a pitch of 20 µm, eight times the 2.5 µm pitch of µLED microdisplays.[76] The guide is fused silica, for which published polishing data meet the slope tolerance of Section 5.6.[42,43] The lenses are three molded aspheres of catalog glass (Fig. S7), made by the precision glass molding used in volume for camera optics.[47] E1 uses CMOS photodiodes and V1 uses Ge-on-Si or GaAs photodiodes. Both designs use a receiver back end in a 7 nm CMOS node. Silicon absorbs 450 nm light within about 0.4 µm,[67] so a shallow photodiode can carry a high bandwidth. V1 uses VCSELs at 850 nm. The VCSELs have a 3.5 µm oxide aperture, as in published high-speed devices (Section S5), and run at 20 Gb/s. V1 carries both directions in one guide, with one shared coupler at each end (Section 3).

The steps below use E1 as the example to describe the link design; V1 follows the same steps. We size E1 so that one 1 mm wide guide carries 30 Tb/s. At 4 Gb/s per lane this takes about 7,400 lanes per guide. A cladding index of 1.35 and a cell width of $3.56 \times 10^{-3}$ give about 9,500 cells (Eq. (7)), which can accommodate these lanes plus a 20% margin reserved for tolerances. The guide thickness sets the étendue of each cell and thus the size of the emitter. At a given current, a smaller emitter runs at a higher current density, which shortens the carrier lifetime and raises the modulation bandwidth (see Emitter current and energy below).[77,78] A smaller emitter also suffers from more nonradiative recombination at its sidewalls.[79] We choose µLEDs about 2 µm in size based on µLED microdisplays.[76]

We choose the microlens aperture to be 15.4 µm. A larger aperture collects more light from the µLED but narrows the guard band and raises the crosstalk between neighboring lanes. A smaller one collects less light and needs more drive current. With this choice, a lane at the center of the

lane disk fills $F = 0.77$ of its cell along each axis. Eq. (6) then gives $t = 0.7$ mm.

With a microlens that collects up to $u_m \approx 0.93$ along each axis, the matched emitter is a $2.2 \times 1.5$ µm rectangle in the ratio of $W$ to $t$ (Eq. (S6)). We introduce a silver recycling box around the µLED (Fig. S6) to increase the collection efficiency and keep light out of the neighboring microlenses. The microlens is designed as a cap of high-index imprint resin with an air-equivalent $f_m \approx 8.1$ µm such that each emitter's image fills the guide stop (Eq. (S5)).

Lanes toward the rim of the lane disk experience more reflections through the guide and spread more (Section 2.6). Instead of a fixed cell width, we grade it along the two axes independently by varying the emitter pitch from 20 to 26 µm while keeping the emitter and the microlens dimensions the same. The rim lanes then fill 0.59 of their cells along each graded axis, and the wider guard band isolates their spread. The grading decreases the number of cells by 12%.

The guard band sets the crosstalk budget. At $\sigma_\delta = 10$ µrad and $L = 1$ m, $N_b \approx 450$ (Eq. (12)) gives $\sigma_u \approx 0.12$ d. With $F = 0.77$, a lane near the center spills about 1.4% of its power across each cell edge, and four neighbors give a signal-to-crosstalk ratio of about 12.5 dB before we apply the neighbor subtraction (Eq. (11)). A rim lane reflects more often, but its 1.3 times wider cell keeps the spill at about 0.15% per edge (22 dB).

The Tx lens has $f = 3.8$ mm (Eq. (8)). We design it with three air-spaced aspheres of molded glass (M-LAC14, M-FDS910, M-LAC14; Fig. S7). A µLED has a linewidth of about 20 nm, so the lens must be achromatic within the linewidth. The Rx lens consists of three anamorphic aspheres with one fold mirror. We choose its focal length to be 0.65 times that of the Tx lens, which shrinks each cell image and lowers the photodiode capacitance. Section S10 describes the Rx lens design. In V1, the VCSEL beam fills only the central 0.46 of a cell (Section S5), so V1 needs no microlens or recycling box. Its shared coupler lens has three anamorphic aspheres of N-LAK14 and SF6. The lanes in use cover about $2.6 \times 1.3$ mm of its focal plane, and its steepest surface slope, 55°, is within the edge slopes that molding vendors list (below 65°; estimate).

### *Lens models and diffraction*

We model two effects that blur each lane even in perfectly flat glass: diffraction at the guide aperture and the aberrations of the Tx and Rx lenses. Diffraction spreads a lane over about $\lambda/(n_1 W)$ and $\lambda/(n_1 t)$ in direction cosine. Each point of an emitter gives a beam that the aperture truncates, and the points add in intensity, so a lane’s angle spectrum is the fill of its cell convolved with the far field of the aperture. In E1 a µLED of uniform brightness behind its microlens fills the stop uniformly, and the aperture adds sinc-shaped tails that reach the neighboring cells. In V1 the VCSEL beam fills only the central 0.46 of a cell, and the VCSEL far field, not a microlens, sets how the beam fills the stop (Section S5).

We trace rays through the designed Tx and Rx lenses. In E1 the Tx lens maps position to direction cosine, $x = fu$, over $|u| \leq n_1$u_c $\approx 0.57$ in air for beams that fill the guide aperture, and the Rx lens maps direction back to position with 0.65 f (Design steps above). In V1 one shared coupler lens with 0.65 f does both jobs at each guide end. The aperture stop of each lens is its facet. For E1 we trace over the 20 nm line of the µLED. The lateral chromatic shift of the Tx lens largely cancels in the Rx lens, and the Rx blur includes the residual. At the Rx the reflections split each beam into pieces that go to different images (Section 2.6). Each piece fills only the part of the aperture between the stop edge and the split, so we randomly sample the diffraction angle of each of its rays from the diffraction pattern of that narrower aperture.

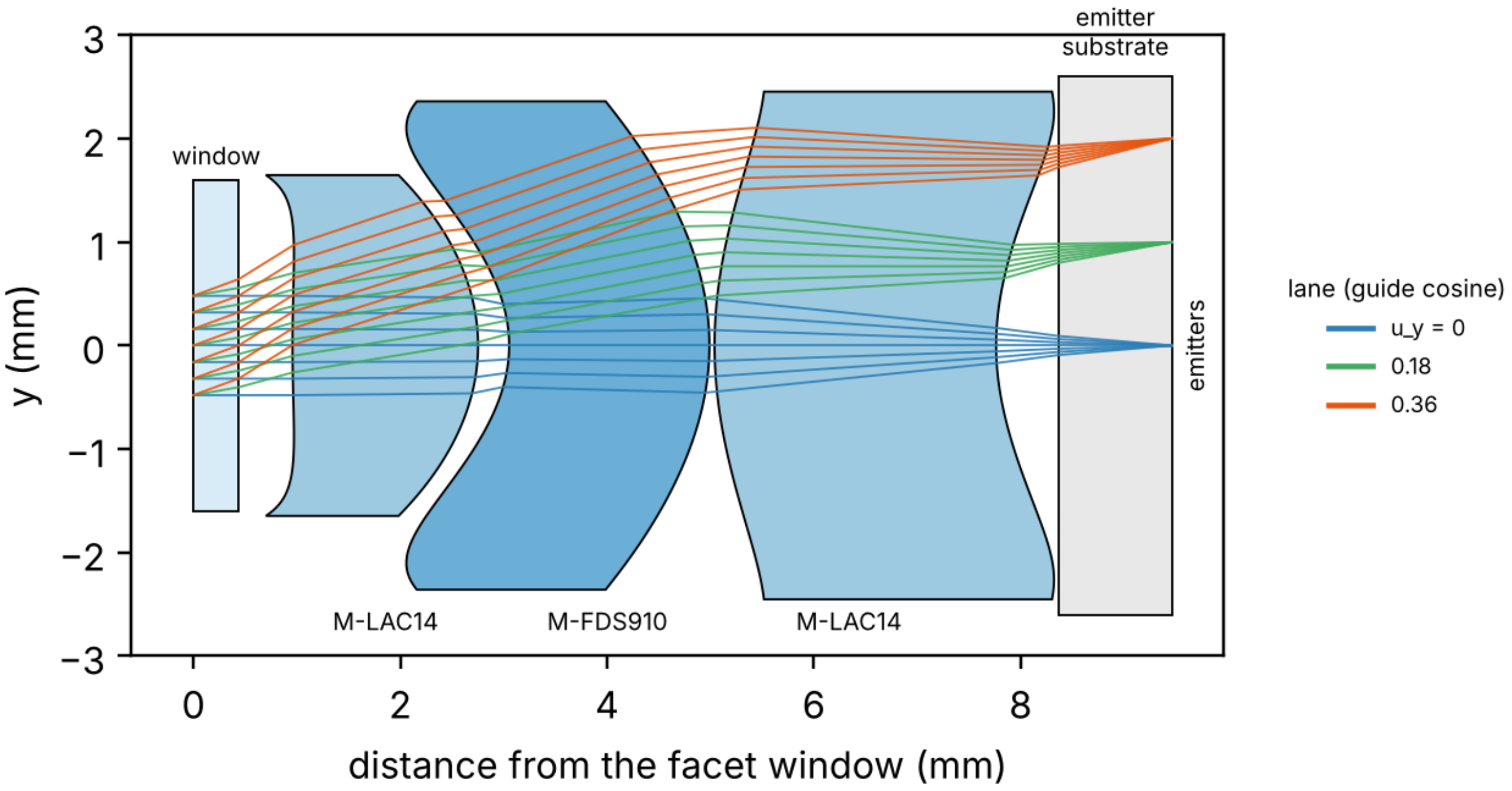


**Fig S7** Tx coupler of E1 drawn to scale, from the emitters to the facet: three molded aspheres (M-LAC14, M-FDS910, M-LAC14) with $f = 3.8$ mm (Section S7). Colors mark three lanes. Meridional section at 450 nm, from the 1 mm stop at the facet window to the emitter plane; lanes at $u_y$ = 0, 0.18 and 0.36 in the guide focus 1.0 and 2.0 mm off axis.

### *Emitter, driver and receiver models*

We model the blue InGaN µLED with an ABC model: A = $2 \times 10^{6} s^{-1}$, $B = 2 \times 10^{-11}$ $\text{cm}^3/s$ and $C = 1.7 \times 10^{-30}$ $\text{cm}^6/s$ for three 3-nm quantum wells.[80] These values reproduce the measured peak external efficiency of blue µLEDs, 37% near 3 A/$\text{cm}^2$.[79] We include sidewall recombination with a surface recombination velocity $v_s = 10^4$ cm/s (Section S1). We model the VCSEL with two-level rate equations fitted to a published 3.5 µm device.[41] We model the emitter driver with HSPICE and 16 nm predictive FinFET models, a node in which each driver fits under its emitter (Sections S1 and S5). We model the receivers with HSPICE and 7 nm predictive FinFET models[52] at 0.70 V and 85 °C. We choose 7 nm because most of the receiver energy is in digital circuits, which shrink with the node. The receiver uses an inverter amplifier with resistive shunt feedback.[53] For each lane rate and photodiode capacitance we take the largest feedback resistor that keeps the bandwidth at 0.7 times the lane rate,[54] and we integrate the noise up to the lane rate. An 8-fin amplifier for E1 has 0.077 µA rms input noise at 4 Gb/s with 20 fF of photodiode and 5 fF of wiring and uses 21 fJ/bit; a 16-fin amplifier for V1 has 0.59 µA at 20 Gb/s (Section S1). V1 needs five times the bandwidth of E1. More fins give the transconductance to reach it with a larger feedback resistor, whose thermal noise is lower.

We define $P_L$ as the optical modulation amplitude (OMA), the on level minus the off level the emitter needs to achieve a BER of $10^{-15}$. For V1 we use the extinction ratio of its 20 Gb/s drive, 4.1 dB, and a relative intensity noise (RIN) of $-140$ dB/Hz. The off level adds shot noise, and RIN adds noise in proportion to the light, so the $P_L$ of V1 rises by about 0.5 dB, 0.1 dB of it from the off level alone (estimate, worst lit lane of 25 samples). The model takes this RIN on both levels. The shot-noise limit at the two levels of V1 is about $-146$ and $-150$ dB/Hz. A VCSEL with a 4 µm oxide aperture reaches $-154$ dB/Hz at ten times its threshold,[81] and the 850 nm Ethernet

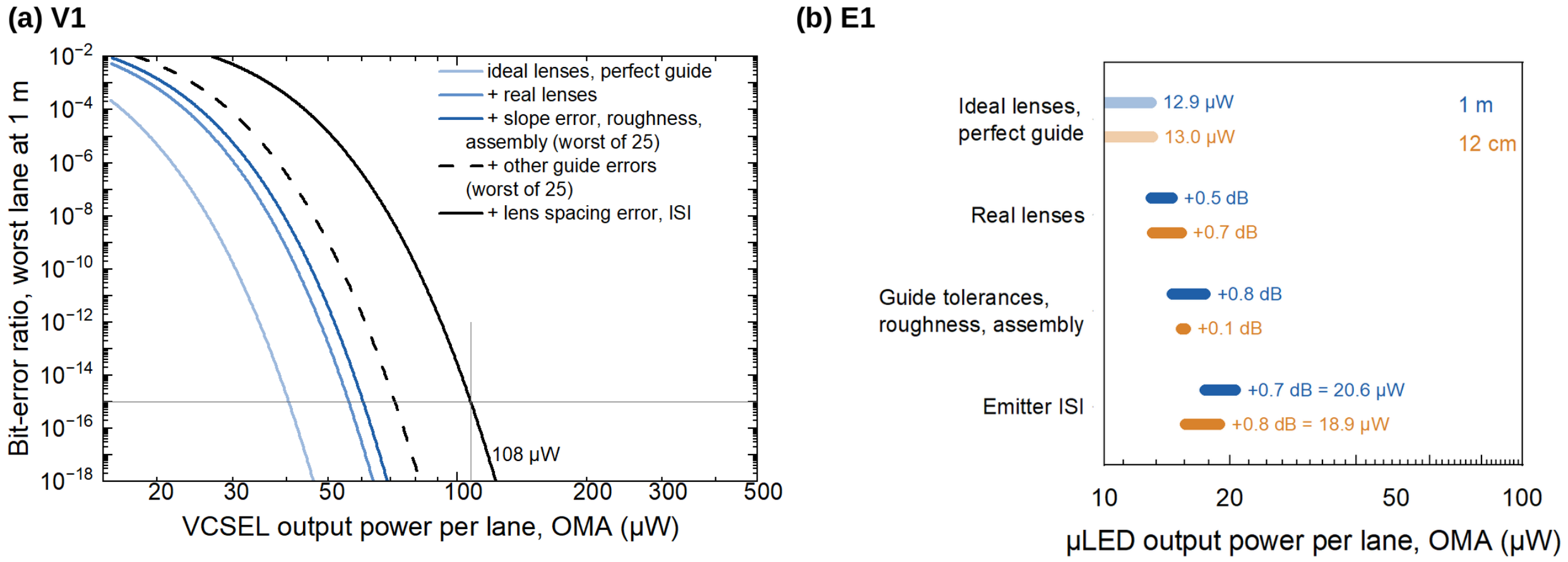


**Fig S8** (a) BER of the worst lane of V1 at 1 m versus VCSEL output power for each row of Fig. 5(a) of the main text; each curve is a lane at the threshold of its row. (b) Emitter power $P_L$ (OMA) per lane that the worst lane of E1 needs for a BER of $10^{-15}$ at 1 m (blue) and 12 cm (orange). Each row adds one effect: the real lenses; the guide tolerances, roughness and assembly errors; and the µLED ISI (Emitter current and energy below). The bars are the worst of 1,895 lanes (Section S1). The receiver noise is that of the amplifiers of Section 4.3 with shot noise; for V1 it adds an extinction ratio of 4.1 dB and a RIN of $-140$ dB/Hz.

transmitter of 10GBASE-S may have a RIN12OMA up to $-128$ dB/Hz at an extinction ratio of 3 dB (Clause 52 of[60]), about $-138$ dB/Hz when referred to the sum of the two levels. The one level of V1 runs at about 3.2 times threshold and the zero level at about twice threshold. The RIN noise grows as the square of the level, so the one level carries about 87% of it. The receiver model, applied to the worst lit lane of each of the 25 samples, gives the sensitivities of Section 4.3: a zero level at $-135$ dB/Hz costs less than 0.1 dB, $-138$ dB/Hz on both levels about 0.3 dB, $-136$ dB/Hz about 0.9 dB, and $-135$ dB/Hz about 1.4 dB (spread over the 25 samples at most 0.2 dB). An isolated lane with an open eye, as in a fiber bundle, has nearly the same sensitivity (1.3 dB at $-135$ dB/Hz) and fails near $-131$ dB/Hz (estimates). The µLED driver of E1 has an on–off ratio of about 20, so in E1 the OMA is within 0.2 dB of the on level, which we neglect. In V1 the light at the guide input is 0.93 of $P_L$ (launch efficiency, estimate). The estimate takes a Gaussian far field with a $1/e^2$ half-angle of $\lambda/(\pi W_0)$ and a mode radius $W_0$ of 3 to 5 µm, which gives 0.91 to 0.96 through the shared coupler lens. The energy per bit is the sum of the emitter driver, the receiver circuits and the wire that carries each lane from its photodiodes to the bus or SerDes slot. This wire is about 0.4 mm of unrepeated wire at 0.025 pJ/bit per mm (Table S4). For V1 it also includes the serializer from the bus rate (Section 5).

### *Power budget of the worst lane*

Fig. S8(b) shows the emitter power $P_L$ that the worst lane of E1 needs for a BER of $10^{-15}$ over 1 m (on-board interconnects) and over 12 cm (in-package interconnects). The receiver sensitivity and the optical losses alone need about 13 µW per lane. Various imperfections raise this to $P_L = 20.6$ µW at 1 m and 18.9 µW at 12 cm. At 12 cm the guide tolerances, roughness and assembly errors add only 0.11 dB. The lenses and diffraction set the power. In the following, we discuss each imperfection and its impact on the link performance. The emitter and driver circuit models then convert the emitter power to the transmitter energy per bit, and the receiver models give the rest.

### *Lens, facet and guide losses*

The lenses and facets account for most of the losses in the first row of Fig. S8(b), and the lens blur is the second row. Three air-spaced aspheres of molded glass (Fig. S7) blur each lane by at most 0.039 of a cell at the edge of the field over the 20 nm line of the µLED. With a perfect guide, this blur raises the power of the worst lane by 0.5 dB at 1 m and 0.7 dB at 12 cm (Fig. S8(b)) against ideal lenses. With antireflection coatings the lens passes 0.996 over its six coated surfaces and 0.976 internally (catalog data). The steep aspheres need a conformal coating, such as one grown by atomic layer deposition.[82] A coating that thins with the slope would cost the edge lane 0.7 dB.

We coat both 45° facets with silver and assume a reflectance of 0.965, as reported by experiments in the blue (for silver on glass with the light incident through the glass).[83]

### *Diffraction of the split beams and the receiver*

The diffraction of the split beams at the exit facet sets the first row of Fig. S8(b). With ideal lenses and a perfect guide, it raises the power of the worst lane by 0.28 dB at 1 m and 0.40 dB at 12 cm to maintain the same BER, after the neighbor subtraction below. Without the split, diffraction puts 2.3 to 3.3% of the light of a lane outside its cell. The split at the Rx raises this to 4.1 to 6.6%, by a factor of 1.8 to 2.0 (Section 2.6).

We recover this light by summing every pixel of the cell and subtracting the eight neighbors (Eqs. (10) and (11)). The subtraction gains 0.4 to 1.3 dB and tolerates 10% errors in its weights (Section S4).

### *Slope error*

Fig. S8(b) assumes an rms slope error of 10 µrad on the faces and 20 µrad on the side walls. We assume twice the slope error on the side walls, because they are polished as narrow strips of a sliced stack. State-of-the-art precision polishing achieves smaller values. Mid-spatial-frequency data for polished large optics imply slope errors of 3 to 7 µrad.[42,43] These data come from large optics, and slope data for polished bars remain to be measured. At twice the slope errors of E1 (20 µrad on the faces and 40 µrad on the side walls), $P_L$ rises to 24 µW at 50 cm and 31 µW at 1 m (Fig. S9(b)). With 32% dark lanes, twice the slope error costs V1 0.4 dB at 50 cm and 0.8 dB at 1 m (Fig. S9(a)). E1 loses 1.7 dB at 1 m with every lane lit, so the two numbers are not like for like.

### *Emitter current and energy*

The emitter sets the ISI row of Fig. S8(b) and converts $P_L$ into a drive current. We adopt a µLED structure with a recycling box (Fig. S6). The box sends more of the emitted light into the lane than a plain µLED does. It lowers the drive current of E1 from about 130 µA, which a plain µLED would need, to 87 µA. The box is a GaN mesa whose $2.2 \times 1.5$ µm top is the matched emitter (Fig. S6). Silver covers its 70 to 75° walls, and an oxide–silver mirror lies below it. Light outside the lane cone returns by total internal reflection, and the slanted walls turn part of it into the cone.

Our ray Monte Carlo calculation, confirmed by three-dimensional FDTD within 3%, puts 31% of the emitted light into the lane, against 20% for a plain µLED. With the microlens, the Tx lens and sidewall recombination, E1 needs 87 µA at 4.4 $kA/cm^2$ for the emitter power. The 31% assumes evaporated silver on the walls, about 2% less reflective than bulk silver. Averaged over the array,

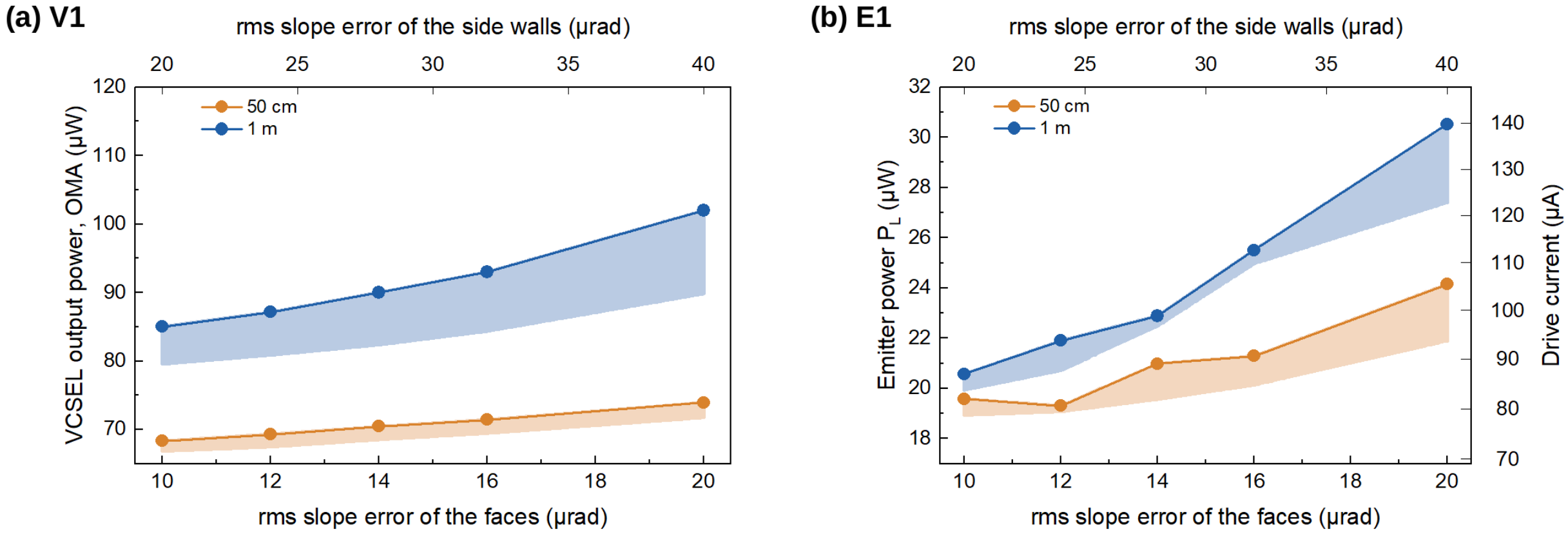


**Fig S9** (a) VCSEL output power (OMA) that the worst lit lane of V1 needs at 20 Gb/s, including the 1.4 dB VCSEL ISI (last row of Fig. 5(a)), for a BER of $10^{-15}$ versus the rms slope error of the faces, at 50 cm and 1 m (ray Monte Carlo, $l_c = 1$ mm, the 3,525 read lanes with 32% dark lanes, the assembly errors of Fig. 5). The 10 μrad points are the baseline guide with a Gaussian slope spectrum. Unlike the last row of Fig. 5(a), they leave out the other guide errors and the lens spacing error, so they lie below its 107.6 and 79.7 μW. Every point includes the roughness. (b) Emitter power $P_L$ that the worst lane of E1 needs for a BER of $10^{-15}$ versus the rms slope error of the faces, at 50 cm and 1 m (ray Monte Carlo, $l_c = 1$ mm, 1,895 lanes, all lit). The side walls have twice the slope error of the faces (top axis), and the assembly errors of Fig. S8(b) are included. The 10 μrad points are the runs of Fig. S8(b), which include the roughness; the other points add the roughness penalty of Section S2 and the emitter ISI at the current density of each point. Each band spans the worst lane of the three surface realizations at 10, 12, 14, 16 and 20 μrad. The right axis of (b) gives the drive current of the recycling box.

the emitters run about 7 K warmer than the liquid that cools the package (Section 6.3). The μLED junction can be even warmer. Our ABC model does not take that into account.

At this current the driver consumes about 45 fJ/bit (HSPICE, plus an 85 to 90% efficient converter for the cathode rail). Its common cathode at $-2.35$ V keeps every device within a 0.85 V thin-oxide rail. A current trim in each driver equalizes the emitters. Calibration measures the level of each lane and sets its trim, as displays do for each pixel. We drive the emitters at about 4.4 $kA/cm^2$ for speed (3.1 GHz, against 2.1 GHz at 2 $kA/cm^2$). μLED links have reached 4 Gb/s per lane at about 100 μA.[15]

The finite emitter bandwidth raises the power that the worst lane needs by 0.70 dB at 4 Gb/s (the ISI row of Fig. S8(b)). We model the emitter with a rate equation, $dn/dt = J/q - An - Bn^2 - Cn^3$, coupled to the transistor-level driver and fitted to a blue μLED that reaches 2.1 GHz at 2 $kA/cm^2$ and 3.3 GHz at 5 $kA/cm^2$.[84] The driver speeds up the emitter with a short current boost at each rising edge and carrier extraction at each falling edge. With this edge shaping, the ISI costs 0.70 dB at 4.4 $kA/cm^2$, nearly the same at BERs of $10^{-12}$ and $10^{-15}$. A vendor reports these bandwidths in the trade press.[84] Peer-reviewed studies of blue GaN μLEDs report 2.75 GHz at 15 $kA/cm^2$[85] and 3.73 GHz at 11 $kA/cm^2$.[86] A published 7 μm μLED stays near 2 GHz from 1 to 5 $kA/cm^2$ by shortening the carrier lifetime.[87] At the same efficiency it would lower the ISI to 0.58 dB. A 2 μm μLED that reaches 1.35 GHz at 5 $kA/cm^2$[85] would raise the ISI to 2.0 dB and the current to about 100 μA at about 5 $kA/cm^2$ (estimates).

**Table S4** Performance and energy of E1 (4 Gb/s per lane, one mirror fold)

| Quantity | E1 |
| --- | --- |
| Emitter power at 1 m, 10 µrad (µW) | 20.6 |
| Emitter power at 12 cm, 10 µrad, BER $10^{-15}$ (µW) | 18.9 |
| Emitter power at 1 m, 20 µrad (µW)* | 31 |
| Emitter power at 50 cm, 20 µrad (µW)* | 24 |
| Drive current per lane (µA) | 87† |
| Current density ($kA/cm^2$) | 4.4† |
| Heat density at the Tx array ($W/mm^2$) | 0.36† |
| Tx driver (pJ/bit) | 0.045† |
| One transimpedance amplifier (TIA), 7 nm (pJ/bit) | 0.021 |
| Latch, clock, taps and recalibration, 7 nm (pJ/bit) | 0.028† |
| Electrical routing to the bus slot (pJ/bit) | 0.010† |
| Optical link (pJ/bit) | 0.09–0.11 |

### *Performance and energy*

The energy follows from the $P_L$ of Fig. S8(b). With µLEDs, LiA carries 30 Tb/s per millimeter of die edge over up to 1 m at about 0.1 pJ/bit with a 7 nm receiver (Tables S4 and S6). This is the baseline guide. With the fabrication errors of 25 simulated samples, E1 keeps this density up to 50 cm at about 0.14 pJ/bit (Section 6.5). V1 reaches 1 m with these errors and carries about 2.4 times the bandwidth per guide at 20 Gb/s at about 0.21 pJ/bit (Section 5). Advanced-package electrical links achieve the same edge density over only about 2 mm. Optical I/O chiplets reach farther than LiA but use about 5 pJ/bit with their SerDes, and waveguides with one 4 Gb/s lane each would need about 20 layers. The driver takes the largest share of the energy (0.045 pJ/bit), followed by the latch, clock and calibration circuits (0.028 pJ/bit), the amplifier (0.021 pJ/bit) and the electrical routing to the bus slot (0.010 pJ/bit). The drive current is about 87 µA.

Ray Monte Carlo with aspheres and neighbor subtraction, worst of 1,895 lanes, $l_c = 1$ mm. * faces at 20 µrad, walls at 40 µrad, 1,895 lanes (Fig. S9). Other rows: faces at 10 µrad (Fig. S8(b)); current, heat and driver at 1 m. Rx: the 0.65 lens of Section S10, stronger image of each lane. Current with sidewall recombination ($v_s = 10^4$ cm/s). TIA: HSPICE, 7 nm predictive models, 85 °C. Latch, clock and calibration: 7 nm estimates. Driver: HSPICE, 16 nm predictive FinFET models; driver energy includes an estimate for the conversion of the $-2.35$ V rail. Electrical routing to the bus slot: unrepeated, 0.025 pJ/bit per mm over 0.4 mm (estimate). † scaled from earlier runs or estimated.

### *µLED link*

E1 is the lower-energy option. At 4 Gb/s, the bus rate, it needs no SerDes. In the baseline guide its worst lane needs about 20 µW at every length (Figs. S8(b) and S9(b)). Over 25 simulated samples with the fabrication errors of Section 5, the worst lane needs about 33 µW at 50 cm in the worst

**Table S5** Locating materials and the longest link that keeps the Rx slide within $\pm 0.03$ mm over 30 K

| Locating part | Expansion (ppm/K) | Size | Longest link |
| --- | --- | --- | --- |
| FR-4 board or organic package substrate | 15–18 | any | 11–13 cm |
| Low-expansion organic board | 5–12 | any | 17–44 cm |
| Glass panel or glass-core substrate | 3.2–7.2 | panels to about 0.5 m | 0.30–0.74 m |
| Silicon | 2.6 | wafers to 0.3 m | 0.95 m |
| Invar | 1.2 | any | 2.9 m |
| Carbon-fiber composite, tuned layup | about 0 | any | 4 m |

*Expansion values from vendor and literature data (estimate for the ranges). A size limit below the longest link sets the reach of that material.*

of the 25 samples, and the optical link then uses about 0.14 pJ/bit (estimate; 0.11 pJ/bit at 12 cm). At 1 m the outermost ring of lanes fails in some guides, so we state E1 for links up to 50 cm. The µLED stays far below the heat limit of the coupler. Its rate is set by the emitter bandwidth: about 5 Gb/s with measured devices. A µLED link therefore caps at about 37 Tb/s per guide.

Two parts of E1 have not been built. The µLED recycling box and its resin microlens cap need a process that holds the emitter at the microlens focus.

## S8 Modulator Array Fed by External Lasers

Section 6.5 of the main text replaces the emitters by an array of electro-absorption modulators fed by lasers outside the package. Light from one laser that reaches two lanes interferes. We add this to the ray Monte Carlo of Section 4.1 with a random static phase per lane and per pixel. One laser for all lanes raises the worst lane by about 1.9 to 2.7 dB. Nine lasers in a $3 \times 3$ tiling, in which the nearest cells fed by one laser lie three cells apart along both axes, raise it by at most 0.3 dB from 3 to 20 cm. A GaAs substrate passes 980 nm but absorbs 850 nm, so we choose 980 nm with InGaAs wells. Cells 1.15 times wider bring the worst lane back to the level of 850 nm at the cost of about a quarter of the lanes, which leaves about 6,500 lanes, or about 130 Tb/s per guide at 20 Gb/s. Silicon absorbs 980 nm only weakly, so the photodiodes must be germanium. An extinction of 6 to 8 dB raises the laser power by about 1 to 1.3 dB. The link uses about 0.1 to 0.25 pJ/bit. About 0.07 to 0.15 pJ/bit of this is the wall-plug energy of the lasers, which is spent outside the package. A resonant modulator that works in transmission at 20 Gb/s has not been shown. All numbers in this section are estimates.

## S9 Module rail for long links

Section 6.3 fixes the bench at the Tx end and lets it slide at the Rx end. The slide is $\Delta = (\alpha_{\mathrm{loc}} - \alpha_b) L \Delta T$. Here $\alpha_{\mathrm{loc}}$ is the in-plane expansion of the part that locates the two packages, $\alpha_b = 0.5$ ppm/K is that of the fused-silica bench, $L$ is the link length and $\Delta T$ is the temperature swing. The 0.65 Rx lens tolerates $\pm 0.03$ mm. With the bench mated at mid-range, a 30 K swing then allows $\alpha_{\mathrm{loc}} - \alpha_b$ of at most 0.06 mm/(30 K $\cdot L$). Table S5 lists the longest link that each locating material allows.

Within one package the substrate locates both couplers. An organic substrate keeps the slide within $\pm 0.03$ mm up to about 10 cm, and a glass-core substrate extends this to the size of the

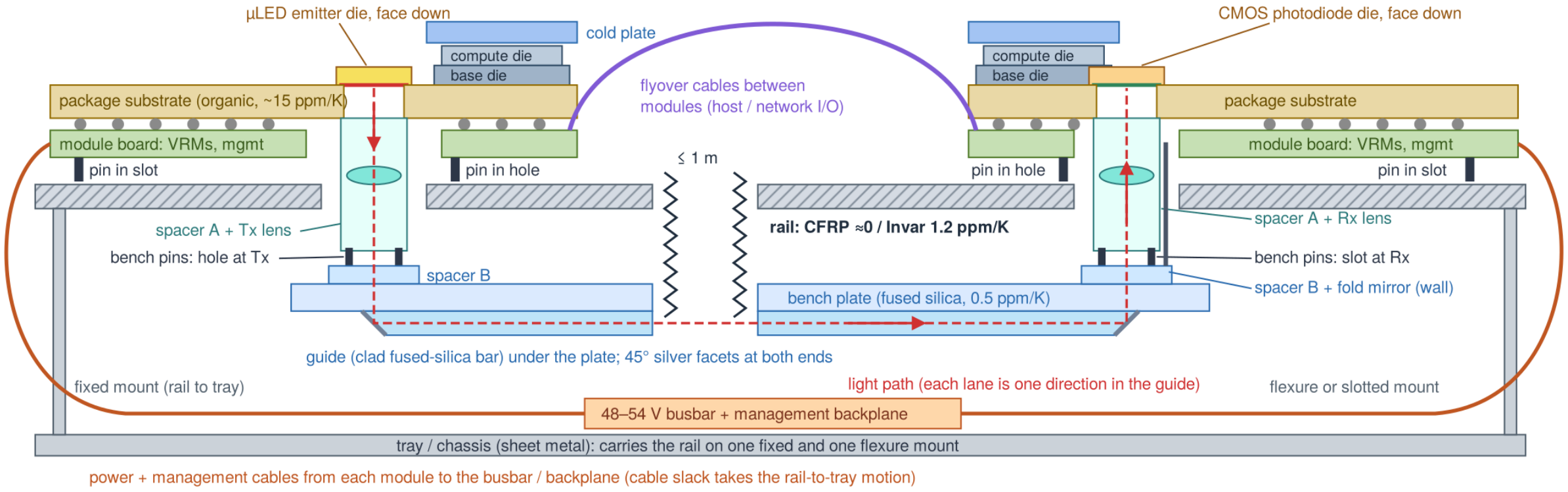


**Fig S10** Cross-section of a link on the module rail, from emitter to receiver (schematic, not to scale; the guide is broken in the middle). Each package sits on its own module board, which is pinned to a rail of low expansion: a pin in a hole next to the coupler and a pin in a slot at the far edge. The bench mates to the coupler by a pin and hole at the Tx end and a pin and slot at the Rx end. The fold mirror stands on the bench. Twinax cables join the modules, and power and management cables run to a busbar and a backplane on the tray. The tray holds the rail at one fixed and one flexure mount.

package. Between two packages on one FR-4 board, the slide reaches about $\pm 0.2$ mm at 1 m. The lens then allows a swing of only about 4 K. Glass panels of 3.2 to 3.3 ppm/K can carry two packages up to about 0.5 m and keep the slide within $\pm 0.03$ mm. They cover the target use, links across a board up to 50 cm. The ball-grid array between an organic substrate and a glass panel sees a larger expansion mismatch than on FR-4, and its fatigue life is still open. Low-expansion organic boards reach 30 cm, but their layers tend to delaminate. No panel spans 1 m.

Links longer than about 50 cm need another locating part. Fig. S10 shows a module rail for links up to 1 m. Each package sits on its own module board, which carries its voltage regulators and management. A rail of low expansion runs under the module boards. A carbon-fiber composite with a tuned layup reaches about 0 ppm/K, and Invar reaches 1.2 ppm/K. Each module board is pinned to the rail by a pin in a hole next to its coupler and a pin in a slot at its far edge. The expansion of the module board then acts only over the few centimeters between the pin and the coupler. The bench mates as in Section 6.3, with a pin and hole at the Tx end and a pin and slot at the Rx end. The slot takes the remaining mismatch. The fold mirror stands on the bench, so it moves with it.

The slide budget at 1 m and 30 K is as follows (estimate). The rail and the bench differ by about 15 µm with the composite rail. Each module adds about 13 µm, from about 3 cm of module board and substrate at 15 ppm/K between the pin and the coupler. The total is about 40 µm, or $\pm 0.02$ mm with the bench mated at mid-range. An Invar rail gives about $\pm 0.025$ mm. Both lie within the $\pm 0.03$ mm of the lens.

## S10 Receiver Fold, Package and Other Link Types

### *Folding the images at the receiver*

Folding the images at the receiver with a mirror saves about 1.5 dB of optical power and half the amplifiers. Without a fold, each lane forms four images up to the array width apart, which need wires and three extra amplifiers per lane. A mirror on the Rx lens axis folds the images at $-z$ onto those at $+z$ (Section S6, Fig. S5). The direct and folded pieces of each lane must then land on

the same cell. E1 uses a different Rx lens instead of replicating Tx to achieve this. The Rx lens consists of three anamorphic aspheres with 0.65 times the Tx focal length. The shorter focal length shrinks each cell image to 13 μm and lowers the photodiode capacitance to about 17 fF. The lens registers the two pieces of a lane within 0.17 of a cell.

E1 and V1 read one image per lane. Calibration picks the stronger of the two images of each lane, and the lane uses its pixels with one amplifier; the amplifier of the other image is switched off. In whole-array runs of E1 (1,895 lanes, three surface sets), the stronger image holds 50% to 59% of a lane's light. A fixed choice of side fails: the worst lanes then keep 0% to 15% of their light. The choice depends on the scale of the lane angles. A scale change of $10^{-3}$ moves 15% of the lanes at 1 m to the weaker side; with molded aspheres this takes roughly 100 K or more (estimate). The receiver refreshes the choice at each recalibration (Section 2.5).

### *Coupler placement and link power*

The compute die connects to the arrays in one of two ways. In the first, the arrays sit in a band beside the die, and wires across the base die carry the data to them. The band serves any amount of traffic, but the wires add 0.16 to 0.54 pJ/bit. In the second, the arrays sit under the logic, and hybrid bonds of less than 0.05 pJ/bit replace the wires. The couplers then cover most of the die and limit the traffic to about 1.4 Tb/s/mm$^2$ of die area. E1 uses about 0.25 to 0.65 pJ/bit with the band (Table S6) and about 0.1 pJ/bit under the logic.

At these densities the link power, not the edge length, limits the traffic of a package. With the band, a die that sends and receives half its traffic then adds about 4 to 10 W of link power per millimeter of edge, against 75 W/mm for a link at 5 pJ/bit. Each die pays the transmitter for the bits it sends and the receiver for the bits it receives, so it carries about half of the link power of its edge. A supply separate from the die can feed the links, but their heat goes to the same cold plate. Under the logic, the arrays fill an area, so the measure becomes areal. The couplers carry about 1.4 Tb/s/mm$^2$, and each 0.1 pJ/bit then adds about 14 W/cm$^2$ of heat over the die, whatever supplies the power. At about 0.1 pJ/bit, E1 adds 13 to 15 W/cm$^2$, against about 60 to 90 W/cm$^2$ for the logic of a present accelerator (estimates).

Under the logic, the couplers would cover about 70% of the die in 2030. They would then carry about 1.4 Tb/s/mm$^2$, while the die needs 1.0 Tb/s/mm$^2$ on average in 2030. Inside one package, a photonic interposer is a fair alternative, but it needs several waveguide layers and about 190,000 multiplexers per die. Between packages, one LiA guide replaces about 1,900 fibers.

*Package layout (6.1).* Fig. S11 draws the example of Section 6.1: two $26 \times 33$ mm compute dies at 2,600 Tb/s each (B200-scaled estimate) and 82 HBM stacks at 64 Tb/s (HBM6, our assumption). The bundle needs a shallower plate band than V1, but its ribbons bend at a 7.5 mm radius, set for a 25-year life with the fatigue model of[91] (estimate). The HBM stacks then sit farther out, and the bundle layout covers about 1.3 to 1.6 times the area of LiA (estimate).

### *Package budget and drift*

The Rx lens is fixed over the photodiodes, and the end of the guide slides under it when the two packages move apart. For example, a slide of 0.03 mm moves the worst image by about 0.06 of a cell (ray trace of the 0.65 lens), which costs about 0.3 dB at 1 m (main text, Section 6.3). System boards such as FR-4 expand about 15 ppm/K more than fused silica, so on one shared board a 30 K rise moves couplers 1 m apart by about 0.4 mm relative to the guide. The bar is bonded under

**Table S6** Comparison with electrical and optical die-to-die links (edge density counts both directions)

| Link | Tb/s/mm†† | Reach (m) | pJ/bit | Deliv.¶ |
| --- | --- | --- | --- | --- |
| UCIe-A, 64 GT/s[6,7] | 21 | 0.002 | 0.25–0.5 | $\approx 0$ |
| UCIe-S[6] | 2–4 | 0.025 | 0.5 | $\approx 0$ |
| SerDes, XSR/VSR[88] | – | 0.05–0.1 | 2–3 | $\approx 0$ |
| Optical I/O chiplet[9,89] | – | 2000 | $\approx 5$ | unclear |
| Microring WDM, 3D[11] | $\approx 0.3$§ | –* | 0.2–0.6§ | $\approx 0$ |
| µLED fiber link[16,17,90] | $> 2$‖ | 10 | < 1 | 0.3–1 |
| VCSEL + SiN waveguide array (est.) | 5–8 per layer** | 0.1–1** | 0.2–0.4** | as LiA |
| Photonic interposer, electroabsorption modulators (EAM), 4 $\lambda$, 4–20 Gb/s (est.) | 4–20 per layer** | in package** | 0.2–0.9** | $\approx 0$ |
| LiA, E1 | 30 | 0.5† | 0.14‡ | 0.16–0.54 beside; < 0.05 under |
| LiA, V1: VCSELs, shared coupler, 20 Gb/s (est.) | $\approx 80$–120, out + in | 1† | $\approx 0.21$, with SerDes | 0.05–0.17 beside (5.4 mm band); < 0.05 under |
| Bundle of 7-core multicore fibers (MCFs) in a hole plate, 20 Gb/s (est.) | $\approx 22$ at 2,600 Tb/s per die‡‡ | $> 1$ | $\approx 0.20$, with SerDes | as LiA |
| LiA, modulator array + external lasers, 20 Gb/s, 980 nm (est.) | $\approx 130$ | 1† | 0.1–0.25 | 0.16–0.54 beside; < 0.05 under |

*† design reach at 10 µrad with walls with twice the slope error and assembly errors; at 20 µrad, E1 needs 31 µW per lane at 1 m (Fig. S9);* at 20 µrad, V1 needs 102 µW at 1 m, below the 290 µW of its VCSELs (Fig. S9(a)) (Section 5, Section S5). With the fabrication errors of 25 simulated samples, E1 reaches 50 cm and V1 reaches 1 m (Section 5).

* *fiber link;* 4 m of fiber*, 14.5 dB* of optical loss in the demonstrated link[11].

*‡‡ the plate band grows deeper with traffic: 3.2 to 4.9 mm at 2,600 Tb/s per die (Table 3, Fig. 6). †† Depth of the band at the die edge and areal density (estimates): E1 17.3 mm beside the die, about 1.7 Tb/s/mm$^2$, or about 1.4 Tb/s/mm$^2$ under the logic; V1 5.4 mm at 2,600 Tb/s per die, about 3.5 Tb/s/mm$^2$; the bundle 3.2 to 4.9 mm, about 4.2 to 6.5 Tb/s/mm$^2$.*

*‡ Tx driver, one active TIA per lane with one mirror fold, preamplifier, latch, clock and retiming from circuit simulation (Table S4).*

*¶ on-die wires beyond the compute-die edge (pJ/bit). LiA beside: arrays in a band beside the die, wires across the base die, low-swing (estimate) to full-swing repeated (simulated). LiA under: arrays under the logic, hybrid bonds (estimate; this section). µLED: a die-to-die hop to the transceiver chiplet (estimate). $\approx 0$: transceiver at or under the die edge. Optical I/O chiplet: the hop from the host is not reported.*

*§ 4 wavelengths at 10 Gb/s per fiber at 127 µm; laser and tuning as estimated in.*[11]

*‖ 4 Gb/s per lane at 50 µm pitch.*[15]

** *Our estimates, not published links; Section S4 gives the assumptions.*

a fused-silica plate that sets its flatness and matches its expansion. The plate forms a guide bench, which mates with alignment pins to the coupler under each die, as an MT ferrule does. Up to about 50 cm, a glass board of about 3.3 ppm/K can hold the slide. For longer links each package can sit on its own module board pinned to a low-expansion rail, which can then hold the slide within about $\pm 0.02$ mm (Section S9, Fig. S10). The bench mates after reflow and can be replaced on its own (Section S4). Table S7 gives the package budget at the coupler band.

At calibration, the receiver learns which pixels belong to each lane and then keeps this map fixed. If the image moves afterwards, the map no longer fits. A shift of 0.06 of a cell costs about

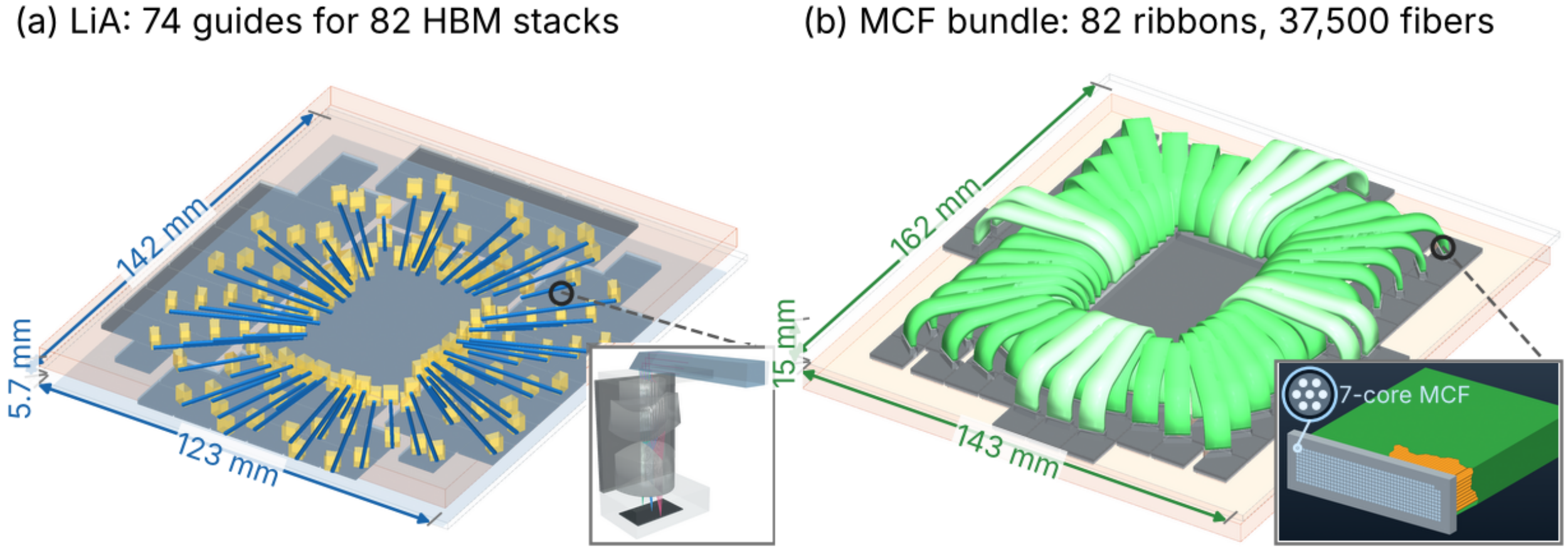


**Fig S11** Example package with two compute dies and 82 HBM stacks, drawn die side down and not to scale (estimates). (a) LiA V1 with a coupler between neighboring HBM stacks; 74 guides on one shared bench below the board. Callout: a V1 coupler cut at the fold plane, with rays at 850 nm. (b) Bundle at 20 Gb/s, the lane rate of V1: one ribbon of 457 MCFs per stack, held in silicon plates and bent at a 7.5 mm radius. Callout: a ribbon entering a plate.

0.3 dB at 1 m (Section S4), and adjusting the neighbor weights without a new calibration recovers less than a third of this. Between calibrations the receiver sees only the lane sums, so the weights cannot return light that falls on another lane's pixels. A new calibration can reassign the pixels and recover the full loss. The image must therefore stay still. The package holds the bench slide within about $\pm 0.02$ mm (Section 6.3), which keeps the image within about 0.05 of a cell. Temperature changes the size of the image by only about 0.001 of a cell per kelvin at the edge of the array. Lighting each emitter in turn takes about 7 ms. Training all lanes at once with orthogonal codes takes about 0.2 ms for E1 and 60 µs for V1 (estimates). The time grows with the square of the noise over the photocurrent of the brightest pixel of a lane, and a V1 pixel receives several times the current of an E1 pixel. E1 seldom needs it, because its image barely moves and µLED light has no fold phase. V1 recalibrates on a temperature trigger, which costs at most about 0.15% of the link time (below). To avoid even this pause, the receiver can calibrate one group of lanes at a time while spare lanes carry that group's traffic, at the cost of a few percent more lanes (estimate).

In the shared coupler the fold mirror sits at zero gap. With partly coherent VCSEL light, the direct and folded pieces of each lane then interfere with a fold phase that drifts with temperature. The receiver recalibrates when the junction temperature has moved by about 0.75 to 1.5 K at 1 m, and it refreshes the image choice at the same time. Recalibration triggered by a temperature sensor takes at most about 0.15% of the link time (estimate).

These references are cited only in this supplement. Their numbers continue those of the main text, whose list holds the references cited in both.

**Table S7** Package budget at the coupler band (estimates; the Tx and Rx rises are scaled linearly from the conduction model to the present heat loads)

| *Heat removal* | |
| --- | --- |
| Heat per millimeter of die edge: at the band / in the base-die wires | about 1.5 W / 2.5–8 W |
| Structural silicon | 0.775 mm |
| Interface layer | 50 µm, 5 W/(m·K) |
| Cold plate, model | 0.33 $K·cm^2/W$ |
| Cold plate, GPU test vehicle[14] | 0.2 $K·cm^2/W$ |
| *Rise above the coolant* | |
| µLED Tx, 20 µm pitch | 7 K |
| Rx, 0.06 pJ/bit circuits | 8–9 K |
| *On-die wires to the arrays, 1 to 13 mm* | |
| Repeated (circuit simulation) | 40 fJ/bit/mm, 0.5 pJ/bit |
| Low-swing | 0.2–0.4 pJ/bit |
| Break-even with the optical link | 0.5–2 cm |
| Repeated, 5 cm | 2 pJ/bit |
| *Emitters to facet center* | |
| Three aspheres | 10.0 mm |
| *Depth of the coupler band* | |
| Aspheres, 0.3 mm flange | 23 mm |
| Aspheres, one fold at the Rx | 17.3 mm |
| V1 guide end at 20 Gb/s (HBM end): heat; junction rise | about 8 W; 42 K in the coupler + 8 K self-heating, to 85 °C (Table 2) |
| Depth of the coupler band, V1, 37 couplers | 5.4 mm, two rows (Fig. S11) |


\end{document}